\documentclass[11pt,a4paper]{article}
\usepackage[margin=23mm,top=23mm,bottom=24mm,footskip=12mm]{geometry}
\usepackage[T1]{fontenc}
\usepackage{amsmath,amssymb}
\usepackage{newtxtext,newtxmath}
\usepackage{graphicx,booktabs,xcolor}
\usepackage[numbers,sort&compress]{natbib}
\usepackage[unicode]{hyperref}
\usepackage[font=small,labelfont=bf]{caption}
\usepackage{microtype}
\usepackage{bm}
\usepackage{bookmark}
\definecolor{linkblue}{RGB}{16,69,112}
\hypersetup{colorlinks=true,allcolors=linkblue,
  pdftitle={Rotational symmetry and optimal shear dispersion in multiple-relaxation-time regularized lattice Boltzmann models on D3Q27},
  pdfauthor={Xuhui Li and Xiaowen Shan},
  pdfsubject={Shear-wave dispersion, rotational symmetry, and cubic velocity correction}}
\allowdisplaybreaks[1]

\newcommand{\bxi}{\bm{\xi}}
\newcommand{\bu}{\bm{u}}
\newcommand{\bx}{\bm{x}}
\newcommand{\nn}{\bm{n}}
\newcommand{\ee}{\bm{e}}
\newcommand{\bfF}{\bm{F}}
\newcommand{\id}{\mathsf I}
\newcommand{\tr}{\operatorname{tr}}
\newcommand{\diag}{\operatorname{diag}}
\newcommand{\Amodel}{\mbox{MRT-RLB-A}}
\newcommand{\Bmodel}{\mbox{MRT-RLB-B}}
\newcommand{\dd}{\mathrm{d}}
\newcommand{\ii}{\mathrm{i}}
\newcommand{\T}{^{\mathsf T}}
\newcommand{\cs}{c_s}
\newcommand{\mcD}{\mathcal D}
\newcommand{\sig}{\sigma}
\newcommand{\oP}{\mathsf P}
\newcommand{\oQ}{\mathsf Q}
\newcommand{\kt}{\mathcal K}
\newcommand{\mx}{\mathsf X}
\newcommand{\mz}{\mathsf Z}
\newcommand{\Sop}{\mathsf S}
\newcommand{\Lop}{\mathsf L}
\newcommand{\ppar}{\parallel}
\newcommand{\pper}{\perp}
\newcommand{\spher}[2]{\left\langle #1,#2\right\rangle}
\newcommand{\bH}{\bm{\mathcal H}}
\newcommand{\cP}{\mathcal P}
\newcommand{\dt}{\Delta t}
\newcommand{\vel}{\bm v}
\newcommand{\bacc}{\bm a}
\newcommand{\bone}[1]{b_{#1}}
\newcommand{\aone}[1]{c_{#1}}
\newcommand{\bo}[1]{B_{#1}}
\newcommand{\aO}[1]{A_{#1}}
\newcommand{\dev}{\operatorname{dev}}
\newcommand{\sym}{\operatorname{sym}}
\begin{document}
\begin{center}
    {\LARGE\bfseries Rotational symmetry and optimal shear dispersion\texorpdfstring{\\}{ }in multiple-relaxation-time regularized\texorpdfstring{\\}{ }lattice Boltzmann models on D3Q27\par}
    \vspace{1.0em}
    {\large Xuhui Li$^{1,*}$ \qquad Xiaowen Shan$^{2}$\par}
    \vspace{.55em}
    {\small\itshape
    $^{1}$College of Shipbuilding Engineering, Harbin Engineering University,\\
    Harbin, Heilongjiang 150001, China\\[3pt]
    $^{2}$Institute for Advanced Study, Beijing Normal-Hong Kong Baptist University,\\
    Zhuhai, Guangdong 519000, China\par}
    \vspace{.45em}
    {\small $^{*}$Corresponding author\quad\href{mailto:lixuhui@hrbeu.edu.cn}{\texttt{lixuhui@hrbeu.edu.cn}}\par}
\end{center}

\begin{abstract}
We investigate the extent to which relaxation rates can reduce directional errors in shear diffusion for two classes of multiple-relaxation-time regularized lattice Boltzmann (MRT-RLB) models on D3Q27, \Amodel{} and \Bmodel{}. Trapezoidal integration followed by the discrete lattice restriction maps seven relaxation rates of a rotationally invariant collision operator in continuous velocity space to six effective rates, and we characterize the region corresponding to positive continuous relaxation times. With zero fourth-order targets, \Amodel{} attains a sharp minimax bound on the quartic shear error and minimizes a constrained spherical average of the sixth-degree error. In \Bmodel{}, a rotation-equivariant lift of the stress deviator renders the quartic coefficient isotropic and reduces its magnitude below the zero-target bound at low viscosity. Nevertheless, no choice of fourth-order rates extends this isotropy to sixth degree when ranks five and six relax at unit rate. A transverse phase matrix predicts polarization coupling under translation and identifies the orientations admitting fourth-order phase accuracy. For the Taylor--Green vortex at $\mathrm{Re} = 1600$ and $\mathrm{Ma} = 0.05$ on a $256^3$ grid, \Amodel{} and \Bmodel{} yield comparable relative errors of $0.627\%$ and $0.751\%$, respectively, in the energy decay rate. On coarser grids, however, \Bmodel{} remains stable, whereas \Amodel{} loses stability even when its fourth-order rates admit positive continuous relaxation times.
\end{abstract}

\section{Introduction}
\label{sec:intro}

Consider two transverse shear waves sharing the same wave vector along the face diagonal $[110]$ of a cubic lattice, polarized along $[1\bar{1}0]$ and $[001]$, respectively. In a quiescent isotropic fluid, a rotation about the wave vector maps one polarization onto the other, guaranteeing identical decay rates. Because no symmetry of the cubic lattice realizes this rotation, the discrete waves can decay at different rates despite sharing the same long-wavelength shear viscosity. This symmetry breaking motivates the central question of the present work: to what extent can tuning the collision relaxation rates reduce directional errors in shear diffusion on the D3Q27 lattice?

In continuous velocity space, Hermite expansion organizes the kinetic moments into symmetric tensors~\cite{Shan1998,Shan2006b}, in which each irreducible representation of $\mathrm{SO}(3)$ with $\ell=n,n-2,\ldots$ occurs exactly once at rank $n$~\cite{Spencer1970,Jerphagnon1978}. Any linear, rank-preserving collision operator that commutes with rotations therefore acts by a scalar on each irreducible component. For central Hermite tensors, this decomposition yields two relaxation rates at rank two, two at rank three, and three at rank four~\cite{Shan2019,Li2021,Shan2021}; indeed, for Maxwell molecules, the corresponding irreducible polynomials are eigenfunctions of the linearized Boltzmann collision operator~\cite{Yan2024SMRT}.

Upon velocity discretization, however, discrete rotational symmetry can enforce isotropy of the weighted velocity moments only up to a finite rank~\cite{Chen2008Isotropy,ChenOrszag2011}. Specifically, the standard D3Q27 weights yield isotropic second- and fourth-order moments, whereas the sixth-order moment is anisotropic~\cite{Silva2014}. Identifying D3Q27 as a degree-five quadrature, Shan~\cite{Shan2016Lattices} tabulated higher-order three-dimensional quadratures of degrees seven and nine requiring 39 and 103 discrete velocities, respectively. Alternatively, directional sampling can be enriched by rotating the velocity basis between time steps and transferring the nonequilibrium stress across bases~\cite{Chen2006Rotation,Zhang2007Rotation}. In the present study, we instead keep the D3Q27 lattice fixed.

Because the discrete equilibrium and quadrature jointly determine which moments a lattice model can reproduce, these truncation errors manifest directly in practical flow simulations. Nie, Shan, and Chen~\cite{Nie2008Galilean} demonstrated that errors in the third-order equilibrium moment induce a viscosity dependent on the background velocity. Comparing lattice topologies downstream of a sudden expansion, White and Chong~\cite{White2011} observed closer agreement between axial velocity profiles measured $45^\circ$ apart on D3Q27 than on D3Q19. In duct flows, Silva and Semiao~\cite{Silva2014} traced spurious transverse currents to errors in momentum advection; Bauer, Silva, and R{\"u}de~\cite{Bauer2020} subsequently corrected the truncation analysis and eliminated these currents in an axis-aligned square duct by modifying the D3Q19 equilibrium. Nevertheless, anisotropy persists even on D3Q27, where Kuwata and Suga~\cite{Kuwata2015} identified nonaxisymmetric terms in the Reynolds-averaged truncation error for turbulent cylindrical flows.

At the kinetic level, this loss of rotational invariance reflects the algebraic degeneracy of the discrete velocity set. On D3Q27, where $\xi_x\in\{-1,0,1\}$ in lattice units, the fixed-frame Hermite polynomials $H_{xxx}=\xi_x^3-\xi_x$, $H_{yyy}$, and $H_{zzz}$ vanish identically at every lattice node. Consequently, the seven surviving third-order components fail to span the seven-dimensional traceless subspace: for a symmetric tensor $X$ satisfying $X_{xxx}=0$, the trace component $X_{xyy}+X_{xzz}$ need not vanish, and spatial rotations inevitably mix the retained and missing components. At rank four, the truncation is even more severe, leaving only six of fifteen components independent. It is therefore non-trivial to determine how a rotationally invariant continuous collision operator should act on these incomplete discrete tensors.

Previous efforts to mitigate lattice anisotropy have largely relied on asymptotic and spectral parameter tuning. Augier and co-workers derived isotropy conditions for the equivalent equations on D2Q9~\cite{Augier2012} and identified parameters that render the linearized density and momentum equations on D3Q27 isotropic through fourth order~\cite{Augier2014}. For a shear wave of wave number $k$ and amplification factor $\mu$, however, fourth-order isotropy still permits a nonzero isotropic $k^4$ contribution to $\log\mu$, which produces a uniform $O(k^2)$ error in the apparent viscosity $-\Re(\log\mu)/k^2$ across all directions and polarizations; genuine fourth-order viscous accuracy requires this isotropic term to vanish as well.

Complementary spectral analyses have further illuminated directional errors in shear dissipation for regularized schemes~\cite{Wissocq2020}, while quartic conditions have been exploited to tune diffusive and acoustic propagation~\cite{Dubois2009,Dubois2011}. More recently, it was shown in a regularized D2Q9 model that adjusting a kinetic relaxation time modifies the directional quartic shear error at fixed viscosity~\cite{DosSantos2026}. Along a related vein, cumulant lattice Boltzmann models employ nonzero fourth-order relaxation targets to improve diffusive behavior~\cite{Geier2015,Geier2017}.

To address our opening question systematically within the multiple-relaxation-time regularized lattice Boltzmann framework, we divide the investigation into three parts, as summarized below.

\emph{Construction.} First, we determine which continuous relaxation rates survive restriction to D3Q27. In regularized schemes, the regularization step specifies which nonequilibrium moments enter the collision~\cite{Latt2006a,Malaspinas2015,Mattila2017,Coreixas2017}. By integrating the continuous relaxation law via the trapezoidal rule, extending the retained central coefficients by zero, applying the integrated operator, and extracting the retained components, we obtain a map from the seven continuous rates to six effective discrete rates. This construction characterizes the parameter region corresponding to positive continuous relaxation times, while translation back to the fixed frame~\cite{Shi2026Overset} completes the reconstruction through degree six.

\begin{center}
	\begin{minipage}{.72\linewidth}
		\centering\small
		\hrule\smallskip
		Rotationally invariant collision at ranks $2,3,4$\\
		$2+2+3$ continuous rates\\[1pt]
		$\downarrow$\enspace Trapezoidal integration, then restriction\\[1pt]
		D3Q27 collision with $2+2+2$ effective rates\\[-1pt]
		\begin{tabular*}{\linewidth}{@{\extracolsep{\fill}}cc@{}}
			$\swarrow$ & $\searrow$\\
			\Amodel{} & \Bmodel{}\\
			Zero target & Equivariant target\\
			Minimax quartic error & Isotropic quartic error\\
			Constrained optimum at $k^6$ & Obstruction at $k^6$
		\end{tabular*}
		\smallskip\hrule
	\end{minipage}
\end{center}

\emph{Optimization.} Second, we establish how small the worst-case shear error can be made and under what conditions it becomes isotropic. With zero fourth-order targets, \Amodel{} minimizes the maximum absolute quartic error across all wave normals and transverse polarizations at low viscosity. For the two $[110]$ shear waves introduced above, these errors exhibit equal magnitudes and opposite signs; a cancellation condition selects the third-order rates among the minimizers, and a spherical average of the sixth-degree error then fixes the relevant fourth-order rate.

In \Bmodel{}, the shared $\ell=2$ irreducible representation at ranks two and four permits a rotation-equivariant lift from the stress deviator to a nonzero fourth-order target. Choosing the coupling strength together with both third-order rates renders the quartic coefficient independent of direction and polarization, reducing its magnitude below the sharp zero-target bound at low viscosity. When ranks five and six relax at unit rate, however, no pair of fourth-order rates can extend this isotropy to sixth degree.

\emph{Consequences.} Finally, we examine which of these linear, quiescent-fluid predictions carry over to translating and nonlinear flows. Directional errors in moving flows have previously been probed using rotated moving frames~\cite{Prasianakis2009} and obliquely traveling vortex dipoles~\cite{Dubois2026Dipole}, while Geier and Pasquali~\cite{Geier2018Phase} observed fourth-order phase convergence for a double shear wave advected along a grid axis in a D3Q27 cumulant model. Incorporating the correction for the missing diagonal cubic flux~\cite{Dellar2014,Saadat2021,Yahia2021}, we derive a $2\times2$ transverse phase matrix for arbitrary wave vectors and translations. To assess nonlinear performance, a rotated Arnold--Beltrami--Childress (ABC) flow tests how accurately the discrete evolution commutes with spatial rotation, and the Taylor--Green vortex evaluates the impact of the remaining rate freedom on nonlinear accuracy and stability.

Table~\ref{tab:notation} summarizes the notation used in the analysis and numerical tests.

\begin{table}[tbp]
    \caption{Notation used in the construction, dispersion analysis and flow tests.}
    \label{tab:notation}
    \centering\small
    \begin{tabular}{@{}l@{\qquad}l@{}}
        \toprule
        Symbol & Meaning\\
        \midrule
        $\cP_{nk},\ \oP_j$ & Complete and retained mode projectors\\
        $\mathcal L_n^c,\ \mathcal L_n$ & Continuous and time-integrated losses\\
        $J_n,\ E_n$ & Zero extension and component extraction\\
        $X,\ \mx$ & Symmetric tensor and velocity multiplier\\
        $\oQ,\ \oP_T$ & Kinetic and transverse projectors\\
        $\Lop,\ L$ & Normalized lift and vector $\mz^3u$\\
        $P,\ Q$ & Angular scalars in the shear expansion\\
        $X,\ Y$ & Phase shifts $x-1/12,\ y-1/12$\\
        $P_{ee},\ P_{fe}$ & Projected phase coefficients\\
        $Q=(\ee_1,\ee_2)$ & Transverse basis in Appendix~\ref{app:phasegeneral}\\
        $Q,\ L$ & ABC rotation and Taylor--Green length\\
        $\mathcal P_N$ & Fourier cutoff for grid comparison\\
        \bottomrule
    \end{tabular}
\end{table}

\section{Continuous central Hermite relaxation}
\label{sec:continuous}

\subsection{Isothermal kinetic equation}

Let $f(\bx,\bxi,t)$ denote the mass distribution function on $\mathbb R^3$ in molecular velocity $\bxi$, whose zeroth and first moments define the fluid density $\rho=\int f\,\dd\bxi$ and momentum $\rho\bu=\int\bxi f\,\dd\bxi$. At a constant thermal speed $\cs$, corresponding to the isothermal equation of state $p=\rho\cs^2$, we consider the kinetic equation
\begin{align}
(\partial_t+\bxi\cdot\nabla)f
&=\Omega+\mathcal F,\label{eq:kinetic}\\
f^{\rm eq}&=\rho\,w(\bxi-\bu),\qquad
w(\vel)=\frac{e^{-|\vel|^2/(2\cs^2)}}{(2\pi\cs^2)^{3/2}} .
\label{eq:maxwell}
\end{align}
For a body acceleration $\bacc$ with force density $\bfF=\rho\bacc$, the equilibrium approximation to the forcing term reads
\begin{equation}
\mathcal F=-\bacc\cdot\nabla_{\bxi}f^{\rm eq}
=w(\vel)\,\frac{\bfF\cdot\vel}{\cs^2},
\qquad \vel=\bxi-\bu .
\label{eq:forcecont}
\end{equation}
Equation~\eqref{eq:forcecont} retains only the equilibrium contribution to the Hermite expansion of the force term~\cite{Li2024,Li2026RLB_REVIEW}. Since $f$ and $f^{\rm eq}$ have the same density and momentum, the omitted term $-\bacc\cdot\nabla_{\bxi}(f-f^{\rm eq})$ has vanishing moments through second order. Li and Shan~\cite{LiShan2023Force} showed how this term couples the acceleration to the nonequilibrium stress in the third Hermite coefficient of the force.

We define the dimensional Hermite tensors $\bH^{(n)}(\vel)$ via the generating function
\begin{equation}
e^{\bm t\cdot\vel-\cs^2|\bm t|^2/2}
=\sum_{n=0}^{\infty}\frac{\bH^{(n)}(\vel):\bm t^{\otimes n}}{n!},
\label{eq:generating}
\end{equation}
where the colon denotes complete tensor contraction. Denoting the nonequilibrium part of the distribution by $h=f-f^{\rm eq}$, its fixed-frame and central Hermite coefficients are given by
\begin{align}
\bm{a}_h^{(n)}&=\int h\,\bH^{(n)}(\bxi)\,\dd\bxi,\nonumber\\
\bm{b}_h^{(n)}&=\int h\,\bH^{(n)}(\bxi-\bu)\,\dd\bxi .
\label{eq:hermite}
\end{align}
Whenever $h/w$ is square integrable with respect to the weight $w$, the fixed-frame expansion takes the form
\begin{equation}
h(\bxi)=w(\bxi)\sum_{n=0}^{\infty}
\frac{\bm{a}_h^{(n)}:\bH^{(n)}(\bxi)}{n!\cs^{2n}}.
\label{eq:series}
\end{equation}
Integrating the product of two generating functions against $w$ yields $\exp(\cs^2\bm t\cdot\bm t')$, and matching powers of $\bm t$ and $\bm t'$ establishes both the orthogonality and the normalization of the basis. Under the corresponding integrability condition, the shifted expansion in $\vel$ takes the exact same form with coefficients $\bm{b}_h^{(n)}$ and weight $w(\vel)$.

Because $f^{\rm eq}$ shares the same density and momentum as $f$, the rank-zero and rank-one coefficients of $h$ vanish identically. At rank two, $\bm{b}_h^{(2)}$ represents the central nonequilibrium stress tensor, whose trace evolves independently of its deviator in the present isothermal framework since no energy equation is solved. By contrast, the equilibrium force term in Eq.~\eqref{eq:forcecont} possesses only a rank-one central coefficient, equal to $\bfF$.

To relate the two sets of coefficients, let $\odot$ denote the symmetrized tensor product, averaged over all distinct index placements of its symmetric factors. Translating the generating function~\eqref{eq:generating} then yields the binomial transformations
\begin{align}
\bm{b}_h^{(n)}&=\sum_{j=0}^n(-1)^{n-j}\binom{n}{j}
\bu^{\otimes(n-j)}\odot \bm{a}_h^{(j)},\nonumber\\
\bm{a}_h^{(n)}&=\sum_{j=0}^n\binom{n}{j}
\bu^{\otimes(n-j)}\odot \bm{b}_h^{(j)} ,
\label{eq:translation-full}
\end{align}
where, for example, $(3\bu\odot \bm{a}_h^{(2)})_{xyz}=u_x a_{h,yz}+u_y a_{h,xz}+u_z a_{h,xy}$. The alternating signs in the first relation transform fixed-frame moments into the local comoving frame, whereas the second relation maps central coefficients back to the laboratory frame.

\subsection{Irreducible sectors under rotations}

A spatial rotation $R\in\mathrm{SO}(3)$ acts on a symmetric rank-$n$ tensor via the tensor power $R^{\otimes n}$. Under this action, the space of symmetric tensors decomposes orthogonally into traceless symmetric tensors and their embeddings by the Euclidean metric $\id$,
\begin{equation}
\mathrm{Sym}^n(\mathbb R^3)
=\bigoplus_{j=0}^{\lfloor n/2\rfloor}
\id^{\odot j}\odot\mathcal H_{n-2j},
\label{eq:so3}
\end{equation}
where $\mathcal H_\ell$ denotes the space of traceless symmetric tensors of rank $\ell$. We label the corresponding orthogonal projectors $\cP_{nk}$ by $k=j+1$ in decreasing order of $\ell$; explicit Cartesian forms through rank four are derived in Appendix~\ref{app:symmetric}. The dimensions of these irreducible sectors are summarized below:
\begin{equation}
\begin{array}{c|ccc|c}
n& k=1& k=2& k=3&\mathrm{total}\\ \hline
2&5&1& &6\\
3&7&3& &10\\
4&9&5&1&15
\end{array}.
\label{eq:dimensions}
\end{equation}

Because each irreducible representation appears with multiplicity one at a fixed rank, any linear, rank-preserving collision operator that commutes with all rotations acts as a scalar on each sector~\cite{Li2021,Shan2021}. Since mass and momentum are collision invariants, the operator acts nontrivially starting at rank two, and its central Hermite coefficients take the form
\begin{align}
\bm{b}_{\Omega}^{(n)}&=-\mathcal L_n^c \bm{b}_h^{(n)},\qquad
\mathcal L_n^c=\sum_k \frac{\cP_{nk}}{\tau_{nk}^c},
\quad n=2,3,4 ,
\label{eq:contcoll}
\end{align}
where the superscript $c$ designates positive continuous relaxation times. Together, the three tensor ranks in Eq.~\eqref{eq:dimensions} admit seven independent scalar rates. At rank three, the vanishing of the first central moment of $h$ implies that the vector trace reduces to
\begin{equation}
\tfrac12 b_{h,jji}^{(3)}
=\tfrac12\int |\vel|^2 v_i h\,\dd\bxi ,
\label{eq:heat}
\end{equation}
which corresponds to the nonequilibrium heat flux in a thermal kinetic theory. In the present isothermal model, however, both the trace and the traceless part of $\bm{b}_h^{(3)}$ represent purely kinetic degrees of freedom.

Finally, we highlight the role of the rank-preserving assumption. Because the same $\ell=2$ irreducible representation occurs at both ranks two and four, rotational invariance permits a linear coupling between these two copies---unique up to a scalar factor when only the second-order stress deviator serves as input. In Sec.~\ref{sec:modelB}, we exploit this equivariant coupling to construct a nonzero fourth-order discrete relaxation target and determine its coefficient directly from the transverse dispersion relation.

\section{Discrete collision and regularization}
\label{sec:discrete}

\subsection{Time integration along a characteristic}

We first carry out the time integration of the uncoupled collision and forcing terms in the continuous velocity space. Defining the total right-hand side $\mathcal R=\Omega+\mathcal F$ and using a prime to denote evaluation at the shifted characteristic point $(\bx+\bxi\dt,t+\dt)$, the second-order trapezoidal approximation and the standard change of variables that renders streaming explicit read
\begin{align}
f'-f&=\tfrac{\dt}{2}(\mathcal R+\mathcal R'),\nonumber\\
\bar f&=f-\tfrac{\dt}{2}\mathcal R,\qquad
\bar f'=\bar f+\dt\mathcal R .
\label{eq:trapezoid}
\end{align}
Introducing the local post-collision (outgoing) state $\bar f^*=\bar f+\dt\mathcal R$, integration of $\bar f$ against the collision invariants yields
\begin{align}
\rho&=\int\bar f\,\dd\bxi,\qquad
\rho\bu=\int\bxi\bar f\,\dd\bxi+\tfrac{\dt}{2}\bfF.
\label{eq:macrocont}
\end{align}
All subsequent projections and frame translations at $(\bx,t)$ are evaluated using this fluid velocity~\cite{Guo2002,Li2024}.

Let $\bm{c}^{(n)}$ and $\bm{b}^{(n)}$ denote the fixed-frame and central Hermite coefficients of the incoming nonequilibrium part $\bar f-f^{\rm eq}$, respectively, and let $\bm{A}^{(n)}$ and $\bm{B}^{(n)}$ denote the corresponding outgoing coefficients of $\bar f^*-f^{\rm eq}$, so that the collisional increment is $\bm{B}^{(n)}-\bm{b}^{(n)}$. By mass conservation, both the incoming and outgoing rank-zero coefficients vanish identically, whereas Eq.~\eqref{eq:macrocont} implies
\begin{align}
\bm{c}^{(1)}=\bm{b}^{(1)}&=-\dt\,\bfF/2,\nonumber\\
\bm{A}^{(1)}=\bm{B}^{(1)}&=+\dt\,\bfF/2 .
\label{eq:impulse}
\end{align}
Thus, the first-order mode is completely determined by the force impulse without introducing a free relaxation time.

For ranks $n=2,3,4$, taking central moments of Eq.~\eqref{eq:trapezoid} gives
\begin{align}
\bm{b}^{(n)}&=(\id+\tfrac{\dt}{2}\mathcal L_n^c)\bm{b}_h^{(n)}
-\tfrac{\dt}{2}\bm{b}_{\mathcal F}^{(n)},\nonumber\\
\bm{B}^{(n)}&=(\id-\tfrac{\dt}{2}\mathcal L_n^c)\bm{b}_h^{(n)}
+\tfrac{\dt}{2}\bm{b}_{\mathcal F}^{(n)} .
\end{align}
Eliminating $\bm{b}_h^{(n)}$ yields the complete-space discrete update
\begin{align}
\bm{B}^{(n)}&=(\id-\mathcal L_n)\bm{b}^{(n)}
+\dt(\id-\mathcal L_n/2)\bm{b}_{\mathcal F}^{(n)},\label{eq:fulldiscrete}\\
\mathcal L_n&=\dt\mathcal L_n^c(\id+\tfrac{\dt}{2}\mathcal L_n^c)^{-1}
=\sum_k\omega_{nk}\cP_{nk},\nonumber\\
\omega_{nk}&=\frac{\dt}{\tau^c_{nk}+\dt/2}.
\label{eq:omegac}
\end{align}
Under the equilibrium force closure~\eqref{eq:forcecont}, the explicit forcing term $\bm{b}_{\mathcal F}^{(n)}$ in Eq.~\eqref{eq:fulldiscrete} vanishes for $n\ge 2$; nevertheless, the physical force still enters $\bm{b}^{(n)}$ and $\bm{A}^{(n)}$ both through the rank-one impulse~\eqref{eq:impulse} and through the fluid velocity $\bu$ in the frame translations. Both the diagonal correction and the fourth-order target introduced below are formulated directly at the level of this time-discrete collision operator.

\subsection{From a complete tensor to a finite velocity set}

Let $\mathcal E_n$ denote the set of independent rank-$n$ multi-indices supported by a product Gauss--Hermite quadrature. For a multi-index $\alpha=(p,q,r)$, we use the standard shorthand $|\alpha|=p+q+r$, $\alpha!=p!q!r!$, and $\bu^\alpha=u_x^p u_y^q u_z^r$, and we require the supported index set to be downward-closed (i.e., closed under taking $\gamma\le\alpha$ componentwise). Denoting the product of one-dimensional Hermite polynomials evaluated at quadrature node $\bxi_i$ by $H_{i,\alpha}$, each retained univariate degree is strictly less than the number of quadrature nodes along that coordinate, ensuring that the product of any two supported polynomials is integrated exactly. Consequently, the continuous orthogonality underlying Eq.~\eqref{eq:series} carries over verbatim to the discrete sum,
\begin{equation}
\sum_i w_i H_{i,\alpha}H_{i,\gamma}
=\alpha!\cs^{2|\alpha|}\delta_{\alpha\gamma}.
\label{eq:ortho}
\end{equation}
Because the full Cartesian contraction in Eq.~\eqref{eq:series} contains $|\alpha|!/\alpha!$ identical permutations corresponding to a single multi-index $\alpha$, the coefficient multiplying $H_{i,\alpha}$ in the discrete reconstruction carries the denominator $\alpha!\cs^{2|\alpha|}$, and every supported coefficient is recovered exactly by summing against $H_{i,\alpha}$.

To restrict the complete-space operator $\mathcal L_n$ to the supported subspace, let $J_n$ denote the zero-padding operator that embeds the retained central coefficients into a complete rank-$n$ tensor by setting unavailable entries to zero, and let $E_n$ be the extraction operator that selects the retained entries, so that $E_nJ_n=\id$ on the supported subspace. We define the compressed discrete relaxation operator as
\begin{equation}
\Sop_n=E_n\mathcal L_nJ_n.
\label{eq:compressed}
\end{equation}
We emphasize that the zero extension $J_n$ is purely an algebraic device applied \emph{after} translating into the supported central basis; it does not imply that the omitted shifted Hermite moments vanish, nor does an individual compressed projector $E_n\cP_{nk}J_n$ remain idempotent in general. The eigenvalues of the combined operator $\Sop_n$ in Eq.~\eqref{eq:compressed} are precisely the effective relaxation rates $s_j$ experienced by the retained modes.

Notably, time integration and subspace compression do not commute in general. Defining $f_{\dt}(\lambda)=\dt\lambda/(1+\dt\lambda/2)$, Eq.~\eqref{eq:compressed} compresses the already time-integrated operator $f_{\dt}(\mathcal L_n^c)$; compressing first and integrating $E_n\mathcal L_n^cJ_n$ afterward generally yields different eigenvalues. This distinction is analyzed explicitly at rank three in Sec.~\ref{sec:rates}.

\subsection{Projection, translation, and the outgoing recurrence}

For each supported multi-index $\alpha$, the incoming projection and the forward and inverse frame translations read
\begin{align}
c_\alpha&=\sum_i(\bar f_i-f_i^{\rm eq})H_{i,\alpha},
\label{eq:incoming27}\\
b_\alpha&=\sum_{\gamma\le\alpha}\binom{\alpha}{\gamma}
(-\bu)^{\alpha-\gamma}c_\gamma,\label{eq:translate}\\
A_\alpha&=\sum_{\gamma\le\alpha}\binom{\alpha}{\gamma}
\bu^{\alpha-\gamma}B_\gamma ,
\label{eq:inverse}
\end{align}
where $\binom{\alpha}{\gamma}=\prod_j\binom{\alpha_j}{\gamma_j}$. In the expansions below, $\bu^k$ denotes $\bu^{\otimes k}$ and the symmetrized product $\odot$ is implicit. By Eq.~\eqref{eq:translation-full}, the incoming central Hermite coefficients through rank six are
\begin{align}
\bm{b}^{(1)}&=\bm{c}^{(1)}=-\tfrac{\dt}{2}\bfF,\nonumber\\
\bm{b}^{(2)}&=\bm{c}^{(2)}-2\bu\bm{c}^{(1)},\nonumber\\
\bm{b}^{(3)}&=\bm{c}^{(3)}-3\bu\bm{c}^{(2)}+3\bu^2\bm{c}^{(1)},\nonumber\\
\bm{b}^{(4)}&=\bm{c}^{(4)}-4\bu\bm{c}^{(3)}+6\bu^2\bm{c}^{(2)}-4\bu^3\bm{c}^{(1)},\nonumber\\
\bm{b}^{(5)}&=\bm{c}^{(5)}-5\bu\bm{c}^{(4)}+10\bu^2\bm{c}^{(3)}-10\bu^3\bm{c}^{(2)}+5\bu^4\bm{c}^{(1)},\nonumber\\
\bm{b}^{(6)}&=\bm{c}^{(6)}-6\bu\bm{c}^{(5)}+15\bu^2\bm{c}^{(4)}-20\bu^3\bm{c}^{(3)}+15\bu^4\bm{c}^{(2)}-6\bu^5\bm{c}^{(1)}.
\label{eq:central-tensor}
\end{align}
For example, the half-step impulse in Eq.~\eqref{eq:impulse} gives $b_{200}=c_{200}-2u_x c_{100}=c_{200}+\dt\,u_x F_x$.

Applying Eq.~\eqref{eq:translate} to the outgoing state gives a triangular recurrence equivalent to Eq.~\eqref{eq:inverse},
\begin{align}
\bm{A}^{(n)}=\bm{B}^{(n)}+
\sum_{j=1}^{n-1}(-1)^{n-j+1}\binom nj
\bu^{\otimes(n-j)}\odot \bm{A}^{(j)} ,
\label{eq:rawrecursion}
\end{align}
where the sum is empty for $n=1$. Using Eq.~\eqref{eq:impulse}, we obtain the outgoing fixed-frame coefficients through rank six,
\begin{align*}
\bm{A}^{(1)}&=\bm{B}^{(1)}=+\tfrac{\dt}{2}\bfF,\\
\bm{A}^{(2)}&=\bm{B}^{(2)}+2\bu\bm{A}^{(1)},\\
\bm{A}^{(3)}&=\bm{B}^{(3)}+3\bu\bm{A}^{(2)}-3\bu^2\bm{A}^{(1)},\\
\bm{A}^{(4)}&=\bm{B}^{(4)}+4\bu\bm{A}^{(3)}-6\bu^2\bm{A}^{(2)}+4\bu^3\bm{A}^{(1)},\\
\bm{A}^{(5)}&=\bm{B}^{(5)}+5\bu\bm{A}^{(4)}-10\bu^2\bm{A}^{(3)}+10\bu^3\bm{A}^{(2)}-5\bu^4\bm{A}^{(1)},\\
\bm{A}^{(6)}&=\bm{B}^{(6)}+6\bu\bm{A}^{(5)}-15\bu^2\bm{A}^{(4)}+20\bu^3\bm{A}^{(3)}-15\bu^4\bm{A}^{(2)}+6\bu^5\bm{A}^{(1)}.
\end{align*}
The present MRT collision needs incoming projections only through rank four, with $\bm{c}^{(3)}$ and $\bm{c}^{(4)}$ independent. Unit relaxation to zero sets $\bm{B}^{(5)}=\bm{B}^{(6)}=\bm{0}$ for any $\bm{b}^{(5)}$ and $\bm{b}^{(6)}$. In Eq.~\eqref{eq:rawrecursion}, lower ranks can still contribute to both $\bm{A}^{(5)}$ and $\bm{A}^{(6)}$ through the frame translation.

Denoting by $N$ the highest supported polynomial degree, the regularized post-collision populations and subsequent streaming step read
\begin{align}
\bar f_i^*&=f_i^{\rm eq}
+w_i\sum_{n=1}^N\sum_{\alpha\in\mathcal E_n}
\frac{A_\alpha H_{i,\alpha}}{\alpha!\cs^{2n}},
\label{eq:recons}\\
\bar f_i(\bx+\bxi_i\dt,t+\dt)&=\bar f_i^*(\bx,t).
\label{eq:streaming27}
\end{align}
By virtue of Eqs.~\eqref{eq:impulse} and \eqref{eq:ortho}, the reconstructed post-collision state satisfies the exact local conservation identities
\begin{equation}
\sum_i\bar f_i^*=\rho,\qquad
\sum_i\bxi_i(\bar f_i^*-\bar f_i)=\dt\,\bfF,
\label{eq:collisionchecks27}
\end{equation}
confirming that the full force impulse is already embedded in $\bar f_i^*$.

\section{The six-rate collision on D3Q27}
\label{sec:collision}

\subsection{Product basis, equilibrium moments, and forcing}

Let $c_\ell=\Delta x/\dt$ be the lattice speed. The D3Q27 velocities are $\bxi_i=c_\ell\bm e_i$ with $\bm e_i\in\{-1,0,1\}^3$ and $\cs^2=c_\ell^2/3$. The tensor-product weights
\begin{align}
w_i&=W(e_{ix})W(e_{iy})W(e_{iz}),\nonumber\\
W(0)&=2/3,\qquad W(\pm1)=1/6
\end{align}
yield $8/27$, $2/27$, $1/54$, and $1/216$ for the rest, axial, face-diagonal, and body-diagonal velocities, respectively.

\emph{Quadrature precision and Hermite completeness.}
Let $M_{pqr}^{\rm eq}=\sum_i f_i^{\rm eq}\xi_{ix}^p\xi_{iy}^q\xi_{iz}^r$ and let $M_{pqr}^{\rm MB}$ denote its Maxwellian counterpart. The product equilibrium on D3Q27 reproduces $M_{222}^{\rm MB}$ exactly even though it fails to recover three components of the third-order tensor. As a product of three-point Gauss--Hermite rules, D3Q27 integrates every polynomial of degree at most five $(2n-1)$ \emph{in each coordinate}, whereas its precision in \emph{total degree} remains five because
\begin{equation*}
\sum_i w_i\xi_{ix}^6=9\cs^6\ne15\cs^6
=\int w(\bxi)\,\xi_x^6\,\dd\bxi.
\end{equation*}

For an equilibrium truncated at total Hermite degree $N$, a rank-$m$ moment involves polynomials of degree at most $N+m$; a quadrature of precision $d\ge N+m$ therefore integrates that moment exactly~\cite{Shan2006b}. Setting $m=N$ yields the condition $d\ge 2N$ for a complete projection~\cite{Shan2016Lattices}. With $d=5$, completeness is guaranteed through rank two. A complete cubic projection requires degree six, and inversion symmetry then ensures exactness through degree seven, as on D3V39~\cite{Shan2016Lattices}.

Let $H_{pqr}(\bxi)=h_p(\xi_x)h_q(\xi_y)h_r(\xi_z)$, with $h_0(v)=1$, $h_1(v)=v$, $h_2(v)=v^2-\cs^2$, and $H_{i,pqr}=H_{pqr}(\bxi_i)$. We distinguish the spaces
\begin{align*}
\mathbb P_N&=\operatorname{span}\{H_{pqr}\mid p+q+r\le N\},\\
\mathbb Q_2&=\operatorname{span}\{H_{pqr}\mid 0\le p,q,r\le2\}.
\end{align*}
The 27 products in $\mathbb Q_2$ form a basis on the 27 nodes. Below, we list the supported index sets $\mathcal E_n$ of total degree $n$ (with $210$ denoting $xxy$, for example); the last two columns compare $|\mathcal E_n|$ with the full count $\binom{n+2}{2}$ of a symmetric rank-$n$ tensor:
\begin{equation}
\setlength{\arraycolsep}{2.4pt}
\begin{array}{@{}c|l|cc@{}}
n&\mathcal E_n&\text{Retained}&\text{Full}\\ \hline
0&000&1&1\\
1&100,\ 010,\ 001&3&3\\
2&200,\ 020,\ 002,\ 110,\ 101,\ 011&6&6\\
3&210,\ 201,\ 120,\ 102,\ 021,\ 012,\ 111&7&10\\
4&220,\ 202,\ 022,\ 211,\ 121,\ 112&6&15\\
5&221,\ 212,\ 122&3&21\\
6&222&1&28\\ \hline
&\text{Total}&27&84
\end{array}
\label{eq:modes}
\end{equation}
Thus, the key point to note is that $\mathbb P_2\subsetneq\mathbb Q_2\subsetneq\mathbb P_6$: \emph{the highest complete Hermite order is two, while the highest retained degree is six.} Products of any two modes in $\mathbb Q_2$ have degree at most four in each coordinate. Even $H_{222}^2$, of total degree twelve, satisfies this bound, so its discrete and Gaussian squared norms agree by Eq.~\eqref{eq:ortho}:
\begin{equation*}
\sum_i w_i H_{i,222}^2=\int w(\bxi) H_{222}^2(\bxi)\,\dd\bxi=8\cs^{12}.
\end{equation*}
Outside $\mathbb Q_2$, the nodal identity $\xi_{ix}^3=c_\ell^2\xi_{ix}$ gives $H_{i,300}=0$ and $H_{i,400}=-3\cs^2H_{i,200}$ at every node; by symmetry, $H_{i,030}$ and $H_{i,003}$ also vanish. This aliasing of $H_{400}$ into $H_{200}$ illustrates why sampling the full sixth-degree expansion can corrupt even the second moment.

\emph{Exact equilibrium moments.}
Averaging the generating function~\eqref{eq:generating} with argument $\bxi$ against the continuous Maxwellian yields $\rho\exp(\bm t\cdot\bu)$. Retaining its Hermite coefficients $\rho\bu^\alpha$ for $\alpha\in\{0,1,2\}^3$ gives the tensor-product equilibrium~\cite{Malaspinas2015}
\begin{align}
f_i^{\rm eq}
&=w_i\rho\sum_{p,q,r=0}^2
\frac{u_x^p u_y^q u_z^r H_{i,pqr}}{p!q!r!\cs^{2(p+q+r)}}\nonumber\\
&=w_i\rho\prod_{\gamma=x,y,z}
\left[1+\frac{\xi_{i\gamma}u_\gamma}{\cs^2}
+\frac{(\xi_{i\gamma}^2-\cs^2)u_\gamma^2}{2\cs^4}\right].
\label{eq:eq}
\end{align}
By Eq.~\eqref{eq:ortho}, projecting Eq.~\eqref{eq:eq} onto any retained $H_{pqr}$ recovers the Maxwellian coefficient $\rho u_x^p u_y^q u_z^r$, so linearity gives
\begin{equation*}
\sum_i f_i^{\rm eq}g(\bxi_i)
=\int f^{\rm eq}(\bxi)\,g(\bxi)\,\dd\bxi,\qquad g\in\mathbb Q_2 .
\end{equation*}
Since both $\bxi^\alpha$ and $(\bxi-\bu)^\alpha$ lie in $\mathbb Q_2$ for every index $\alpha$ in Eq.~\eqref{eq:modes}, all corresponding raw and central equilibrium moments are recovered exactly~\cite{DeRosisLuo2019}.

Each weighted one-dimensional factor in Eq.~\eqref{eq:eq} has unit mass, mean $u_\gamma$, and second moment $\Theta_\gamma=\cs^2+u_\gamma^2$. Representative Maxwellian moments at ranks three through six are therefore
\begin{align*}
M_{210}^{\rm eq}&=\rho\Theta_x u_y,&
M_{220}^{\rm eq}&=\rho\Theta_x\Theta_y,\\
M_{221}^{\rm eq}&=\rho\Theta_x\Theta_y u_z,&
M_{222}^{\rm eq}&=\rho\Theta_x\Theta_y\Theta_z .
\end{align*}
Truncating the equilibrium to $\mathbb P_2$ yields only $\rho\cs^2u_y$ for $M_{210}^{\rm eq}$, whereas retaining $H_{210}$ supplies the missing $\rho u_x^2u_y$. The product of the three quadratic terms in Eq.~\eqref{eq:eq} yields the sole retained sixth-order Hermite coefficient, $\rho u_x^2u_y^2u_z^2$, while the corresponding raw moment also includes lower-order velocity terms:
\begin{equation*}
M_{222}^{\rm eq}=\rho\prod_{\gamma=x,y,z}(\cs^2+u_\gamma^2)=M_{222}^{\rm MB}.
\end{equation*}
Centering each factor removes this velocity dependence and yields the central moment $\rho\cs^6$.

All seven mixed cubic components are exact. For the diagonal components, however, the nodal identity fixes the third moment in terms of the first. Along $x$, for example,
\begin{align*}
M_{300}^{\rm eq}&=\rho c_\ell^2 u_x,\\
M_{300}^{\rm MB}&=\rho(3\cs^2u_x+u_x^3),\\
M_{300}^{\rm eq}-M_{300}^{\rm MB}&=-\rho u_x^3 .
\end{align*}
This defect is inherent to any momentum-conserving D3Q27 equilibrium; it enters the viscous stress through the divergence of the third-order equilibrium moment~\cite{Shan2006b,Nie2008Galilean} and motivates the correction in Sec.~\ref{sec:cubic}.

\emph{Forcing.}
The discrete forcing term is obtained by differentiating the continuous equilibrium coefficients with respect to $\bu$ at fixed density~\cite{Shi2026Overset},
\begin{align}
a^{\mathcal F}_{pqr}={}&pF_xu_x^{p-1}u_y^qu_z^r
+qF_yu_x^pu_y^{q-1}u_z^r\nonumber\\
&+rF_zu_x^pu_y^qu_z^{r-1},\nonumber\\
\mathcal F_i={}&w_i\sum_{p,q,r=0}^2
\frac{a^{\mathcal F}_{pqr}H_{i,pqr}}{p!q!r!\cs^{2(p+q+r)}},
\label{eq:forcehermite}
\end{align}
where terms with a vanishing prefactor are omitted. Translating these coefficients to the comoving frame on the supported index set yields $\bm{b}^{(1)}_{\mathcal F}=\bfF$, while all other retained orders vanish. Finally, the discrete counterpart of Eq.~\eqref{eq:macrocont} reads
\begin{equation}
\rho=\sum_i\bar f_i,\qquad \rho\bu=\sum_i\bxi_i\bar f_i+\dt\,\bfF/2 .
\label{eq:macro}
\end{equation}

\subsection{Correction of the diagonal cubic flux}
\label{sec:cubic}

Both models incorporate a second-order moment correction~\cite{Dellar2014,Saadat2021,Yahia2021} to compensate for the diagonal flux defect $-\rho u_\gamma^3$. With $\bu$ from Eq.~\eqref{eq:macro} and no summation over $\gamma$, define
\begin{equation}
d_\gamma=\partial_\gamma(\rho u_\gamma^3),\qquad
\bar d=\tfrac13(d_x+d_y+d_z).
\label{eq:cubicgrad}
\end{equation}
The deviatoric and isotropic stresses relax at rates $s_{21}$ and $s_{22}$, respectively. Matching their time-centered fluxes (Appendix~\ref{app:flux}) yields the full collision increment
\begin{align}
\Delta_{\gamma\gamma}
&=-\dt\big[(1-\tfrac{s_{21}}2)(d_\gamma-\bar d)
+(1-\tfrac{s_{22}}2)\bar d\big],\nonumber\\
\Delta_{\gamma\eta}&=0\qquad(\gamma\ne\eta).
\label{eq:source}
\end{align}

\subsection{Compression of the seven complete-space rates}
\label{sec:rates}

Because the rank-two symmetric tensor space is fully resolved on D3Q27, its effective rates coincide with the complete-space values, $s_{21}=\omega_{21}$ and $s_{22}=\omega_{22}$. At ranks three and four, restricting the collision operator to the supported subspace yields
\begin{subequations}\label{eq:rate-map}
	\begin{align}
	s_{3a}&=\omega_{31},&
	s_{3b}&=(3\omega_{31}+2\omega_{32})/5,\\
	s_{4a}&=(6\omega_{41}+\omega_{42})/7,&
	s_{4b}&=(3\omega_{41}+2\omega_{43})/5.
	\end{align}
\end{subequations}
Appendix~\ref{app:lattice} derives these linear combinations by extracting the supported blocks of each trace projector. For instance, projecting the full third-order trace onto a single supported pair assigns $1/5$ of the pair sum to each component, whereas the orthogonal sum projector of that \emph{pair} assigns $1/2$. Consequently, the eigenvalue of the pair-sum mode in the compressed trace operator is $2/5$, which accounts for the weights in $s_{3b}$.

The sign of the discrepancy between the two orders of operation---compressing before versus after time integration---follows directly from concavity. Letting $a=\dt/\tau^c_{31}$, $b=\dt/\tau^c_{32}$, $p=3/5$, $q=2/5$, $\bar a=pa+qb$, and $\psi(t)=2t/(2+t)$, integrating the compressed generator yields $\psi(\bar a)$, whereas Eq.~\eqref{eq:rate-map} gives $s_{3b}=p\psi(a)+q\psi(b)$. Their difference is therefore
\begin{equation}
\psi(\bar a)-s_{3b}
=\frac{4pq(a-b)^2}{(2+a)(2+b)(2+\bar a)} .
\label{eq:noncommute}
\end{equation}
Thus, the two procedures coincide on this mode if and only if the complete-space rates are equal ($a=b$).

The discrete collision operator can be parameterized in two ways: either by prescribing the seven positive continuous relaxation times $\tau^c_{nk}$ and mapping them via Eqs.~\eqref{eq:omegac} and \eqref{eq:rate-map}, or by specifying the six effective discrete rates directly. For $0<s_j<2$, a positive complete-space antecedent for the rank-preserving dissipation exists if and only if
\begin{align}
0&<5s_{3b}-3s_{3a}<4,\nonumber\\
-8&<7s_{4a}-10s_{4b}<2 .
\label{eq:admissible}
\end{align}
Notably, shifting $(\omega_{41},\omega_{42},\omega_{43})$ along the null direction $(2,-12,-3)$ leaves both fourth-order effective rates invariant. Appendix~\ref{app:lattice} determines the admissible interval along this direction and evaluates the realizability conditions~\eqref{eq:admissible} for each model. The parameterizations introduced below specify the effective rates directly, allowing their domain on D3Q27 to extend beyond the image of positive continuous relaxation times; the separate rank-changing target and cubic correction are likewise prescribed on the restricted subspace.

\subsection{Collision on the retained modes}
\label{sec:retained}

Henceforth, we adopt lattice units with $\Delta x=\dt=1$, so that $c_\ell=1$ and $\cs^2=1/3$. Let $\tau_j=1/s_j$ ($j\in\{21,22,3a,3b,4a,4b\}$) denote the six dimensionless relaxation times. Defining the discrete stress projectors as
\begin{equation}
\oP_{22}\bm{b}^{(2)}=\tfrac13\tr(\bm{b}^{(2)})\id,\qquad
\bm{D}=\oP_{21}\bm{b}^{(2)}=\bm{b}^{(2)}-\oP_{22}\bm{b}^{(2)} ,
\end{equation}
the second-order update takes the form
\begin{align}
\bm{B}^{(2)}&=(\id-\Sop_2)\bm{b}^{(2)}+\bm{\Delta},\nonumber\\
\Sop_2&=s_{21}\oP_{21}+s_{22}\oP_{22},
\label{eq:second}
\end{align}
where the increment~\eqref{eq:source} (with $\dt=1$) is added once. This correction leaves mass and momentum unchanged, while the inverse translation~\eqref{eq:inverse} automatically generates its higher-order fixed-frame contributions. Introducing the viscosity parameters $\sig_j=s_j^{-1}-1/2$ for each effective rate, the kinematic shear and bulk viscosities read
\begin{equation}
\sig=\sig_{21},\qquad \nu=\cs^2\sig,\qquad
\zeta=\tfrac23\cs^2\sig_{22}.
\label{eq:nu}
\end{equation}
In dimensional units, both right-hand sides acquire a factor of $\dt$ with $\cs$ expressed in physical units.

At rank three, the seven retained modes group into three pairs---$(210,012)$, $(201,021)$, and $(120,102)$---together with the single mixed component $111$. Setting $b_\pm=(b_p\pm b_q)/2$ for each multi-index pair $(p,q)$, the third-order post-collision moments read
\begin{align}
B_p&=(1-s_{3b})b_+ +(1-s_{3a})b_-,\nonumber\\
B_q&=(1-s_{3b})b_+ -(1-s_{3a})b_-,\nonumber\\
B_{111}&=(1-s_{3a})b_{111}.
\label{eq:third}
\end{align}
Here, the orthogonal projector $\oP_{3a}$ isolates the three pair differences together with $111$, whereas $\oP_{3b}$ selects the three pair sums.

At rank four, let $\bar b_4=(b_{220}+b_{202}+b_{022})/3$. The projector $\oP_{4b}$ assigns this mean to the three diagonal-pair components and zero to the remaining mixed modes, while its orthogonal complement $\oP_{4a}$ on $\mathcal E_4$ spans the two diagonal-pair differences and the three mixed components. Incorporating a relaxation target $\bm{T}^{(4)}$ with vanishing diagonal-pair sum, the fourth-order update becomes
\begin{align}
B_{220}&=(1-s_{4a})b_{220}+(s_{4a}-s_{4b})\bar b_4
+s_{4a}T_{220},\nonumber\\
B_{211}&=(1-s_{4a})b_{211}+s_{4a}T_{211},
\label{eq:fourth}
\end{align}
with the remaining components obtained by cyclic permutation of the indices.

The sector dimensions at ranks two, three, and four are therefore $5+1$, $4+3$, and $5+1$, respectively. While this decomposition respects the octahedral symmetry of the discrete lattice (signed permutations of the coordinate axes), an arbitrary spatial rotation generally mixes retained and unavailable components.

\subsection{Reconstruction and limiting cases}
\label{sec:reconstruction}

Imposing unit relaxation at ranks five and six sets
\begin{equation}
B_{221}=B_{212}=B_{122}=B_{222}=0 .
\label{eq:highercollision27}
\end{equation}
This closure acts exclusively on the independent high-order modes and is distinct from the auxiliary extension of unavailable entries at ranks three and four. Substituting Eq.~\eqref{eq:highercollision27} into the recurrence~\eqref{eq:rawrecursion} yields the fixed-frame moments at ranks five and six,
\begin{align}
\bm{A}^{(5)}={}&5\bu \bm{A}^{(4)}-10\bu^2\bm{A}^{(3)}
+10\bu^3 \bm{A}^{(2)}-5\bu^4 \bm{A}^{(1)},\nonumber\\
\bm{A}^{(6)}={}&6\bu \bm{A}^{(5)}-15\bu^2 \bm{A}^{(4)}
+20\bu^3 \bm{A}^{(3)}\nonumber\\
&-15\bu^4 \bm{A}^{(2)}+6\bu^5 \bm{A}^{(1)} .
\label{eq:higherraw}
\end{align}
For instance, a single nonzero entry $B_{200}=b$ generates $A_{221}=u_y^2u_z b$ and $A_{222}=u_y^2u_z^2 b$. In Eq.~\eqref{eq:recons}, the factorial prefactors $\alpha!$ corresponding to the multi-indices $210$, $111$, $220$, $211$, $221$, and $222$ are $2,1,4,2,4,8$, respectively. All 26 nonzero-order components of the recurrence, including the force impulse, are listed explicitly in Appendix~\ref{app:components}.

Two limiting reductions clarify the relationship to existing regularization schemes. First, taking $\bm{T}^{(4)}=\bm{\Delta}=0$ with $s_{3a}=s_{3b}$ and $s_{4a}=s_{4b}$ reduces the operator to a single relaxation rate per rank for ranks three and four, recovering the central collision of Ref.~\cite{Shi2026Overset}. Note that truncating the fixed-frame reconstruction at rank four would generally alter the post-collision populations at finite flow velocities. Second, in the unforced limit $s_{21}=s_{22}=s$ and $s_{3a}=s_{3b}=s_{4a}=s_{4b}=1$, only the second-order moment $\bm{B}^{(2)}=(1-s)\bm{c}^{(2)}$ survives, yielding
\begin{equation}
\bm{A}^{(n)}=\binom n2\bu^{\otimes(n-2)}\odot \bm{B}^{(2)},
\qquad 2\le n\le6,
\label{eq:rrlimit}
\end{equation}
which recovers the isothermal recursive regularization on the retained basis~\cite{Malaspinas2015,Coreixas2017}. In the general six-rate model, only the incoming fifth- and sixth-order central projections are discarded.

\section{Shear dispersion at rest}
\label{sec:disp}

\subsection{The transverse eigenproblem}

We linearize the evolution equations about the quiescent reference state $\rho=1$, $\bu=0$, and $\bfF=0$. About this state, the derivatives of the equilibrium distribution span only the conserved density and momentum modes, the linearized central nonequilibrium coefficients of rank two and above coincide with their fixed-frame counterparts, and the cubic correction has a vanishing first derivative.

For analytical convenience, we normalize the basis functions $H_{i,\alpha}$ by $\sqrt{\alpha!}\cs^{|\alpha|}$ so that they form an orthonormal basis under the weights $w_i$; in this basis, the projectors associated with each relaxation-rate group are orthogonal. Let $\nn$ denote a unit wave normal, $k$ the wave number, and $\mx$ the symmetric matrix representing multiplication by $\nn\cdot\bxi$. The dimensionless operator $\mz=\mx/\cs$ decomposes into the sum of three one-dimensional multiplication operators weighted by the components $n_i$, where the one-dimensional operator is
\begin{equation}
Z_1=\begin{pmatrix}
0&1&0\\
1&0&\sqrt{2}\\
0&\sqrt{2}&0
\end{pmatrix}.
\label{eq:Z}
\end{equation}
Consequently, each application of the velocity operator shifts the total polynomial degree by $\pm 1$, a property that will distinguish the effect of fourth-order relaxation rates from that of a fourth-order target.

Let $\oQ$ denote the projector onto the nonconserved (kinetic) subspace, on which the diagonal relaxation operator is $S=\sum_j s_j\oP_j$, with unit relaxation rates assigned to the fifth- and sixth-order sectors. Denoting by $\Lop=\oP_{4a}\Lop\oP_{21}$ the normalized map from the second-order deviatoric sector to the fourth-order target, the collision operator takes the form $\id-\widetilde S$, where
\begin{equation}
\widetilde S=S-s_{4a}\Lop .
\label{eq:op}
\end{equation}
Considering a normal-mode perturbation proportional to $\exp(\ii k\nn\cdot\bx+zt)$, let $f$ be the vector of pre-collision moment amplitudes and set $\mu=\exp z$, taking the branch of $\log\mu$ that vanishes continuously as $k\to 0$. With $\delta=\ii k$, the linearized evolution reads
\begin{equation}
e^{z+\delta\mx}f=(\id-\widetilde S)f.
\label{eq:eigen}
\end{equation}
Introducing the midpoint state $\phi=(\id-\widetilde S/2)f$---the arithmetic mean of the pre- and post-collision states---and expressing their difference in terms of $\phi$ via either side of Eq.~\eqref{eq:eigen} yields
\begin{align}
[\mathsf D+\Lambda]\phi&=0,\quad
\mathsf D=2\tanh[(z+\delta\mx)/2],\\
\Lambda&=\widetilde S(\id-\widetilde S/2)^{-1}.
\label{eq:mid}
\end{align}
Restricted to the kinetic subspace, the inverse of $\Lambda$ takes the particularly simple form
\begin{equation}
\kt=\widetilde S_{\oQ}^{-1}-\id_{\oQ}/2
=\sum_j\sig_j\oP_j+\frac{\Lop}{s_{21}} .
\label{eq:K}
\end{equation}
Because the sole off-diagonal block of $\widetilde S$ couples sectors $21$ and $4a$, the factor $s_{4a}$ cancels upon inversion. Hereafter, we extend $\kt$ by zero onto the conserved subspace.

\subsection{Quartic coefficient for zero targets}
\label{sec:quartic}

Let $u$ be a unit transverse momentum vector corresponding to the polynomial $\ee\cdot\bxi/\cs$, where $|\ee|=1$ and $\ee\cdot\nn=0$. We introduce the two angular invariants
\begin{equation}
P=\sum_i n_i^2 e_i^2,\qquad Q=\sum_i n_i^4 e_i^2,
\label{eq:PQ}
\end{equation}
together with the dimensionless parameters
\begin{equation}
m=\sig^2,\quad h=\tfrac1{12}-m,\quad
x=\sig\sig_{3a},\quad y=\sig\sig_{3b},
\label{eq:xy}
\end{equation}
and adopt the dispersion sign convention
\begin{equation}
z=-\nu k^2+\sig\cs^4 F_{\rm eff} k^4-G k^6+O(k^8).
\label{eq:disp}
\end{equation}
For a fixed wave normal $\nn$, the quartic coefficient defines a quadratic form on the two-dimensional transverse plane whose eigenvectors select the leading-order polarizations; whenever this form is degenerate, the remaining splitting is resolved by the sixth-order operator.

We first consider the case $\Lop=0$ and define
\begin{equation}
V=\mz u,\qquad W=\mz^2u-u,\qquad L=\mz^3u .
\label{eq:VWL}
\end{equation}
By transversality, $V$ satisfies $\oP_{21}V=V$ and $\|V\|^2=1$, while $W$ lies entirely within the third-order subspace. Expanding the nonconserved component as $\oQ\phi=\sum_{r\ge1}\delta^r\phi_r$ with the transverse momentum amplitude held fixed, Eq.~\eqref{eq:mid} yields the first three kinetic coefficients needed for the quartic dispersion relation:
\begin{align}
\phi_1&=-\kt\mx u,\nonumber\\
\phi_2&=-\kt\mx\phi_1,\nonumber\\
\phi_3&=-\kt(\mx\phi_2+\nu\phi_1-\mx^3u/12).
\label{eq:kin}
\end{align}
The second-order solvability condition recovers the shear viscosity $\nu=-u\T\mx\phi_1=\sig\cs^2$, while the fourth-order solvability condition reads
\begin{align}
\sig\cs^4 F
&=-u\T\mx\phi_3+\tfrac1{12}u\T\mx^3\phi_1
+\tfrac{\nu}{4}u\T\mx^2u .
\label{eq:four-solv}
\end{align}
Projecting $W$ using Eq.~\eqref{eq:Z} gives the squared norms
\begin{align}
\|\oP_{3a} W\|^2&=1+6P-15Q,\nonumber\\
\|\oP_{3b} W\|^2&=1-6P+9Q .
\label{eq:weights}
\end{align}
To see this explicitly, note that the $210$ component of $W$ is $\sqrt{2}(n_x^2 e_y+2n_x n_y e_x)$; adding the $012$ component and dividing by $\sqrt{2}$ yields $(1-3n_y^2)e_y$, and summing the squares over the three cyclic pairs establishes the second identity in Eq.~\eqref{eq:weights}. The first identity follows similarly upon including the corresponding pairwise differences together with the $111$ component.

Using $\|\mz^2 u\|^2=1+\|W\|^2$, substituting Eq.~\eqref{eq:weights} into Eq.~\eqref{eq:four-solv} gives $F_{\rm eff}=F$, where
\begin{align}
F={}&h+(x-\tfrac16)(1+6P-15Q)\nonumber\\
&+(y-\tfrac16)(1-6P+9Q).
\label{eq:F}
\end{align}
Notably, the fourth-order relaxation rates do not appear in $F$: because each application of $\mz$ changes the polynomial degree by one, any path from the first-order momentum mode to the fourth-order subspace and back requires at least six factors of the velocity operator, and therefore enters only at $O(k^6)$. By contrast, a direct collision map from rank two to rank four shortens this path by two velocity factors, allowing it to contribute at quartic order; this contribution is evaluated in Section~\ref{sec:modelB}.

\section{\texorpdfstring{\Amodel}{MRT-RLB-A} with zero fourth-order target}
\label{sec:modelA}

\subsection{A sharp worst-direction bound}

We define the worst-direction quartic error as $E_4=\max_{\nn,\ee}|F_{\rm eff}|$, where the maximum is taken over all orthonormal pairs $(\nn,\ee)$. Throughout this section, we assume $0<m\le 1/72$, which ensures $h>0$. For propagation along $[100]$, Eq.~\eqref{eq:F} gives $F_{100}=h+x+y-1/3$, whereas for propagation along $[110]$ with the in-plane polarization $[1\bar10]$ we have $P=1/2$ and $Q=1/4$. Combining these two directions yields
\begin{equation}
4F_{110,\ppar}-F_{100}=3h,\qquad E_4\ge 3h/5 .
\label{eq:sharp}
\end{equation}
Attaining the lower bound requires $F_{110,\ppar}$ and $F_{100}$ to have equal magnitudes and opposite signs. A one-parameter family satisfying this necessary condition is
\begin{align}
x&=\tfrac16+(-\tfrac45+d)h,\nonumber\\
y&=\tfrac16+(-\tfrac45-d)h,\qquad 0\le d\le\tfrac25.
\label{eq:family}
\end{align}
To prove that this condition is also sufficient for all directions, we substitute Eq.~\eqref{eq:family} into Eq.~\eqref{eq:F} to obtain
\begin{equation}
F/h=-\tfrac35+12dP+(\tfrac{24}{5}-24d)Q.
\end{equation}
At the endpoints $d=0$ and $d=2/5$, the angularly varying part reduces to $24Q/5$ and $24(P-Q)/5$, respectively. Both $Q$ and $P-Q$ lie in $[0,1/4]$: for the first bound, $n_i^2+e_i^2\le 1$ implies $(n_i e_i)^2\le 1/4$, and hence $Q=\sum_i n_i^2(n_i e_i)^2\le 1/4$ since $|\nn|=1$; the second bound follows directly from $P-Q=\sum_i e_i^2 n_i^2(1-n_i^2)$ together with $n_i^2(1-n_i^2)\le 1/4$ and $|\ee|=1$. By affine interpolation in $d$, every member of Eq.~\eqref{eq:family} attains the sharp lower bound $E_4=3h/5$.

\subsection{Separating the two fourth-order rates}

The degeneracy of the minimax family~\eqref{eq:family} leaves one free parameter to control the sixth-order dispersion term. Setting
\begin{equation}
\alpha=x-\tfrac1{12},\qquad \beta=y-\tfrac1{12},
\end{equation}
we introduce the vectors
\begin{align}
B&=(x\oP_{3a}+y\oP_{3b})W,\nonumber\\
Y&=\mz B-L/12-mV,
\label{eq:BY}
\end{align}
where $B$ resides in the normalized third-order subspace. As derived in Appendix~\ref{app:six}, the sixth-order transverse quadratic form reads
\begin{align}
G&=\sig\cs^6 R_0+\sig_{4a}K_a
+(\sig_{4b}+\sig_{22}/2)K_b,\label{eq:G}\\
K_j&=\cs^6\|\oP_{4j}Y\|^2,\quad j=a,b,\nonumber\\
K_b&=\tfrac49\beta^2\left(\sum_i n_i^3 e_i\right)^2,
\label{eq:Kb}
\end{align}
where $R_0$ is independent of $s_{4a}$, $s_{4b}$, and $s_{22}$. Notably, the bulk and fourth-order sum modes enter $G$ through the same angular factor $K_b$. This factor vanishes along $[100]$, $[110]$, and $[111]$, because the vector with components $n_i^3$ is parallel to $\nn$ in each of these cases; however, along $[210]$ with polarization $[1\bar20]$, it evaluates to $K_b=16\beta^2/625$. Consequently, an analysis restricted to the three high-symmetry directions would overlook this coupling altogether.

For any fixed $s_{22}\in(0,2)$, the last term in $G/(\sig\cs^6)$ can grow as $1/\sig$ in the low-viscosity limit. Moreover, because $\sig_{4b}>0$, a positive bulk contribution cannot be canceled by tuning $s_{4b}$. We therefore eliminate the entire angular factor by setting $\beta=0$, for which Eq.~\eqref{eq:family} uniquely yields
\begin{align}
y&=\tfrac1{12},\qquad x=\tfrac7{60}+\tfrac85m,\nonumber\\
d&=\frac{1}{12h}-\frac45.
\label{eq:thirdA}
\end{align}
Among positive values of $m$ satisfying $h>0$, this value of $d$ lies in $[0,2/5]$ if and only if $0<m\le 1/72$. With $K_b=0$, the fourth-order sum rate $s_{4b}$ drops out of the dispersion relation through order $k^6$; we therefore set $s_{4b}=1$ to eliminate the corresponding incoming amplitude in a single collision.

\subsection{A spherical criterion for the sixth-order term}

Writing $q=1+48m$, so that $\alpha=q/30$, we define
\begin{align}
K_0&=\|\oP_{4a}\mz\oP_{3a}W\|^2/900,\nonumber\\
R&=G/(\sig\cs^6)=R_0+\chi q^2 K_0,
\qquad \chi=\sig_{4a}/\sig .
\label{eq:R}
\end{align}
In any orthonormal transverse basis, each quadratic form on the transverse plane corresponds to a symmetric $2\times2$ matrix, for which we retain the same symbol. The spherical inner product
\begin{equation}
\spher{U}{V}=\frac{1}{8\pi}\int_{S^2}\tr(U\T V)\,\dd\Omega
\label{eq:inner}
\end{equation}
is invariant under the choice of transverse basis. Because it incorporates the off-diagonal entries of $R$ in the quartic eigenbasis, minimizing the induced matrix norm simultaneously constrains both attenuation errors and polarization coupling. The unique minimizer for the remaining free parameter is
\begin{equation}
\chi=-\frac{\spher{R_0}{K_0}}{q^2\spher{K_0}{K_0}}.
\end{equation}
Evaluating the spherical moments in Appendix~\ref{app:six} yields
\begin{equation}
\chi(m)=\frac{99469008m^2+21231000m+334241}
{87644(1+48m)^2},
\label{eq:chi}
\end{equation}
whose numerator and denominator are both strictly positive, ensuring $\chi(m)>0$. The resulting \Amodel{} scheme has $T^{(4)}=0$ and relaxation rates
\begin{equation}
\boxed{\begin{aligned}
	s_{3a}&=\frac{\sig}{\sig/2+7/60+8m/5},&
	s_{3b}&=\frac{\sig}{\sig/2+1/12},\\
	s_{4a}&=\frac{1}{1/2+\sig\chi(m)},&
	s_{4b}&=1 .
	\end{aligned}}
\label{eq:modelA}
\end{equation}
In summary, the optimization proceeds sequentially: Eq.~\eqref{eq:sharp} achieves the smallest possible quartic error within the zero-target class, Eq.~\eqref{eq:thirdA} eliminates the bulk and fourth-order sum contributions to $G$, and Eq.~\eqref{eq:chi} minimizes the remaining sixth-order matrix norm subject to those constraints. Crucially, this criterion assigns no weight to any prescribed finite wavelength.

\section{\texorpdfstring{\Bmodel}{MRT-RLB-B} with a rotationally equivariant target}
\label{sec:modelB}

\subsection{Embedding the stress deviator in rank four}

Equation~\eqref{eq:so3} shows that the complete rank-four space contains exactly one copy of $\mathcal H_2$; hence, any linear, rotationally equivariant embedding of the stress deviator $D$ into this space is unique up to a scalar factor. Using the unnormalized sum $\mathcal T$ from Appendix~\ref{app:symmetric}, we obtain
\begin{align}
T_{ijkl}=g\big(&\delta_{ij}D_{kl}+\delta_{ik}D_{jl}
+\delta_{il}D_{jk}\nonumber\\
&+\delta_{jk}D_{il}+\delta_{jl}D_{ik}
+\delta_{kl}D_{ij}\big),
\label{eq:lift}
\end{align}
where $g$ multiplies each distinct placement of the Kronecker delta. Projecting onto the discrete modes~\eqref{eq:modes} yields
\begin{align}
(T_{220},T_{202},T_{022})&=-g(D_{zz},D_{yy},D_{xx}),\nonumber\\
(T_{211},T_{121},T_{112})&=g(D_{yz},D_{xz},D_{xy}).
\label{eq:lift-discrete}
\end{align}
In particular, $T_{220}=g(D_{xx}+D_{yy})=-gD_{zz}$ since $D$ is traceless, and its two cyclic partners complete a zero-sum triple. Because components such as $T_{xxxx}=6gD_{xx}$ have no independent lattice coordinates, the continuous construction fixes the relative scaling in Eq.~\eqref{eq:lift-discrete} while the full discrete operator retains cubic symmetry.

In Eq.~\eqref{eq:fourth}, the discrete update incorporates $s_{4a}T^{(4)}$ directly. Whereas the factor $1/7$ in $\cP_{42}$ normalizes a trace extracted from a rank-four input, here $D$ is supplied independently at rank two and the overall normalization is absorbed into $g$. In dimensional units, the coefficient multiplying $D$ is $c_\ell^2 g$.

\begin{figure}[tbp]
	\centering
	\includegraphics[width=.94\textwidth]{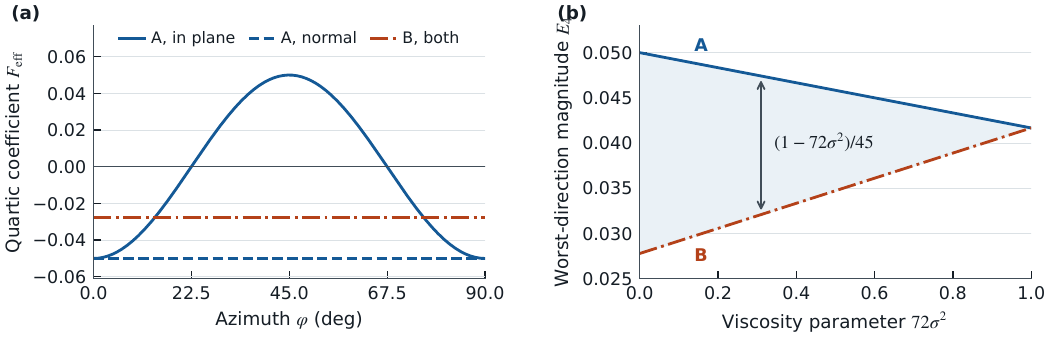}
	\caption{Analytical quartic coefficients. (a) In-plane and normal polarizations for a wave propagating in the $xy$ plane in the limit $\sig\to0^+$; the two branches of \Bmodel{} coincide. (b) Maximum magnitude over all orthonormal wave and polarization pairs as a function of $72\sig^2$, where the gap between the two models is $(1-72\sig^2)/45$ and the values at zero denote the $\sig\to0^+$ limits.}
	\label{fig:bounds}
\end{figure}

\subsection{Removing the angular dependence at fourth order}

We set $a=g/(\sig s_{21})$ and $U_4=\sum_i n_i^4$, and let $\delta\phi_j$ denote the perturbation to the kinetic coefficient relative to the zero-target scheme at identical relaxation rates. From Eqs.~\eqref{eq:K} and \eqref{eq:kin},
\begin{align}
\delta\phi_1&=-\Lop\mx u/s_{21},\nonumber\\
\delta\phi_2&=\kt\mx\Lop\mx u/s_{21}.
\end{align}
Because only the rank-two part of $\delta\phi_3$ contributes to $u\T\mx\delta\phi_3$, setting $w=\cs^2W$ reduces the resulting shift in Eq.~\eqref{eq:four-solv} to
\begin{equation}
\sig\cs^4\Delta F=
\frac{w\T(\alpha\oP_{3a}+\beta\oP_{3b})\mx\Lop\mx u}{s_{21}} .
\label{eq:deltaF-op}
\end{equation}
To evaluate this contraction, let $M_d$ and $M_o$ extract the diagonal and mixed components of Eq.~\eqref{eq:lift-discrete} at $g=1$ in unnormalized coordinates. Accounting for the Hermite norms gives $\Lop=3g(M_d+M_o)/\sqrt{2}$ on the normalized deviatoric subspace. Consequently, the coefficient of $a\alpha$ in the diagonal contribution is $3W\T\oP_{3a}\mz M_d V/\sqrt{2}$, with analogous expressions for the remaining three contractions. Applying Eq.~\eqref{eq:Z} yields
\begin{align}
\Delta F={}&3a\big[(5\alpha+\beta)P-(9\alpha+3\beta)Q\big]\nonumber\\
&+\tfrac32a\big[\alpha(5-25P+42Q-6U_4)\nonumber\\
&\hspace{14mm}+\beta(1-5P+6Q)\big],
\label{eq:deltaF}
\end{align}
where the first line arises from the diagonal pairs and the remaining two lines from the mixed components, with their relative weights fixed by Eq.~\eqref{eq:lift}.

Although the coupled collision operator is nonsymmetric, the transverse quartic operator remains symmetric. Under coordinate reflections and permutations, any antisymmetric homogeneous fourth-degree contribution to the momentum block must have entries proportional to $n_i n_j(n_i^2-n_j^2)$. Since this matrix is the difference of two dyads, each containing $\nn$ on one side, projecting onto the transverse plane from both sides annihilates it. The quadratic form $F_{\rm eff}=F+\Delta F$ therefore completely determines both transverse eigenvalues.

For propagation along $[100]$ and for the out-of-plane polarization of $[110]$, we have $P=Q=0$, whereas $U_4$ equals $1$ and $1/2$, respectively. Isotropy therefore requires $a\alpha=0$. For a nonzero lift ($a\neq 0$), this enforces $\alpha=0$, reducing $F_{\rm eff}$ to
\begin{align}
F_{\rm eff}={}&h-\tfrac16+\beta(1+3a/2)\nonumber\\
&-\beta(6+9a/2)P+(1/2+9\beta)Q .
\label{eq:reducedB}
\end{align}
Because the in-plane polarization of $[110]$ gives $(P,Q)=(1/2,1/4)$ while $[111]$ gives $(1/3,1/9)$---two linearly independent pairs---both angular coefficients must vanish. The unique nonzero-lift solution within the family~\eqref{eq:lift} is
\begin{equation}
x=\tfrac1{12},\qquad y=\tfrac1{36},\qquad a=-\tfrac43.
\end{equation}
Thus, \Bmodel{} uses
\begin{equation}
\boxed{\begin{aligned}
	s_{3a}&=\frac{12\sig}{1+6\sig},&
	s_{3b}&=\frac{36\sig}{1+18\sig},\\
	g&=-\tfrac43\sig s_{21},&
	F_{\rm eff}&=-\tfrac1{36}-m .
	\end{aligned}}
\label{eq:modelB}
\end{equation}
Both fourth-order relaxation rates remain free at this order. By contrast, setting $a=0$ recovers the isotropic zero-target solution $x=y=1/6$, for which $F=h$.

\subsection{Comparison of the two error bounds}
\label{sec:comparison}

Within their common range of validity, the difference in worst-direction quartic errors is
\begin{equation}
E_4^{\rm A}-E_4^{\rm B}
=\tfrac35(\tfrac1{12}-m)-(\tfrac1{36}+m)
=\frac{1-72m}{45}.
\label{eq:advantage}
\end{equation}
For $0<m<1/72$, \Bmodel{} therefore outperforms the sharp lower bound of the entire zero-target class~\eqref{eq:F}, with the two bounds coinciding at the endpoint $m=1/72$. Note the distinction between the two constructions: whereas Eq.~\eqref{eq:sharp} establishes a minimax bound for zero targets, Eq.~\eqref{eq:modelB} gives the unique isotropic solution within the nonzero-lift family~\eqref{eq:lift}; the minimax problem over all nonzero lifts remains open.

For a wave propagating in the $xy$ plane, let $\nn=(\cos\varphi,\sin\varphi,0)$, for which the two eigenpolarizations lie in the plane and normal to it. For \Amodel, $Q=P/2$, yielding
\begin{equation}
F_{\ppar}=-\tfrac35 h\cos(4\varphi),\qquad
F_{\pper}=-\tfrac35 h,
\label{eq:angle}
\end{equation}
whereas the two branches of \Bmodel{} coincide for all $\varphi$. Figure~\ref{fig:bounds} illustrates both this angular dependence and the worst-direction comparison across the admissible range of $m$. Finally, the nonzero residual in Eq.~\eqref{eq:modelB} shows that a direction-independent quartic error persists; thus, neither model achieves fourth-order accurate shear diffusion in the sense of canceling the $k^4$ term.

\section{Stability and the limit of sixth-order isotropy}
\label{sec:bounds}

\subsection{A weighted contraction criterion}

At rest, the normalized Hermite transformation maps the weighted population norm $\sum_i|\delta f_i|^2/w_i$ to the Euclidean norm, in which Fourier streaming is unitary. For \Amodel, the collision operator is diagonal on mutually orthogonal subspaces, so every nonconserved sector contracts whenever $0<s_j<2$. As the viscosity decreases, the contraction factor approaches unity in several sectors: in the limit $\sig\to0^+$, both $s_{3a}$ and $s_{3b}$ vanish, whereas
\begin{equation}
s_{4a}=2-4\chi(0)\sig+O(\sig^2).
\end{equation}
Consequently, the fourth-order deviatoric modes reverse sign at each collision with a slowly decaying amplitude.

For \Bmodel, normalizing the $200$ and $220$ components introduces a factor of $1/(\sqrt2\cs^2)$ into their ratio, and the same factor appears for the $110$ and $112$ components. Because the sign reversal and permutation in Eq.~\eqref{eq:lift-discrete} preserve the norm on the diagonal deviatoric subspace, the lift between the two five-dimensional subspaces has five identical singular values equal to $3|g|/\sqrt2$. Orthogonal changes of basis therefore block-diagonalize the coupled collision into five identical $2\times 2$ blocks,
\begin{equation}
C_p=\begin{pmatrix}
1-s_{21}&0\\
3s_{4a}|g|/\sqrt2&1-s_{4a}
\end{pmatrix}.
\end{equation}
Within the stated rate interval, $\id-C_p\T C_p$ is positive semidefinite if and only if
\begin{equation}
\tfrac92 s_{4a}^2 g^2\le
s_{21}(2-s_{21})s_{4a}(2-s_{4a}).
\end{equation}
Substituting $2-s_{21}=2\sig s_{21}$ and Eq.~\eqref{eq:modelB} yields
\begin{equation}
\boxed{\quad 0<s_{4a}\le\frac{2}{1+4\sig}
	\quad\Longleftrightarrow\quad \sig_{4a}\ge 2\sig .\quad}
\label{eq:contract}
\end{equation}
The sum rate $s_{4b}$ is unconstrained by this bound. Equation~\eqref{eq:contract} is necessary and sufficient for nonexpansion of the local collision in the weighted norm, and is therefore sufficient for the linear stability of periodic streaming and collision at rest; however, violating this norm criterion alone does not imply spectral instability.

Table~\ref{tab:models} summarizes both parameterizations in a unified notation. The final two rows contrast a condition on the full-space continuous generator with a norm bound on the discrete lattice: for instance, when $\sig=1/10$ and $s_{4a}=s_{4b}=1$, \Bmodel{} satisfies Eq.~\eqref{eq:contract}, even though the inverse third-order rate is $\omega_{32}=117/56>2$.

\begin{table}[tbp]
    \caption{Two parameterizations of the same D3Q27 collision operator. Here $m=\sig^2$, $s_{21}=1/(1/2+\sig)$, $s_{3a}=\sig/(\sig/2+x)$, and $s_{3b}=\sig/(\sig/2+y)$. Both models satisfy $0<s_j<2$, employ the source in Eq.~\eqref{eq:source}, and set central relaxation rates to unity above rank four. The final row lists the additional conditions required for positive continuous times in the rank-preserving loss.}
    \label{tab:models}
    \centering\small
    \setlength{\tabcolsep}{4pt}
    \renewcommand{\arraystretch}{1.22}
    \begin{tabular}{lcc}
        \toprule
        Quantity or condition & \Amodel{} & \Bmodel{}\\
        \midrule
        Range considered & $0<m\le 1/72$ & $m>0$\\
        Third-order pair $(x,y)$ & $(7/60+8m/5,\,1/12)$ & $(1/12,\,1/36)$\\
        Fourth-order target coefficient $g$ & $0$ & $-4\sig s_{21}/3$\\
        Fourth-order rates $(s_{4a},s_{4b})$ & $([1/2+\sig\chi(m)]^{-1},\,1)$ & Free at quartic order\\
        Maximum quartic error $E_4$ & $3(1/12-m)/5$ & $1/36+m$\\
        Nonexpansion at rest & All rates in the stated range & $s_{4a}\le 2/(1+4\sig)$\\
        Positive continuous times & $2/7<s_{4a}<12/7$ & $\sig<1/12$ and $-8<7s_{4a}-10s_{4b}<2$\\
        \bottomrule
    \end{tabular}
\end{table}

\subsection{An obstruction at sixth order}
\label{sec:obstruction}

One might attempt to use the two remaining fourth-order rates of \Bmodel{} to extend the isotropy of Eq.~\eqref{eq:modelB} to order $k^6$. We show that this is impossible for any positive viscosity under the closure of Sec.~\ref{sec:collision}. The proof relies solely on the four transverse modes listed in Table~\ref{tab:directions}, where directions in square brackets are understood to be normalized.

\begin{table}[tbp]
    \caption{Symmetry directions used for the sixth-order obstruction. The last column lists the deviatoric or mixed fourth-order combinations permitted by the symmetry of each mode.}
    \label{tab:directions}
    \centering\small
    \begin{tabular}{cccc}
        \toprule
        Coefficient & Wave & Polarization & Fourth order\\
        \midrule
        $G_0$&$[100]$&$[010]$&$112$\\
        $G_{\ppar}$&$[110]$&$[1\bar10]$&$202-022$\\
        $G_{\pper}$&$[110]$&$[001]$&$211+121$\\
        $G_t$&$[111]$&$[1\bar10]$&$202-022,\ 211-121$\\
        \bottomrule
    \end{tabular}
\end{table}

Each symmetry subspace contains a single conserved amplitude and excludes both the bulk and fourth-order sum modes. Put $r=\sig_{4a}$ and $\delta_j=G_j-G_0$ for $j=\ppar,\pper,t$. The coefficient recursion in Appendix~\ref{app:obstruction} then yields two independent contrasts,
\begin{align}
19440\,\delta_{\pper}
&=10r+\sig(19+360\sig-720\sig^2),\label{eq:contrast1}\\
116640(2\delta_{\ppar}-3\delta_t)
&=(360\sig+10)r\nonumber\\
&\quad+\sig(2520\sig^2-299).
\label{eq:contrast2}
\end{align}
For $0<\sig\le 1/2$, the right-hand side of Eq.~\eqref{eq:contrast1} is strictly positive because $r\ge0$ and $360\sig(1-2\sig)\ge0$. For $\sig\ge1/2$, the right-hand side of Eq.~\eqref{eq:contrast2} is strictly positive. Consequently, the two contrasts cannot vanish simultaneously for any $\sig>0$, even without imposing the stronger nonexpansion bound~\eqref{eq:contract}.

\begin{figure}[tbp]
	\centering
	\includegraphics[width=.56\linewidth]{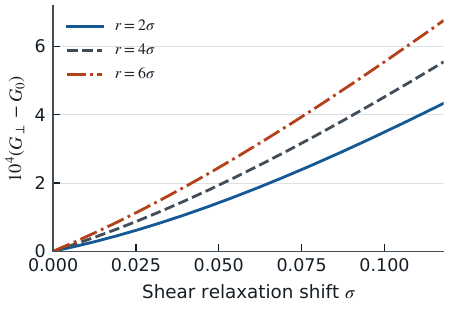}
	\caption{Sixth-order contrast in \Bmodel{} for three fixed ratios $r/\sig$. The lower curve marks the nonexpansion boundary $r=2\sig$. All curves are evaluated directly from Eq.~\eqref{eq:contrast1} over the interval common to both models.}
	\label{fig:contrast}
\end{figure}

Over the viscosity range shared with \Amodel, the first contrast yields a quantitative lower bound for any nonexpansive \Bmodel,
\begin{equation}
G_{\pper}-G_0\ge
\frac{\sig(39+360\sig-720\sig^2)}{19440}>0 .
\label{eq:gap6}
\end{equation}
Figure~\ref{fig:contrast} compares three fixed ratios $r=c\sig$, with the boundary $c=2$ attaining the lower bound~\eqref{eq:gap6}. For any fixed $c\ge2$, the contrast vanishes linearly with viscosity. Instead, the constant rate $s_{4a}=1.1$ used in our main comparisons corresponds to $r=9/22$, for which Eq.~\eqref{eq:contrast1} yields
\[
\lim_{\sig\to0^+}(G_{\pper}-G_0)=\frac{1}{4752}.
\]
Because the $k^4$ coefficient in $\log\mu$ vanishes with $\sig$, this residual sixth-order splitting becomes relatively more prominent at low viscosity. Note, however, that comparing these asymptotic coefficients does not rank the errors at fixed $k$, nor does the vanishing $\sig\to0^+$ limit for $r=c\sig$ remove the obstruction at any positive viscosity. Finally, the proof relies on the two-rate fourth-order subspace, the lift in Eq.~\eqref{eq:modelB}, and unit relaxation at ranks five and six.

\section{Numerical verification}
\label{sec:tests}

Sections~\ref{sec:testwave}--\ref{sec:testtranslation} present measurements of shear-wave decay at rest and under translation, accompanied by a Fourier analysis of fourth-order relaxation. Section~\ref{sec:testabc} compares a decaying three-dimensional flow in two orientations, and Sec.~\ref{sec:testtgv} examines velocity convergence, energy decay, and shell spectra in the Taylor--Green vortex.

We employ the periodic D3Q27 update at $\rho_0=1$ with $\bfF=0$ and constant kinematic viscosity $\nu$. The five collision models listed in Table~\ref{tab:comparators} share the same shear relaxation rate $s=(1/2+\nu/\cs^2)^{-1}$ and the same equilibrium defined in Eq.~\eqref{eq:eq}. The equilibrium coefficients are generated recursively from $a^{\rm eq}_{000}=\rho$ via
\begin{equation}
a^{\rm eq}_{\alpha+\bm e_j}=u_j a^{\rm eq}_{\alpha},
\qquad \alpha_j<2,\qquad j=x,y,z,
\label{eq:testeq}
\end{equation}
where $\bm e_j$ increments index $j$ by one. This recursion retains every supported coefficient through $222$, even in the Bhatnagar--Gross--Krook (BGK) model~\cite{BGK1954}. The equilibrium expansion order is therefore held fixed across all models, isolating differences in the treatment of the nonequilibrium part.

\begin{table}[tbp]
    \caption{Collision models evaluated in the numerical tests. The common shear relaxation rate is $s_{21}=s$. Each entry in the last column denotes the relaxation rate applied to both ranks five and six. The auxiliary runs in Sec.~\ref{sec:testtgv} modify only $s_{22}$ and the corresponding factor in the source term. Only \Bmodel{} uses the target in Eq.~\eqref{eq:lift-discrete}.}
    \label{tab:comparators}
    \centering\small
    \renewcommand{\arraystretch}{1.18}
    \begin{tabular}{lccccc}
        \toprule
        Model & $s_{22}$ & $(s_{3a},s_{3b})$ & $(s_{4a},s_{4b})$ & $g$ & $s_5=s_6$\\
        \midrule
        BGK & $s$ & $(s,s)$ & $(s,s)$ & $0$ & $s$\\
        RR-LB & $s$ & $(1,1)$ & $(1,1)$ & $0$ & $1$\\
        MRT-RLB (reference) & $1$ & $(1.2,1.2)$ & $(1.1,1.1)$ & $0$ & $1$\\
        \Amodel{} & $1$ & Eq.~\eqref{eq:modelA} & Eq.~\eqref{eq:modelA} & $0$ & $1$\\
        \Bmodel{} & $1$ & Eq.~\eqref{eq:modelB} & $(1.1,1.1)$ & $-4\sig s/3$ & $1$\\
        \bottomrule
    \end{tabular}
\end{table}

The uncorrected BGK update is $\bar f_i^*=f_i^{\rm eq}+(1-s)(\bar f_i-f_i^{\rm eq})$. In particular, the incoming fifth- and sixth-order deviations persist with a factor of $1-s$; applying Eq.~\eqref{eq:highercollision27} here would inadvertently regularize this reference model. For recursive regularization (RR-LB), all central nonequilibrium coefficients of rank three and above relax at unit rate. With $s_{22}=s$ and $\Delta=0$, Eq.~\eqref{eq:rrlimit} then recovers the unforced isothermal recursion of Malaspinas~\cite{Malaspinas2015,Coreixas2019}. The MRT-RLB reference decouples the bulk relaxation rate and retains nonzero third- and fourth-order deviations. For \Bmodel{}, the two fourth-order rates are held at their reference values, which satisfy Eq.~\eqref{eq:contract} over the common range $0<\sig^2\le1/72$.

\paragraph{Which rates admit positive continuous times?}
For \Amodel{}, the third-order condition in Eq.~\eqref{eq:admissible} holds throughout its parameter range. With $s_{4b}=1$, the fourth-order condition reduces to $2/7<s_{4a}<12/7$. For the wave tests at $\sig=0.10$, $0.05$, and $0.02$, the corresponding values of $s_{4a}$ are $1.2660$, $1.4783$, and $1.7382$, the last of which falls outside this interval. The ABC and low-Reynolds-number Taylor--Green tests yield $s_{4a}=1.9349$, whereas at $\mathrm{Re}=1600$ the three Taylor--Green grids (in order of increasing resolution) yield $1.9916$, $1.9833$, and $1.9669$. Consequently, all of these flow tests operate \Amodel{} as a discrete collision outside the positive continuous image.

An alternative choice is $s_{4b}=s_{4a}$, for which $7s_{4a}-10s_{4b}=-3s_{4a}$ satisfies Eq.~\eqref{eq:admissible}. Because $y=1/12$ yields $K_b=0$ in Eq.~\eqref{eq:Kb}, the shear expansion remains unchanged through $k^6$, while the sum mode now persists with a factor of $1-s_{4a}$ instead of being eliminated at each collision. For \Bmodel{}, the third-order condition requires $\sig<1/12$; thus, the wave case at $\sig=0.10$ violates this condition even when the fourth-order rates are equal. Note that these admissibility criteria concern only the rank-preserving part of the collision; the consequences for stability are examined in Sec.~\ref{sec:tgcontrols}.

Unless otherwise stated, each collision model receives the increment $\Delta$ defined in Eq.~\eqref{eq:source}, evaluated using centered differences of $\rho u_\gamma^3$ at the incoming time level. In a population-based implementation of BGK, the equivalent contribution to $\bar f_i^*$ is obtained from Eq.~\eqref{eq:recons} using only the fixed-frame image of $\Delta$,
\begin{equation}
\delta A^{(n)}=\binom n2\bu^{\otimes(n-2)}\odot\Delta,
\qquad 2\le n\le6 .
\label{eq:testsource}
\end{equation}
The same frame shift is implicit in the other four updates. Adding this increment once preserves a common source convention across all models, even though the bulk factors in Eq.~\eqref{eq:source} differ. For RR-LB, the tensor entering Eq.~\eqref{eq:rrlimit} is therefore
\begin{equation}
B^{(2)}=(1-s)c^{(2)}+\Delta.
\label{eq:rrcorrected}
\end{equation}
The translation test compares each corrected model with its source-free counterpart.

\subsection{Directional shear-wave decay}
\label{sec:testwave}

\subsubsection{Initial data and discrete evolution}

We initialized the populations at equilibrium with uniform density and a transverse velocity perturbation
\begin{equation}
\bu(\bx,0)=a\,\ee\sin(\bm k\cdot\bx),\qquad
\bm k=\frac{2\pi}{N}\bm\ell,\quad
\ee\cdot\bm k=0,\quad |\ee|=1 .
\label{eq:testwave}
\end{equation}
Here $N$ is the side length of the periodic cube in lattice units and $k=|\bm k|$. We considered $N=64$, $128$, $256$, and $512$ at each of $\sig=0.02$, $0.05$, and $0.10$. Each of the 20 integer pairs satisfying $1\le\ell_x\le5$ and $0\le\ell_y\le\ell_x$ defines a wave vector $(\ell_x,\ell_y,0)$ with two polarizations,
\begin{align}
\ee_\parallel&=(-\ell_y,\ell_x,0)/\sqrt{\ell_x^2+\ell_y^2},\nonumber\\
\ee_\perp&=(0,0,1).
\end{align}
We also included the body-diagonal wave $(1,1,1)$ with polarization $(1,-1,0)/\sqrt2$. Across five collision models and two amplitudes, $a/\cs=10^{-5}$ and $5\times10^{-6}$, these 41 wave--polarization pairs yield 4920 runs. Unless stated otherwise, we report results for the larger amplitude.

A single plane wave permits an exact reduction of spatial storage. Let $d=\gcd(N,\ell_x,\ell_y,\ell_z)$, $P=N/d$, and $\bm b=\bm\ell/d$. All lattice nodes sharing the same phase index $p=\bm b\cdot\bx\bmod P$ have identical initial populations, and this invariance is preserved under collision, the centered-difference evaluation of $\Delta$, and streaming. In particular,
\begin{equation}
\bar f_i(p,t+1)=\bar f_i^*(p-\bm b\cdot\bxi_i\bmod P,t).
\label{eq:phasestream}
\end{equation}
The cubic derivative along direction $j$ uses phase neighbors $p\pm b_j$ at unit physical grid spacing. This exact reduction retains all 27 discrete velocities and the full nonlinear collision, including any higher harmonics generated during the evolution. To resolve the small perturbations, the double-precision solver stores deviations from the uniform rest populations.

\begin{figure}[tbp]
	\centering
	\includegraphics[width=.96\textwidth]{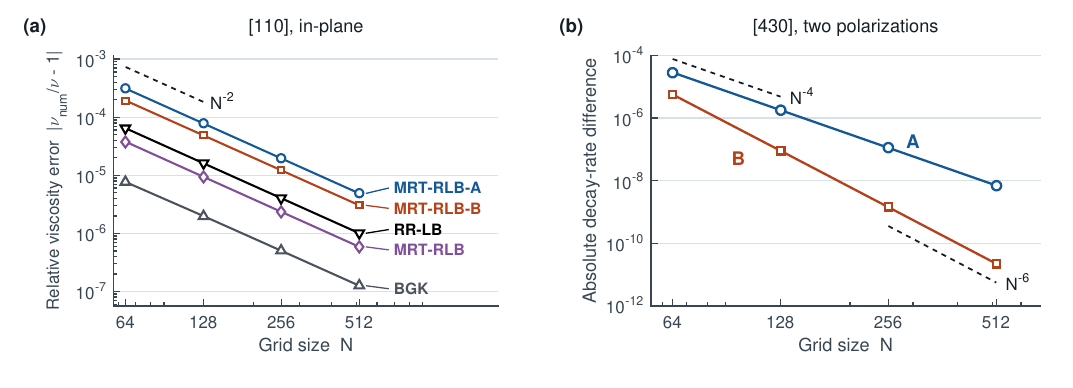}
	\caption{Directional shear-wave decay at $\sig=0.05$ and $a/\cs=10^{-5}$. (a) Absolute relative viscosity error for the in-plane polarization of $(1,1,0)$. (b) Absolute difference between the two fitted decay rates for $(4,3,0)$. Dashed segments indicate power-law scalings in $N$ at fixed integer wave vector.}
	\label{fig:testdecay}
\end{figure}

\subsubsection{Decay rates and checks on the measurement}

The continuum amplitude decays as $a\exp(-\nu k^2t)$. We measured the complex amplitude of the fundamental mode,
\begin{align}
a_{\ee}(t)
&=\frac{2}{N^3}\sum_{\bx}[\ee\cdot\bu(\bx,t)]e^{-\ii\bm k\cdot\bx}\nonumber\\
&=\frac{2}{P}\sum_{p=0}^{P-1}[\ee\cdot\bu(p,t)]e^{-2\pi\ii p/P}.
\label{eq:testamp}
\end{align}
Each simulation ran for $\lfloor1/(\nu k^2)\rfloor$ time steps. We sampled 121 equally spaced times (rounded to the nearest step), or recorded every step if fewer were available. The decay rate $\Gamma$ was obtained as the negative least-squares slope of $\log|a_{\ee}|$ versus $t$ over the window $0.2\le\nu k^2t\le1$; of the 591,940 recorded samples, 471,200 fell within this interval. An independent MATLAB fit to the raw data reproduced these rates to within a relative difference of $1.01\times10^{-13}$, while halving $a$ altered $\Gamma$ by at most $1.05\times10^{-11}$ in relative terms.

As an independent verification, we computed the shear eigenvalue $\mu$ of the linearized 27-population update at each finite wave vector, using reflection symmetry to isolate the appropriate polarization sector. The maximum relative difference between $\Gamma$ and $-\log|\mu|$ was $3.51\times10^{-5}$, attained on the $64^3$ grid for the in-plane $(5,5,0)$ mode of BGK. Shifting the start of the fit to $\nu k^2t=0.4$ reduced this maximum across the entire dataset to $6.19\times10^{-7}$. Because the original fitting window already yielded a maximum below $1.34\times10^{-9}$ for $N\ge128$, we retained it throughout.

To verify Eq.~\eqref{eq:phasestream} independently, we also evolved the populations on a full $32^3$ grid for three steps at $\sig=0.10$ and $a/\cs=0.03$. This comparison included the nonprimitive mode $(4,2,0)$, the body-diagonal mode, and the out-of-plane $(2,1,0)$ mode, both with and without the cubic correction. Across all five models, the maximum absolute difference in the complex amplitudes over $t=0$, $1$, $2$, and $3$ was $6.70\times10^{-16}$.

\subsubsection{Viscosity error and polarization splitting}

The apparent viscosity $\nu_{\rm num}=\Gamma/k^2$ satisfies
\begin{align}
\frac{\nu_{\rm num}}{\nu}-1
&=-\cs^2 F_{\rm eff} k^2+\frac{G}{\nu}k^4+O(k^6).
\label{eq:testdecay}
\end{align}
Figure~\ref{fig:testdecay}(a) confirms second-order convergence of this relative error for all five models. For this particular wave, BGK exhibits the smallest error: Eq.~\eqref{eq:F} gives $F=-m/2$ for the in-plane $(1,1,0)$ BGK mode, which equals only $-0.00125$ at $\sig=0.05$, compared with an axial value of $-0.2475$. Thus, a single favorable propagation direction provides little indication of the worst-case angular error.

For an in-plane wave vector at angle $\varphi$ to the $x$ axis, Eq.~\eqref{eq:angle} predicts for \Amodel{}
\begin{equation}
\Gamma_\parallel-\Gamma_\perp
=-\tfrac35\sig\cs^4 h(1-\cos4\varphi) k^4+O(k^6).
\label{eq:testsplit}
\end{equation}
For \Bmodel{}, the quartic term cancels in this difference. Defining $D_N=|\Gamma_\parallel-\Gamma_\perp|$ for $\bm\ell=(4,3,0)$, the measured convergence orders $\log_2(D_{256}/D_{512})$ at $\sig=0.05$ were $3.9998$ for \Amodel{} and $5.9982$ for \Bmodel{} [Fig.~\ref{fig:testdecay}(b)], with finest-grid values of $D_{512}=7.04\times10^{-9}$ and $2.23\times10^{-11}$, respectively. Changing the propagation direction at fixed wavenumber $k=10\pi/N$, from $(5,0,0)$ to $(4,3,0)$ with in-plane polarization, produced absolute rate differences of $7.04\times10^{-9}$ and $7.49\times10^{-12}$, respectively. These results clearly separate sixth-order anisotropic splitting from the second-order viscosity convergence shared by both models.

\begin{figure}[tbp]
	\centering
	\includegraphics[width=.96\textwidth]{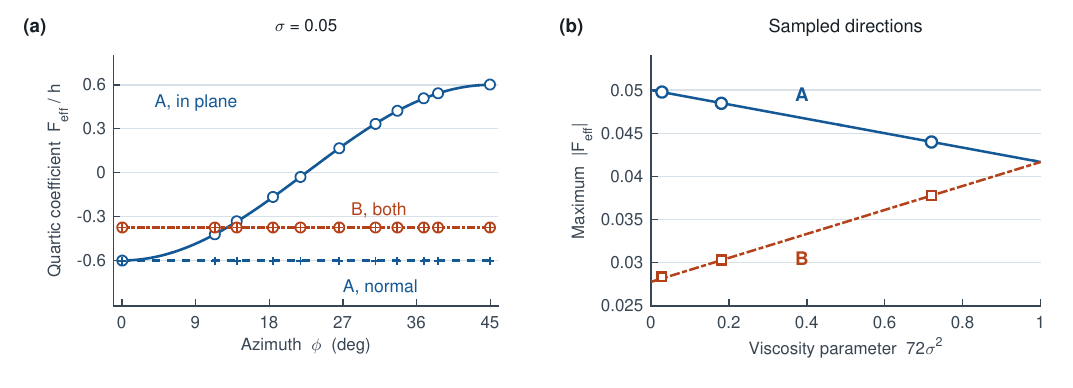}
	\caption{Angular dependence of the extrapolated quartic coefficient. (a) Circles and plus signs denote the in-plane and normal polarizations, respectively, which overlap for \Bmodel{}. Lines show Eqs.~\eqref{eq:angle} and \eqref{eq:modelB}. (b) Sampled maxima for \Amodel{} (circles) and \Bmodel{} (squares) compared with the analytical bounds. Each data point is based on 23 distinct wave--polarization pairs.}
	\label{fig:testangles}
\end{figure}

\subsubsection{Angular variation of the quartic coefficient}

For each fixed integer wave vector and polarization, we fitted $-3(\nu_{\rm num}/\nu-1)/k^2$ against $k^2$ across the three finest grids; Eq.~\eqref{eq:testdecay} identifies the intercept as an estimate $\widehat F$ of $F_{\rm eff}$. To weight each direction equally, we retained the 11 coprime planar pairs (both polarizations) together with the body-diagonal case, yielding a sampled maximum $\widehat E_4=\max|\widehat F|$ over 23 observations at each $\sig$.

\begin{table}[tbp]
    \caption{Maximum magnitude of the extrapolated quartic coefficient over the sampled directions and polarizations at $a/\cs=10^{-5}$. For comparison, the last two rows list the analytical maxima over all orientations.}
    \label{tab:measured}
    \centering\small
    \begin{tabular}{lccc}
        \toprule
        Model & $\sig=0.02$ & $\sig=0.05$ & $\sig=0.10$\\
        \midrule
        BGK & 0.249601 & 0.247500 & 0.240000\\
        RR-LB & 0.230401 & 0.202500 & 0.160000\\
        MRT-RLB & 0.237068 & 0.219167 & 0.193334\\
        \Amodel{} & 0.049761 & 0.048500 & 0.044000\\
        \Bmodel{} & 0.028335 & 0.030289 & 0.037778\\
        \midrule
        $3h/5$ (A) & 0.049760 & 0.048500 & 0.044000\\
        $1/36+m$ (B) & 0.028178 & 0.030278 & 0.037778\\
        \bottomrule
    \end{tabular}
\end{table}

Figure~\ref{fig:testangles}(a) resolves the predicted $\cos4\varphi$ dependence for the in-plane branch of \Amodel{}, whereas the two branches of \Bmodel{} coincide to within plotting accuracy. The sampled maxima in Table~\ref{tab:measured} closely track the viscosity dependence predicted by Eq.~\eqref{eq:advantage} [Fig.~\ref{fig:testangles}(b)]. At $\sig=0.05$, the measured maximum drops from $0.048500$ for \Amodel{} to $0.030289$ for \Bmodel{}, a reduction of approximately $37.55\%$.

Among these 23 pairs, the largest discrepancy for \Bmodel{} occurs at $\sig=0.02$ for the normal polarization of $(5,4,0)$, with an absolute deviation from the analytical prediction of $1.57\times10^{-4}$ for the three-grid fit and $1.99\times10^{-5}$ when using only $N=256$ and $512$. This sensitivity to the fitting range is consistent with the higher-order terms in $k$ in Eq.~\eqref{eq:testdecay}. While this extrapolation verifies the leading angular error along the sampled directions, the all-direction bound follows from the analysis in Secs.~\ref{sec:modelA} and \ref{sec:modelB}.

\subsection{Fourth-order relaxation sensitivity}
\label{sec:testsensitivity}

\subsubsection{Extracting the sixth-degree term}

Because the spherical criterion in Eq.~\eqref{eq:inner} involves the coupling between the two transverse polarizations, a single decay rate does not suffice to determine it. We therefore computed the full transverse growth matrix directly from the linearized D3Q27 update. With $J$ denoting the $27\times27$ collision Jacobian at rest, the one-step Fourier operator is
\begin{equation}
\mathsf A(k,\nn)=\diag_i\!\left(e^{-\ii k\nn\cdot\bxi_i}\right)J .
\label{eq:testampmat}
\end{equation}
We constructed the kinetic columns of $J$ by applying the recurrence from Sec.~\ref{sec:testwave} to unit Hermite inputs, noting that mass and momentum are conserved and that the cubic correction has zero derivative at rest.

For each direction $\nn$, we represented the two shear modes jointly in a fixed orthonormal basis of transverse momentum (Appendix~\ref{app:extraction}) and formed, from their growth matrix $L_T$,
\begin{align}
M(k)&=\frac{L_T(k,\nn)+\nu k^2\id}{k^4},\nonumber\\
\widehat R(k,\nn)&=\frac{4[M(k/2)-M(k)]}{3\sig\cs^6 k^2}.
\label{eq:testr}
\end{align}
This difference cancels the quartic term without invoking its analytical value. Evaluating $L_T$ at $k=0.16$, $0.08$, $0.04$, and $0.02$ yields three estimates of $R$ with leading error $O(k^2)$; a quadratic fit in $k^2$ to each matrix entry then gives the intercept
\begin{equation}
\widehat R_{\rm ext}
=\frac{\widehat R(0.16)-20\widehat R(0.08)+64\widehat R(0.04)}{45}.
\label{eq:ext6}
\end{equation}
This extrapolation is performed prior to evaluating any norm or directional contrast.

\begin{figure}[tbp]
	\centering
	\includegraphics[width=.99\textwidth]{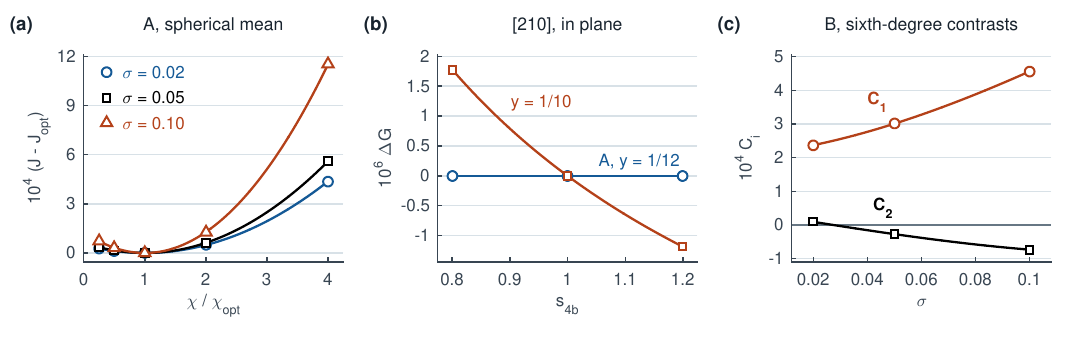}
	\caption{Fourth-order relaxation sensitivity. Symbols denote extrapolations from the discrete Fourier operator, and curves show the analytical predictions. (a) Increase in the spherical objective for \Amodel{} relative to its value at $\chi_{\rm opt}$, evaluated over $24\times64$ directions. (b) Change in the sixth-degree coefficient of the in-plane $[210]$ mode relative to $s_{4b}=1$ at $\sig=0.05$; the two symbols at $s_{4b}=1$ coincide. (c) Independent contrasts $C_1=\delta_{\pper}$ and $C_2=2\delta_{\ppar}-3\delta_t$ for \Bmodel{} with $s_{4a}=s_{4b}=1.1$.}
	\label{fig:testB}
\end{figure}

\subsubsection{Optimal fourth-order rate of \Amodel}

We retained the third-order relaxation rates from Eq.~\eqref{eq:thirdA} together with $s_{22}=s_{4b}=1$. For each viscosity considered in Sec.~\ref{sec:testwave}, we set $s_{4a}=(1/2+\chi\sig)^{-1}$ and sampled
\begin{equation}
\chi/\chi_{\rm opt}\in\{1/4,1/2,1,2,4\},
\qquad \chi_{\rm opt}=\chi(m)\ \text{in Eq.~\eqref{eq:chi}} .
\label{eq:testchi}
\end{equation}
For any measured matrix field $U$, we evaluated
\begin{equation}
\mathcal J[U]=\tfrac12\sum_\ell w_\ell
\tr[U(\nn_\ell)^\dagger U(\nn_\ell)] ,
\qquad \sum_\ell w_\ell=1,
\label{eq:testnorm}
\end{equation}
where $\dagger$ denotes the conjugate transpose. The spherical quadrature used 12 Gauss--Legendre nodes in $\cos\theta$ and 32 uniform azimuthal nodes, and was repeated with both counts doubled.

Both the location of the minimum and the curvature can be tested independently. Completing the square in Eq.~\eqref{eq:R} gives
\begin{align}
\spher{R}{R}-\spher{R_*}{R_*}
&=a_2(\chi-\chi_{\rm opt})^2,\nonumber\\
a_2&=q^4\spher{K_0}{K_0},\qquad q=1+48m ,
\label{eq:testparabola}
\end{align}
where $R_*=R(\chi_{\rm opt})$. At each $\sig$, we fitted an unconstrained quadratic to the five measured values of $\mathcal J$, prescribing neither the vertex nor the quadratic coefficient.

\begin{table}[tbp]
    \caption{Minimum of the measured spherical objective for \Amodel{} on the $24\times64$ quadrature rule. The last column reports the relative error of the fitted quadratic coefficient in parts per million.}
    \label{tab:testB}
    \centering\small
    \begin{tabular}{ccccc}
        \toprule
        $\sig$ & $\chi_{\rm opt}$ & $\chi_{\rm fit}$ & $s_{4a,\rm fit}$ & $10^6(a_{2,\rm fit}/a_2-1)$\\
        \midrule
        0.02 & 3.764745 & 3.764772 & 1.738237 & $-1.37$\\
        0.05 & 3.528633 & 3.528638 & 1.478345 & $-0.94$\\
        0.10 & 2.898798 & 2.898798 & 1.266015 & $-0.80$\\
        \bottomrule
    \end{tabular}
\end{table}

At $\sig=0.02$, the relative error of the fitted vertex on the finer quadrature rule decreased from $1.24\times10^{-3}$ at $k=0.16$ to $6.52\times10^{-5}$ at $k=0.04$, and further to $7.19\times10^{-6}$ after extrapolation---the largest relative vertex error among the three viscosities on this rule (Table~\ref{tab:testB}). Doubling the quadrature counts altered the extrapolated vertex by less than $5.5\times10^{-7}$ in relative terms. Figure~\ref{fig:testB}(a) illustrates the rise of the objective on either side of the predicted minimum.

We also evaluated the analytical matrix from Eqs.~\eqref{eq:R} and \eqref{eq:R0} at the same quadrature nodes. Across both angular rules and all 15 parameter pairs, the largest absolute entrywise discrepancy after extrapolation---including both off-diagonal entries---was $8.09\times10^{-7}$.

\subsubsection{Sum mode and directional contrasts}

To isolate the effect of $s_{4b}$, we fixed $s_{4a}$ at its theoretical optimum and varied $s_{4b}=0.8$, $1$, and $1.2$. For the in-plane $[210]$ branch with polarization $[1\bar20]$, Eq.~\eqref{eq:Kb} predicts
\begin{equation}
\Delta G=G(s_{4b})-G(1)
=\left(\frac1{s_{4b}}-1\right)\frac{16}{625}
\left(y-\frac1{12}\right)^2 .
\label{eq:testsumb}
\end{equation}
Here, $G$ is obtained by multiplying the extrapolated matrix entry for that polarization by $\sig\cs^6$. For \Amodel{}, $y=1/12$, and the largest measured $|\Delta G|$ was $1.34\times10^{-10}$ in double precision, dropping to $1.13\times10^{-13}$ when the same four wavenumbers were evaluated to 65 decimal digits; this residual is governed by numerical cancellation in Eq.~\eqref{eq:testr}.

As a control test, we changed only $y$ to $1/10$. At $\sig=0.05$, the measured changes were $1.778\times10^{-6}$ and $-1.185\times10^{-6}$ for $s_{4b}=0.8$ and $1.2$, respectively [Fig.~\ref{fig:testB}(b)], confirming that this wave detects sum-mode sensitivity once the cancellation in \Amodel{} is removed.

For \Bmodel{}, we set $s_{4a}=s_{4b}=1.1$ and computed all four branches of Table~\ref{tab:directions} at a common $k$. Defining $\delta_j=G_j-G_0$, we formed the contrasts $C_1=\delta_{\pper}$ and $C_2=2\delta_{\ppar}-3\delta_t$. As $\sig$ increased from $0.02$ to $0.10$, $C_1$ rose from $2.3710\times10^{-4}$ to $4.5632\times10^{-4}$, whereas $C_2$ changed sign [Fig.~\ref{fig:testB}(c)]. Both agreed with Eqs.~\eqref{eq:contrast1} and \eqref{eq:contrast2} to within an absolute error of $4.89\times10^{-10}$. In particular, the nonzero value of $C_1$ resolves the sixth-degree anisotropy remaining behind the isotropic quartic coefficient.

\subsection{Galilean invariance of an advected shear wave}
\label{sec:testtranslation}

\begin{figure}[tbp]
	\centering
	\includegraphics[width=.99\textwidth]{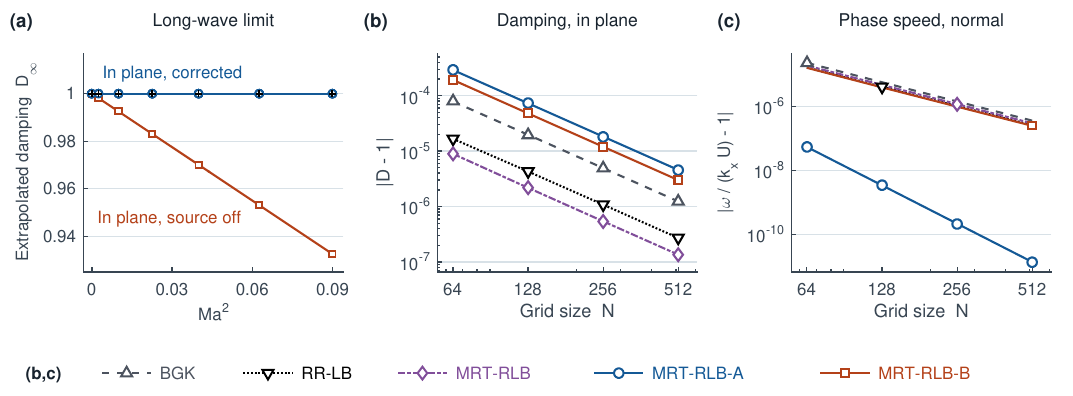}
	\caption{Shear-wave advection at $\sig=0.05$ and $a/\cs=10^{-5}$. (a) Long-wave damping versus squared background Mach number. Squares and circles denote the in-plane measurements without and with the cubic source, respectively, while black crosses denote the normal polarization for both source settings; the five collision models coincide to plotting accuracy, and lines show Eq.~\eqref{eq:advectedtest}. (b) In-plane damping error and (c) normal-polarization relative phase-speed error at $\mathrm{Ma}=0.30$ with the source enabled. In (c), the markers on the four closely spaced curves are staggered, and the lines span all four grids.}
	\label{fig:testC}
\end{figure}

\subsubsection{Separating damping from advection}

A uniform translation shifts the frequency of a continuum shear wave while leaving its damping rate unchanged. Whereas Nie \emph{et al.}~\cite{Nie2008Galilean} measured viscosity from the decay of a translated shear wave with an axial wave vector, we test both damping and phase for an oblique wave by adding $U\bm e_x$ to the initial velocity in Eq.~\eqref{eq:testwave}. Setting $\bm\ell=(1,1,0)$, $\ee_\parallel=(1,-1,0)/\sqrt2$, and $\ee_\perp=(0,0,1)$, with $\kappa=k_x=k_y=2\pi/N$ and $k=\sqrt2\,\kappa$, the continuum perturbation takes the form
\begin{equation}
\delta\bu=a\,\ee\,e^{-\nu k^2t}\sin(\bm k\cdot\bx-\kappa Ut).
\label{eq:advected}
\end{equation}
The normal polarization serves as a control at the same $k$ and $U$ as the in-plane wave.

At $\sig=0.05$, we used $N=64$, $128$, $256$, and $512$, along with seven background Mach numbers $\mathrm{Ma}=U/\cs$ ranging from $0$ to $0.30$ in steps of $0.05$. Each of the five collision models in Table~\ref{tab:comparators} was tested both with and without the source in Eq.~\eqref{eq:source}. Combining these settings with the two polarizations and two perturbation amplitudes, $a/\cs=10^{-5}$ and $5\times10^{-6}$, yielded 1120 runs, for which we report results at the larger amplitude. Throughout, populations were stored relative to the uniform equilibrium at $U\bm e_x$.

Applying Eq.~\eqref{eq:testamp} to $\bu-U\bm e_x$, we fitted $\log|a_{\ee}|$ and the unwrapped phase over $0.2\le\nu k^2t\le1$ with free intercepts and slopes $-\Gamma$ and $-\omega$, respectively. With 481 samples per run, the maximum phase step between samples was $0.884~\mathrm{rad}$. The normalized diagnostics $\mcD=\Gamma/(\nu k^2)$ and $\epsilon_\omega=\omega/(\kappa\cs)-\mathrm{Ma}$ remain well defined at $U=0$.

\subsubsection{Long-wave damping}
\label{sec:moving}

The choice of an oblique wave is motivated by the diagonal cubic defect. For an unforced uniform flow with unit density and velocity $\bm U$, linearizing Eq.~\eqref{eq:cubicgrad} with $\bm j=\rho\bu$ and $\bm k=k\nn$ gives
\begin{equation}
\delta d_\gamma=\ii k n_\gamma
(3U_\gamma^2\delta j_\gamma-2U_\gamma^3\delta\rho).
\label{eq:dd}
\end{equation}
A centered difference replaces $kn_\gamma$ with $\sin(kn_\gamma)$ without altering the leading term. Because $\delta\rho$ vanishes at leading order for a shear wave, projecting the uncorrected flux~\eqref{eq:flux} via $\mathsf P_T=\id-\nn\nn\T$ eliminates the isotropic part and yields the excess growth operator
\begin{equation}
3\sig k^2\mathsf P_T\diag(n_i^2U_i^2)\mathsf P_T .
\label{eq:obliquedamping}
\end{equation}
For $\bm U=U\ee_x$, this operator has at most one nonzero eigenvalue, $3\sig k^2U^2n_x^2(1-n_x^2)$. Since $\nu=\sig/3$, the two uncorrected damping ratios satisfy
\begin{equation}
\lim_{k\to0}\{\mcD_1,\mcD_2\}
=\{1-9U^2n_x^2(1-n_x^2),\,1\}.
\label{eq:translation}
\end{equation}
The deficit peaks at $n_x^2=1/2$ and vanishes for $n_x^2=0$ or $1$. Including Eq.~\eqref{eq:source} restores both limits to unity, although finite-wavenumber errors may still remain.

Let $\mcD_\infty$ denote the intercept of a linear fit of $\mcD$ against $k^2$ over the three finest grids. For the $[110]$ wave, Eq.~\eqref{eq:translation} with $n_x^2=1/2$ predicts identical limits for all five collision models:
\begin{equation}
(\mcD_{\infty,\parallel},\mcD_{\infty,\perp})=
\begin{cases}
(1-\tfrac34\mathrm{Ma}^2,1),&\Delta=0,\\
(1,1),&\text{with Eq.~\eqref{eq:source}} .
\end{cases}
\label{eq:advectedtest}
\end{equation}
At $\mathrm{Ma}=0.30$, the uncorrected in-plane damping deficit was $6.75\%$, with the extrapolated values for the five models differing from $0.9325$ by at most $1.23\times10^{-8}$; with the correction enabled, the maximum deviation from unity was $1.04\times10^{-8}$ [Fig.~\ref{fig:testC}(a)].

Fitting $\mcD_\infty$ linearly against $\mathrm{Ma}^2$ with a free intercept for each collision model, polarization, and source setting, all slopes agreed with the predicted values of $-3/4$ or $0$ to within $2.22\times10^{-7}$. The largest deviation of $\mcD_{\infty,\perp}$ from unity was $8.69\times10^{-8}$, which decreased to $1.03\times10^{-8}$ when restricted to $N=256$ and $512$, consistent with residual higher-order terms in $k$.

\subsubsection{Finite-wavenumber errors}

Even with the source correction enabled, the two observables exhibit distinct convergence behavior. At $\mathrm{Ma}=0.30$, the in-plane damping error decreased at second order for all five collision models [Fig.~\ref{fig:testC}(b)], whereas the relative phase-speed error of the normal polarization converged at fourth order for \Amodel{} and at second order for the remaining four models [Fig.~\ref{fig:testC}(c) and Table~\ref{tab:testC}].

\begin{table}[tbp]
    \caption{Corrected waves at $\mathrm{Ma}=0.30$. Signed errors $E_D=\mcD_\parallel-1$ and $E_\omega=\omega_\perp/(\kappa U)-1$ are evaluated at $N=512$, and the convergence orders $p_D$ and $p_\omega$ are computed from the absolute errors at $N=256$ and $512$.}
    \label{tab:testC}
    \centering\small
    \begin{tabular}{lrrrr}
        \toprule
        Model & $10^6E_D$ & $p_D$ & $E_\omega$ & $p_\omega$\\
        \midrule
        BGK & $1.234$ & $2.0000$ & $-3.653\times10^{-7}$ & $2.0014$\\
        RR-LB & $-0.271$ & $1.9977$ & $-2.636\times10^{-7}$ & $2.0009$\\
        MRT-RLB & $0.135$ & $2.0023$ & $-3.013\times10^{-7}$ & $2.0011$\\
        \Amodel{} & $-4.561$ & $1.9998$ & $-1.336\times10^{-11}$ & $4.0003$\\
        \Bmodel{} & $2.993$ & $2.0004$ & $-2.512\times10^{-7}$ & $2.0027$\\
        \bottomrule
    \end{tabular}
\end{table}

Reflection symmetry in $z$ excludes the linearized cubic source from the normal branch, for which Appendix~\ref{app:phase} gives
\begin{equation}
\epsilon_{\omega,\perp}
=\tfrac13(y-\tfrac1{12})\mathrm{Ma}^3\kappa^2+O(\kappa^4).
\label{eq:normalphase}
\end{equation}
Thus, the choice $y=1/12$ that eliminates the sum-mode contribution in Eq.~\eqref{eq:Kb} simultaneously cancels this phase error at leading order. For the in-plane branch of \Amodel{}, by contrast, the relative phase-speed error remained second order, reaching $-1.052\times10^{-5}$ at $N=512$.

Halving $a$ altered $\mcD$ by at most $5.30\times10^{-12}$ across all 560 pairs. As an independent check, we linearized the discrete update about $U\bm e_x$ using the source symbol $\ii\sin\kappa$; the relative discrepancy between $\Gamma$ and $-\log|\mu|$ for the shear branch remained below $1.22\times10^{-9}$. Furthermore, evolving the linearized equilibrium initial condition and fitting over the same time window reproduced $\mcD$ and $\epsilon_\omega$ to within $1.52\times10^{-11}$ and $8.94\times10^{-15}$, respectively.

\subsubsection{Oblique translation and polarization coupling}
\label{sec:oblique}

To determine whether the cancellation on $[110]$ persists when the wave vector or background velocity is rotated, we write $\bm k=k\nn$, $\bm U=U\bm r$ (with $|\nn|=|\bm r|=1$), and $\omega_0=\bm k\cdot\bm U$. When $\bm r$ and $\nn$ are noncollinear, we define
\begin{equation}
\ee_2=\frac{\bm r\times\nn}{|\bm r\times\nn|},
\qquad \ee_1=\nn\times\ee_2 .
\label{eq:obliquebasis}
\end{equation}
For collinear directions, $\bm r$ in Eq.~\eqref{eq:obliquebasis} is replaced by the least aligned coordinate axis, with ties resolved in Cartesian order. The initial polarization $\ee=\ee_1\cos\alpha+\ee_2\sin\alpha$ and its orthogonal companion $\bm f=-\ee_1\sin\alpha+\ee_2\cos\alpha$ span the transverse plane, and each experiment is repeated with $\ee$ and $\bm f$ interchanged. For a given input, we denote the complex Fourier amplitudes along the input and companion basis vectors by $A$ and $B$, respectively.

\begin{figure}[tbp]
	\centering
	\includegraphics[width=.99\textwidth]{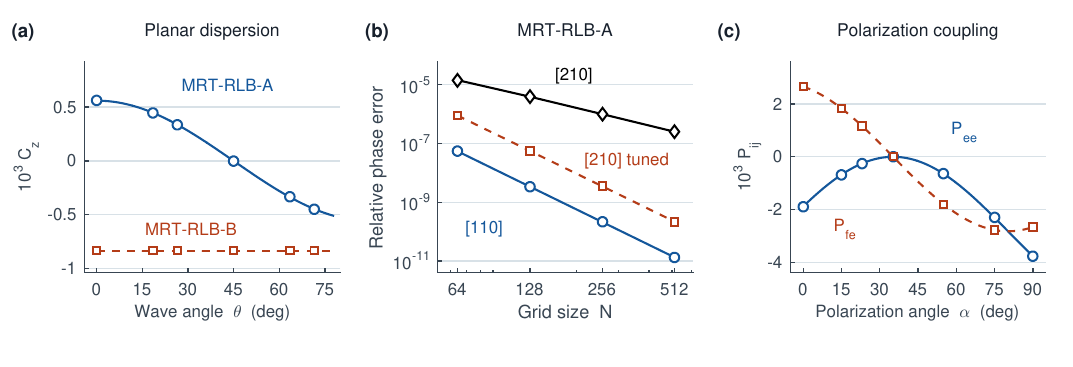}
	\caption{Directional phase errors with the cubic source at $\sig=0.05$, $\mathrm{Ma}=0.30$, and $a/\cs=10^{-5}$. (a) Coefficient of the relative phase error for $z$ polarization, with $\bm U$ along $x$ and $\nn=(\cos\theta,\sin\theta,0)$. (b) Absolute relative phase error of \Amodel{}; the black and blue curves use $\bm U$ along $x$, whereas the tuned $[210]$ wave uses $U_y/U_x=\sqrt[3]{2}$ and $U_z=0$. (c) Rotation of the input polarization for \Amodel{} at $\bm\ell=[110]$ and $\bm r\parallel[101]$; both coefficients vanish simultaneously when the input aligns with $z$. In (a) and (c), lines show analytical predictions and symbols denote extrapolations from the time series.}
	\label{fig:oblique}
\end{figure}

With the source enabled, the two shear modes share the same leading damping rate, while their phase splitting is governed by a real symmetric operator $\mathsf E$ acting on the transverse plane (derived for arbitrary $\nn$ and $\bm U$ in Appendix~\ref{app:phasegeneral}). In the laboratory frame, the logarithm of the shear update takes the form
\begin{equation}
(-\ii\omega_0-\nu k^2)\id_T-\ii k^3\mathsf E+O(k^4).
\label{eq:phaseblock}
\end{equation}
Defining $P_{ij}=\ee_i\T\mathsf E\ee_j/\cs$ in any orthonormal transverse basis, an input $\ee$ with companion $\bm f$ yields two independent measurements,
\begin{align}
\frac{\omega_e-\omega_0}{k^3\cs}&\longrightarrow P_{ee},\nonumber\\
-\frac{\mathrm{slope}_t\,\mathrm{Im}(B/A)}{k^3\cs}
&\longrightarrow P_{fe},
\label{eq:phasemeasure}
\end{align}
both evaluated over the same $\nu k^2t$ window as the damping fit. These quantities remain finite even at $\omega_0=0$. Because monitoring only the phase of $A$ could miss polarization transfer into $\bm f$, a vanishing leading phase error for a shear eigenvector requires both coefficients in Eq.~\eqref{eq:phasemeasure} to vanish.

We tested the 21 pairs of wave and translation directions listed in Table~\ref{tab:phasegrid} at $\mathrm{Ma}=0.30$, using the same four grids, five collision models, and two source settings as above, with $\alpha=0$ and $a/\cs=10^{-5}$. These 1680 runs encompassed parallel, orthogonal, and reversed translations. Linearly extrapolating the two ratios in Eq.~\eqref{eq:phasemeasure} in $k^2$ over $N=128$, $256$, and $512$, the largest absolute discrepancies from theory across all 210 corrected sequences were $1.90\times10^{-8}$ for $P_{ee}$ and $1.40\times10^{-8}$ for $P_{fe}$.

\subsubsection{When does fourth-order phase accuracy persist?}

For $n_z=U_z=0$, reflection symmetry decouples $\ee_z$. Writing $X=x-1/12$ and $Y=y-1/12$, Eq.~\eqref{eq:generalphase} reduces to
\begin{align}
2 E_z={}&X(n_x^2-n_y^2)(n_x U_x^3-n_y U_y^3)\nonumber\\
&+Y(n_x U_x^3+n_y U_y^3).
\label{eq:zshift}
\end{align}
For $\bm U=U\ee_x$ and $n_x=\cos\theta\ne0$, the relative phase error is $C_z k^2+O(k^4)$, with
\begin{equation}
C_z=\frac{\mathrm{Ma}^2}{6}
[X\cos(2\theta)+Y].
\label{eq:planarphase}
\end{equation}
Consequently, \Amodel{} ($Y=0$) reverses the sign of its leading error across $\theta=45^\circ$, whereas for \Bmodel{} ($X=0$) the coefficient is nonzero and independent of the planar wave angle [Fig.~\ref{fig:oblique}(a)]. Moreover, for \Amodel{}, the second factor in Eq.~\eqref{eq:zshift} provides an additional cancellation when $n_x U_x^3=n_y U_y^3$. Fixing the wave vector along $[210]$ and rotating the translation direction to satisfy this condition raised the observed convergence order from $1.9926$ to $3.9998$ [Fig.~\ref{fig:oblique}(b) and Table~\ref{tab:oblique}].

For an axial translation with $\ee_2$ polarization, Eq.~\eqref{eq:axialphase} restricts the cancellation in \Amodel{} to the face diagonals containing the translation axis, provided $\omega_0\ne0$ and $\nn$ and $\bm r$ are noncollinear. Notably, the first and fifth rows of Table~\ref{tab:oblique} share the same $45^\circ$ angle between $\nn$ and $\bm r$, yet exhibit different convergence orders, demonstrating that the orientation relative to the lattice is essential. For $[123]$ translated along $(2,-1,3)$, the extrapolated values of $P_{ee}$ and $P_{fe}$ were $-0.004157$ and $-0.002580$, respectively, and $|B/A|$ reached $0.00410$ after one decay time at $N=512$. Even a purely transverse translation can induce a phase drift: for the same wave translated along $(1,1,-1)$, we have $\omega_0=0$ yet $(\omega_e-\omega_0)/(k\cs)=-3.283\times10^{-6}$ at $N=512$.

Without the source, Eq.~\eqref{eq:obliquedamping} can split the two shear damping rates; in that case, we fit the logarithm after projecting the matrix exponential [Eq.~\eqref{eq:projecteddamping}]. For $[123]$ translated along $(2,-1,3)$, the predicted damping ratios over the fitting window are $0.97946$ and $0.97123$, in close agreement with the \Amodel{} values of $0.97947$ and $0.97125$ at $N=512$.

\begin{table}[tbp]
    \caption{Signed relative phase error $\omega_e/\omega_0-1$ of \Amodel{} at $N=512$ with the source enabled, together with the convergence order computed from $N=256$ and $512$. The input polarization is $\ee_2$ in every row. Directions are listed prior to normalization, with $h=\sqrt[3]{2}$.}
    \label{tab:oblique}
    \centering\small
    \begin{tabular}{llrr}
        \toprule
        $\bm\ell$ & $\bm r$ direction & Relative error & Order\\
        \midrule
        $[110]$ & $(1,0,0)$ & $-1.336\times10^{-11}$ & 4.0003\\
        $[210]$ & $(1,0,0)$ & $ 2.526\times10^{-7}$ & 1.9926\\
        $[120]$ & $(1,0,0)$ & $-2.530\times10^{-7}$ & 2.0002\\
        $[210]$ & $(1,h,0)$ & $-2.202\times10^{-10}$ & 3.9998\\
        $[122]$ & $(1,1,0)$ & $-3.033\times10^{-5}$ & 2.0000\\
        $[123]$ & $(2,-1,3)$ & $-4.544\times10^{-5}$ & 2.0001\\
        $[111]$ & $(1,1,1)$ & $-7.739\times10^{-6}$ & 2.0000\\
        \bottomrule
    \end{tabular}
\end{table}

We further rotated the input polarization through seven angles from $0^\circ$ to $90^\circ$ for three geometries, using \Amodel{} and \Bmodel{} with the source enabled across $N=64$, $128$, and $256$, $\mathrm{Ma}=0$, $0.15$, and $0.30$, and both perturbation amplitudes. For $\bm\ell=[110]$ and $\bm r\parallel[101]$, $\ee_2$ alone is a mixture of phase branches, whereas rotating by $\alpha=\arctan(1/\sqrt2)$ aligns $\ee$ with $\ee_z$. Because $k_z=0$, streaming acts as the identity in the $z$ factor and the linearized comoving operator is independent of $U_z$; consequently, both measured coefficients vanish in the long-wave limit [Fig.~\ref{fig:oblique}(c)], and the phase error of \Amodel{} converged at order $4.0001$ between $N=128$ and $256$ at $\mathrm{Ma}=0.30$.

Halving the perturbation amplitude across these 756 pairs changed the damping ratio by at most $3.23\times10^{-13}$. Independent time propagation using the full linearized Fourier matrix reproduced $\mcD$ and $(\omega_e-\omega_0)/(k\cs)$ over all 3192 runs to within $1.49\times10^{-11}$ and $3.13\times10^{-14}$, respectively. Finally, we expanded the discrete Fourier operator for 1024 pairs of independent, uniformly distributed directions on the unit sphere; at $\mathrm{Ma}=0.30$ and $\sig=0.05$, all four transverse entries for all five corrected models agreed with Eq.~\eqref{eq:generalphase} (after division by $\cs$) to within $6.01\times10^{-17}$.

\subsection{Rotated three-dimensional ABC flow}
\label{sec:testabc}

The Arnold--Beltrami--Childress (ABC) flow admits an exact, viscously decaying solution of the incompressible equations~\cite{Moffatt2021}, providing a three-dimensional rotation test with all velocity components active. Letting $k_0=6\pi/N$, we define
\begin{equation}
\bu_0(\bx)=U_a
\begin{pmatrix}
\sin(k_0z)+\cos(k_0y)\\
\sin(k_0x)+\cos(k_0z)\\
\sin(k_0y)+\cos(k_0x)
\end{pmatrix}.
\label{eq:abc}
\end{equation}
Since $\nabla\times\bu_0=k_0\bu_0$, the initial convective acceleration is $\nabla|\bu_0|^2/2$. For a proper rotation $Q$, the corresponding solution and pressure perturbation are
\begin{align}
\bu_Q(\bx,t)&=e^{-\nu k_0^2t}Q\bu_0(Q\T\bx),\nonumber\\
p'_Q(\bx,t)&=-\tfrac{\rho_0}2
\big(|\bu_Q|^2-\langle|\bu_Q|^2\rangle_V\big),
\label{eq:abcexact}
\end{align}
where $\langle\cdot\rangle_V$ denotes a volume average. We compared the aligned orientation $Q=\id$ with the rotated configuration
\begin{equation}
Q=\frac13\begin{pmatrix}
1&2&2\\2&1&-2\\-2&2&-1
\end{pmatrix},\qquad Q\T Q=\id,\quad\det Q=1 .
\label{eq:abcrotation}
\end{equation}
Because the columns of $3Q$ are integer wave vectors of length three, the rotated field remains periodic on the original cube at the exact same wavenumber. Moreover, the rotation acts directly on both the spatial argument and the velocity vector, requiring no interpolation of a discrete field.

For $N=32$, $64$, and $128$, we set $U_a/\cs=0.03(32/N)$ and $U_a/(\nu k_0)=20$. This diffusive scaling holds both the Reynolds number and the lattice viscosity fixed while reducing the Mach number with grid refinement. Each run was initialized at equilibrium with $\rho=\rho_0+p'_Q(\bx,0)/\cs^2$. Because the reference solution in Eq.~\eqref{eq:abcexact} is incompressible, the measured error incorporates both finite-Mach-number and initialization effects.

At $\nu k_0^2t=0.25$, $0.5$, and $1$, we compared both the full velocity field and each Cartesian component against the analytical solution at the nearest integer time step, using the relative error
\begin{equation}
e_Q(t)=\frac{\|\bu^{\rm num}_Q-\bu_Q\|_{2,V}}{\|\bu_Q\|_{2,V}},
\qquad
\|\bu\|_{2,V}^2=\langle|\bu|^2\rangle_V .
\label{eq:abcerror}
\end{equation}
For each nominal decay time, the convergence order was estimated as $\log_2[e_Q(N)/e_Q(2N)]$. The kinetic energy $K=\langle|\bu|^2\rangle_V/2$ and enstrophy $\mathcal Z=\langle|\nabla\times\bu|^2\rangle_V/2$ satisfy
\begin{equation}
K_Q(t)=\tfrac32 U_a^2 e^{-2\nu k_0^2t},\qquad \mathcal Z_Q=k_0^2 K_Q .
\label{eq:abcenergy}
\end{equation}
All simulations used the full $N^3$ periodic grid with Eq.~\eqref{eq:source} enabled for every model. Derivatives were evaluated spectrally, with each odd derivative set to zero at the corresponding Nyquist frequency. All 30 runs shared the same viscosity $\nu=0.0014702104$, with the final samples recorded at steps $1960$, $7841$, and $31364$ for the three grids, respectively. On each grid, the energy contrast
\begin{equation}
\Delta_K=(K_Q^{\rm num}-K_{\id}^{\rm num})/K_Q(t)
\label{eq:dKabc}
\end{equation}
cancels any bias common to both orientations.

\begin{figure}[tbp]
	\centering
	\includegraphics[width=.99\textwidth]{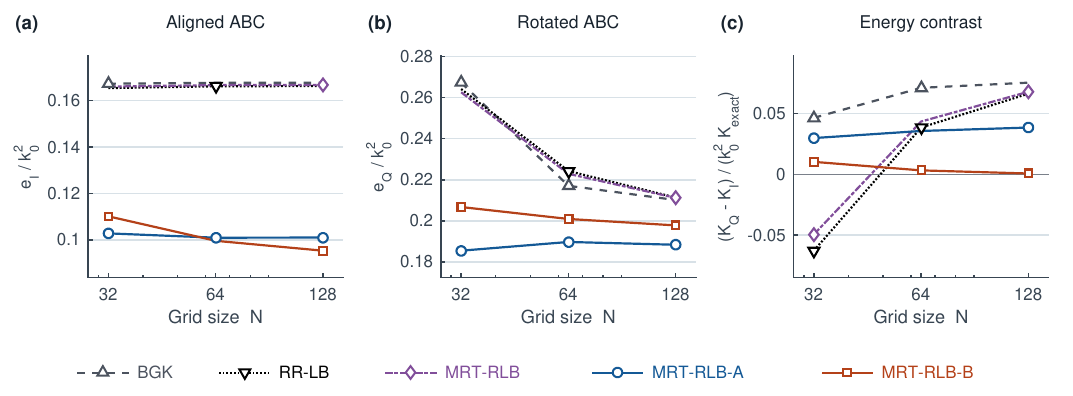}
	\caption{ABC flow at $\nu k_0^2t\simeq 1$ and $U_a/(\nu k_0)=20$. (a) Aligned and (b) rotated relative velocity errors. (c) Signed energy contrast from Eq.~\eqref{eq:dKabc}, scaled by $k_0^{-2}$ so that a second-order contribution approaches a constant. Note the differing vertical scales. All grids are included in each curve, with staggered symbols on nearly coincident lines.}
	\label{fig:abc}
\end{figure}

\begin{table}[tbp]
    \caption{ABC flow after one decay time. Relative velocity errors and energy contrasts are evaluated at $N=128$, and convergence orders are computed from $N=64$ and $128$.}
    \label{tab:abc}
    \centering\small
    \begin{tabular}{lrrrrr}
        \toprule
        Model & $10^3e_{\id}$ & $p_{\id}$ & $10^3e_Q$ & $p_Q$ & $10^4\Delta_K$\\
        \midrule
        BGK & 3.638 & 1.999 & 4.558 & 2.047 & 16.367\\
        RR-LB & 3.606 & 1.999 & 4.584 & 2.086 & 14.405\\
        MRT-RLB & 3.617 & 1.999 & 4.580 & 2.078 & 14.743\\
        \Amodel{} & 2.191 & 1.999 & 4.085 & 2.010 & 8.353\\
        \Bmodel{} & 2.068 & 2.063 & 4.290 & 2.023 & 0.150\\
        \bottomrule
    \end{tabular}
\end{table}

The velocity errors approached second-order convergence for both orientations [Fig.~\ref{fig:abc}(a,b) and Table~\ref{tab:abc}]. Among the five collision models, \Bmodel{} achieved the smallest $|\Delta_K|$ across all nine grid-and-time combinations. At the final time, $\Delta_K$ for \Bmodel{} decreased from $3.567\times10^{-3}$ to $2.834\times10^{-4}$ and $1.503\times10^{-5}$ across the three grids. Its individual energy errors at $N=128$ were $-0.4133\%$ and $-0.4118\%$, whose close agreement explains why the energy contrast is much smaller than either individual error.

To distinguish an overall amplitude shift from a distortion of the velocity pattern, we decompose $\bu^{\rm num}=\alpha\bu_{\rm exact}+\bu'$ with $\langle\bu'\cdot\bu_{\rm exact}\rangle_V=0$. Letting $R=K^{\rm num}/K_{\rm exact}$ and $e$ denote the relative velocity error for either orientation, we obtain
\begin{equation}
\alpha-1=\tfrac12(R-1-e^2),\qquad
\frac{\|\bu'\|_{2,V}^2}{\|\bu_{\rm exact}\|_{2,V}^2}
=e^2-(\alpha-1)^2.
\label{eq:abcdecomp}
\end{equation}
At the final time and $N=128$, the orthogonal component accounted for less than $0.001\%$ of $e_{\id}^2$ for every collision model. After rotation, however, this fraction rose to $60$--$62\%$ for the three reference models, $81.0\%$ for \Amodel{}, and $76.8\%$ for \Bmodel{}. Thus, at this resolution, \Amodel{} yielded the smallest rotated velocity error even though \Bmodel{} attained the smallest energy contrast.

We employed a second reference to isolate the contribution of the linearized collision operator. For each of the three wave vectors $k_0 Q\ee_j$, we evolved the positive complex velocity amplitude $U_a Q(\ee_{j+2}-\ii\ee_{j+1})/2$ (with cyclic indices) using the full rest-state Fourier matrix and included its complex conjugate. This reference retains the kinetic transient from equilibrium initialization, whereas neither the pressure perturbation (quadratic in $U_a$) nor the cubic source enters. At $N=128$ and the final time, the linear predictions for $\Delta_K/k_0^2$ were $0.03936$ and $0.001574$ for \Amodel{} and \Bmodel{}, respectively, compared with simulation values of $0.03852$ and $0.000693$ [Fig.~\ref{fig:abc}(c)]. The small contrast for \Bmodel{} is consistent with its isotropic quartic coefficient at rest. By contrast, the linear calculation alone underestimates the rotated velocity errors, predicting $0.001752$ and $0.002027$ at the same resolution.

\paragraph{Rotation of the fundamental modes.}
Because kinetic energy is insensitive to a rotation of the velocity vector at fixed amplitude, we directly compared the complex velocity amplitudes by rerunning both orientations at $N=32$ and $64$ and evaluating
\[
E_{\rm rot}^2=
\frac{\sum_{j=1}^{3}\big\|\widehat{\bu}_Q(k_0 Q\ee_j)
	-Q\widehat{\bu}_{\id}(k_0\ee_j)\big\|^2}
{\sum_{j=1}^{3}\|\widehat{\bu}_{\id}(k_0\ee_j)\|^2}.
\]
Including the conjugate modes would double both sums and leave the ratio unchanged. At initialization, $E_{\rm rot}<5\times10^{-16}$. At the time step nearest to one decay time, the errors (ordered as in Table~\ref{tab:comparators}) were $1.348$, $1.694$, $1.534$, $0.867$, and $0.870\%$ at $N=32$, and $0.375$, $0.259$, $0.274$, $0.266$, and $0.230\%$ at $N=64$. Hence \Amodel{} and \Bmodel{} produced nearly equal errors on the coarsest grid, whereas \Bmodel{} achieved the smallest error on the intermediate grid. While this diagnostic measures commutation with rotation on the three fundamental modes, Eq.~\eqref{eq:abcerror} evaluates full-field accuracy against an exact solution.

\subsection{Taylor--Green vortex}
\label{sec:testtgv}

The three-dimensional Taylor--Green vortex transfers energy across scales; here we adopt the periodic geometry and initial pressure of the high-order CFD workshop benchmark~\cite{Hillewaert2016}. In the periodic box $[-\pi L,\pi L)^3$, we set $L=N/(2\pi)$ in lattice units and define $(X,Y,Z)=(x,y,z)/L$. The prescribed initial fields are
\begin{align}
u_x&=U_0\sin X\cos Y\cos Z,\nonumber\\
u_y&=-U_0\cos X\sin Y\cos Z,\qquad u_z=0,\nonumber\\
p'&=\frac{\rho_0 U_0^2}{16}
(\cos 2X+\cos 2Y)(2+\cos 2Z).
\label{eq:tgv}
\end{align}
For the isothermal lattice, the prescribed pressure determines the analytic density $\rho_{\rm an}=\rho_0+p'/\cs^2$, and we define the dimensionless parameters
\begin{equation}
\mathrm{Re}=U_0 L/\nu,\qquad
\mathrm{Ma}=U_0/\cs,\qquad t^*=tU_0/L .
\label{eq:tgvscale}
\end{equation}

\paragraph{Preparation of the initial populations.}
Mei \emph{et al.}~\cite{Mei2006Init} generated pressure and kinetic moments jointly by relaxing momentum toward a prescribed field in a two-dimensional Taylor--Green test. We adapted this approach to the incoming D3Q27 populations. For each of the five collision models, we started from $\bar f_i^{[0]}=f_i^{\rm eq}(\rho_{\rm an},\bu_0)$ and performed $2048$ sweeps,
\[
\bar f^{[q+1]}=\Pi_{\bu_0}
\left[\tfrac12\bar f^{[q]}+\tfrac12\mathcal U(\bar f^{[q]})\right].
\]
Here $\mathcal U$ denotes one complete collision-and-streaming step using the production relaxation rates and source term. In the fixed-frame Hermite basis, $\Pi_{\bu_0}$ replaces only the first moment with $\rho\bu_0(\bx)$, using the local density after mixing, while leaving the density and all moments of order two and above unchanged. The half-weight damps oscillations during preparation. Whereas the original incompressible prescription imposes momentum using a constant reference density, our variant preserves the exact velocity with a spatially varying density. No preparation step advances the physical clock.

At the end of preparation, we restored the prescribed pressure by replacing only the equilibrium part,
\[
\bar f_i\ \leftarrow\ \bar f_i
+ f_i^{\rm eq}(\rho_{\rm an},\bu_0)
- f_i^{\rm eq}(\rho,\bu_0),
\]
where $\rho_{\rm an}$ is the original analytic density. All models thus start with the same pressure and velocity fields while carrying nonequilibrium moments generated by their own collision operator. Using a fixed sweep count establishes a uniform procedure. At $\mathrm{Re}=1600$, the largest rms density changes during the final sweep on the $64^3$, $128^3$, and $256^3$ grids were $5.20\times10^{-11}$, $4.51\times10^{-9}$, and $2.24\times10^{-8}$, respectively; we make no assumption of convergence to a kinetic steady state.

At each Reynolds number, we ran all five collision models on three full periodic grids, and for the three MRT schemes we also performed separate runs with $s_{22}=s$ on the intermediate grid. Each preparation used the same relaxation rates and source setting as the subsequent evolution, and derivatives were evaluated spectrally as in Sec.~\ref{sec:testabc}. No coefficient was fitted to the vortex decay. As an implementation check, an independent population update on a $32^3$ grid was executed with eight preparation sweeps and the same pressure replacement for all five models; across $30$ snapshots at steps $0$--$5$, the maximum absolute differences remained below $5.4\times10^{-15}$ for density and $3.6\times10^{-16}$ for each velocity component.

\subsubsection{Convergence at \texorpdfstring{$\mathrm{Re}=100$}{Re = 100}}

For $N=32$, $64$, and $128$, we set $\mathrm{Ma}=0.05(32/N)$ while keeping $\nu=0.0014702104$ fixed in lattice units. Because the three-dimensional flow admits no prescribed exponential decay, we compared successive grid solutions at the same physical time, linearly interpolating $\bm v_N=\bu_N/U_0$ between the two steps bracketing each of $t^*=2$, $5$, and $10$. Let $\mathcal P_N$ retain the modes $|\ell_i|<N/2$ in each Cartesian direction. With Fourier coefficients normalized by the number of grid points, we evaluated
\begin{align}
d_{N,2N}&=\frac{\|\mathcal P_N(\bm v_N-\bm v_{2N})\|_{2,V}}
{\|\mathcal P_N\bm v_{2N}\|_{2,V}},\nonumber\\
p&=\log_2(d_{32,64}/d_{64,128}).
\label{eq:tgvorder}
\end{align}
This comparison excludes the Nyquist planes of the coarser grid. At $t^*=2$, the five observed convergence orders ranged from $1.983$ to $2.409$. Across $t^*=2$, $5$, and $10$, the respective orders were $1.983$, $1.962$, and $2.058$ for \Amodel{}, and $2.016$, $2.010$, and $2.165$ for \Bmodel{}. Restricting both grid pairs to $|\ell_i|\le 15$ changed the final orders of these two models by less than $0.002$. At $t^*=10$, \Amodel{} yielded the smallest $d_{64,128}$ ($0.01139$), followed by \Bmodel{} ($0.01320$), BGK ($0.01699$), the reference MRT-RLB ($0.02781$), and RR-LB ($0.02817$). The reference MRT-RLB exhibited the largest observed order ($2.635$) because its coarser pair also had the largest discrepancy ($d_{32,64}=0.17274$).

\subsubsection{Energy decay at \texorpdfstring{$\mathrm{Re}=1600$}{Re = 1600}}

We held $\mathrm{Ma}=0.05$ fixed for $N=64$, $128$, and $256$, so that the lattice viscosity $\nu$ increases with $N$. For comparison with the incompressible spectral benchmark~\cite{Carton2014}, we used the $512^3$ time series distributed with workshop case C3.3~\cite{HiOCFD3TGV}. Using the kinetic energy and enstrophy definitions of Sec.~\ref{sec:testabc}, we define
\begin{align}
K^*&=K/U_0^2,\qquad
\epsilon^*=-\frac{\dd K^*}{\dd t^*},\nonumber\\
\epsilon_\nu^*&=2\nu\mathcal Z L/U_0^3,\qquad
\epsilon_{\rm res}^*=\epsilon^*-\epsilon_\nu^* .
\label{eq:tgvdiss}
\end{align}
Initially, $K^*=1/8$ and $\mathcal Z L^2/U_0^2=3/8$. For each of $401$ equally spaced target times from $0$ to $10$, we sampled the nearest lattice step and differentiated $K^*$ via local quadratic interpolation at the actual sample times, using one-sided triples at the endpoints. The reference file supplies $\epsilon^*$ directly at intervals of $0.01$, with a sampled peak of $0.01285753$ at $t^*=8.97$.

\begin{figure}[tbp]
	\centering
	\includegraphics[width=.99\textwidth]{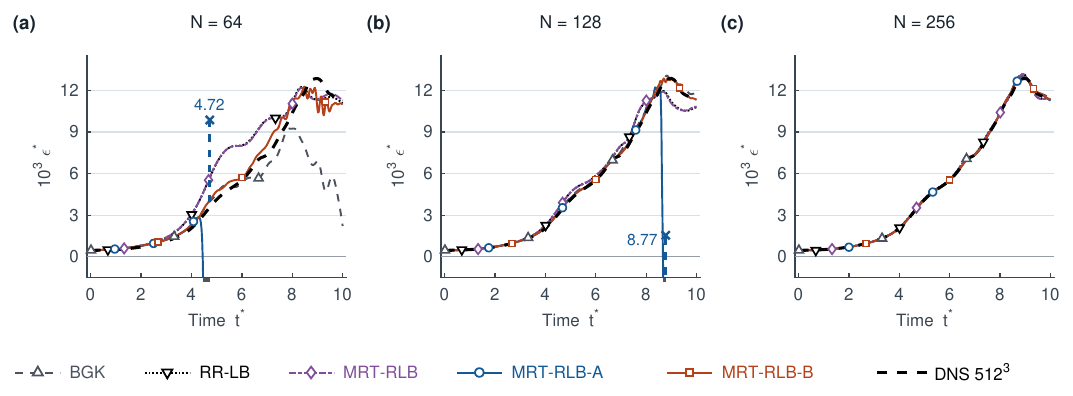}
	\caption{Taylor--Green vortex at $\mathrm{Re}=1600$ and $\mathrm{Ma}=0.05$. Energy decay rate from Eq.~\eqref{eq:tgvdiss} on (a) $64^3$, (b) $128^3$, and (c) $256^3$ grids, compared with the $512^3$ spectral reference~\cite{HiOCFD3TGV}. Gray ticks mark samples outside the plotted range, dashed markers locate the first failed step, and curves terminate at the last available sample.}
	\label{fig:tgv}
\end{figure}

On the $64^3$ grid, one-sided initial estimates of $\epsilon^*$ ranged from $4.65\times10^{-4}$ to $4.67\times10^{-4}$, compared with the incompressible initial value $2\mathcal Z L^2/(\mathrm{Re}\,U_0^2)=4.6875\times10^{-4}$. Over $0\le t^*\le 0.5$, the absolute rms errors in the decay rate ranged from $9.45\times10^{-6}$ to $1.03\times10^{-5}$. We evaluate errors over both the complete history and its second half, taking the sampled peak over the latter, by defining
\begin{equation}
R_a=\left[\frac{\int_a^{T}(\epsilon^*-\epsilon^*_{\rm ref})^2\,\dd t^*}
{\int_a^{T}(\epsilon^*_{\rm ref})^2\,\dd t^*}\right]^{1/2},
\qquad a=0,5,
\label{eq:tgvrms}
\end{equation}
where $T=9.999986$ is the common final time of the completed runs. We linearly interpolated the reference data to the simulation times and applied trapezoidal quadrature with interpolated interval endpoints; peak values were taken directly from samples between the steps nearest to $t^*=5$ and $10$, inclusive.

Density and population finiteness were monitored at every step, with any nonpositive density or nonfinite population terminating the affected run. Under the standard rates, \Amodel{} first failed at step $1664$ on $64^3$ ($t^*=4.716$) and at step $6186$ on $128^3$ ($t^*=8.766$). Its last recorded $K^*$ on $64^3$ reached $0.1988$, well above the initial value of $0.125$. To include interrupted runs, we evaluated the relative $L_2$ error of $K^*$ over the common interval $0\le t^*\le 4.69887$. On $64^3$, this error was $4.07\%$ for \Amodel{} versus $0.17$--$0.46\%$ for the other models, whereas on $128^3$ all five errors remained below $0.082\%$ over the same interval.

We further varied the bulk rate and cubic source across eight additional runs of \Amodel{}, maintaining identical settings during preparation and evolution; all eight stopped early. At $s_{22}=1$, disabling the source left the failure step unchanged on $64^3$ and shifted it from $6186$ to $6187$ on $128^3$. At $s_{22}=s$, both source settings failed at step $1662$ on $64^3$, whereas on $128^3$ the source-on and source-off runs failed at steps $6093$ and $6091$, respectively. Three repeated histories matched the main runs sample by sample. Because refinement at fixed Mach and Reynolds numbers simultaneously alters both the resolved wavenumbers and the lattice relaxation rates, these tests cannot isolate a stability threshold in either variable.

\begin{table}[tbp]
    \caption{Taylor--Green vortex at $\mathrm{Re}=1600$ and $\mathrm{Ma}=0.05$ on the $256^3$ grid. Here $R_0$ and $R_5$ are relative errors of the decay rate, and the rates in the last two columns are evaluated at the sampled peak time $t_p^*$ of $\epsilon^*$. The reference peak in these units is $12.858$.}
    \label{tab:tgv}
    \centering\small
    \begin{tabular}{lrrrrr}
        \toprule
        Model & $100R_0$ & $100R_5$ & $t_p^*$ & $10^3\epsilon^*$ & $10^3\epsilon_\nu^*$\\
        \midrule
        BGK & 1.075 & 1.086 & 8.875 & 13.022 & 12.041\\
        RR-LB & 1.480 & 1.471 & 8.925 & 13.186 & 10.613\\
        MRT-RLB & 1.492 & 1.484 & 8.925 & 13.171 & 10.604\\
        \Amodel{} & 0.627 & 0.634 & 8.975 & 12.884 & 12.448\\
        \Bmodel{} & 0.751 & 0.758 & 8.950 & 12.877 & 12.267\\
        \bottomrule
    \end{tabular}
\end{table}

Among the models that completed both coarser grids, \Bmodel{} achieved the smallest $R_5$ on each (Fig.~\ref{fig:tgv}). On $64^3$, $100R_5$ was $8.48$ for \Bmodel{}, $19.98$ for the reference MRT-RLB, $20.22$ for RR-LB, and $39.92$ for BGK; on $128^3$, the corresponding values were $1.46$, $8.89$, $8.64$, and $2.63$. Setting $s_{22}=s$ on $128^3$ shifted the peak decay rate by $-2.47\times10^{-6}$ for \Bmodel{} and $1.99\times10^{-5}$ for the reference MRT-RLB, yielding $100R_5=1.46$ and $8.69$, respectively. The difference between these models thus persisted at equal bulk and shear rates.

All five models reached the final time on the $256^3$ grid (Table~\ref{tab:tgv}), with prepared initial populations yielding the same ranking across both time windows. The full-interval and late-interval errors were $0.627\%$ and $0.634\%$ for \Amodel{}, $0.751\%$ and $0.758\%$ for \Bmodel{}, and $1.075\%$ and $1.086\%$ for BGK. The peak rates for \Amodel{} and \Bmodel{} exceeded the reference peak by $2.62\times10^{-5}$ and $1.97\times10^{-5}$, respectively. Differentiating every other sample lowered these two peaks by $5.24\times10^{-6}$ and $2.13\times10^{-6}$, shifts comparable to the difference between the peaks themselves.

At the peak of $\epsilon^*$, the residual in Eq.~\eqref{eq:tgvdiss} accounted for $3.38\%$ of the decay rate for \Amodel{} and $4.74\%$ for \Bmodel{}, compared with $19.49\%$ for the reference MRT-RLB. On this grid, the rms density fluctuation stayed below $3.32\times10^{-4}$ for all five models, weighting $K^*$ by $\rho/\rho_0$ altered it by less than $1.48\times10^{-5}$, and the ratio $\langle(\nabla\cdot\bu)^2\rangle_V/(2\mathcal Z)$ remained below $7.7\times10^{-4}$ over the second half of the run. Spatial discretization, finite compressibility, and time differentiation can all contribute to this residual.

Enstrophy provides a more sensitive test of velocity gradients. Replacing $\epsilon^*$ with the dimensionless enstrophy $\mathcal Z L^2/U_0^2$ in Eq.~\eqref{eq:tgvrms} and comparing against the corresponding spectral reference on the $256^3$ grid gave late-interval errors of $2.36\%$ for \Amodel{}, $3.48\%$ for \Bmodel{}, $5.33\%$ for BGK, $14.52\%$ for RR-LB, and $14.55\%$ for the reference MRT-RLB. Close agreement in the energy decay rates therefore masks substantially larger differences in the velocity gradients.

\begin{figure}[tbp]
	\centering
	\includegraphics[width=.99\textwidth]{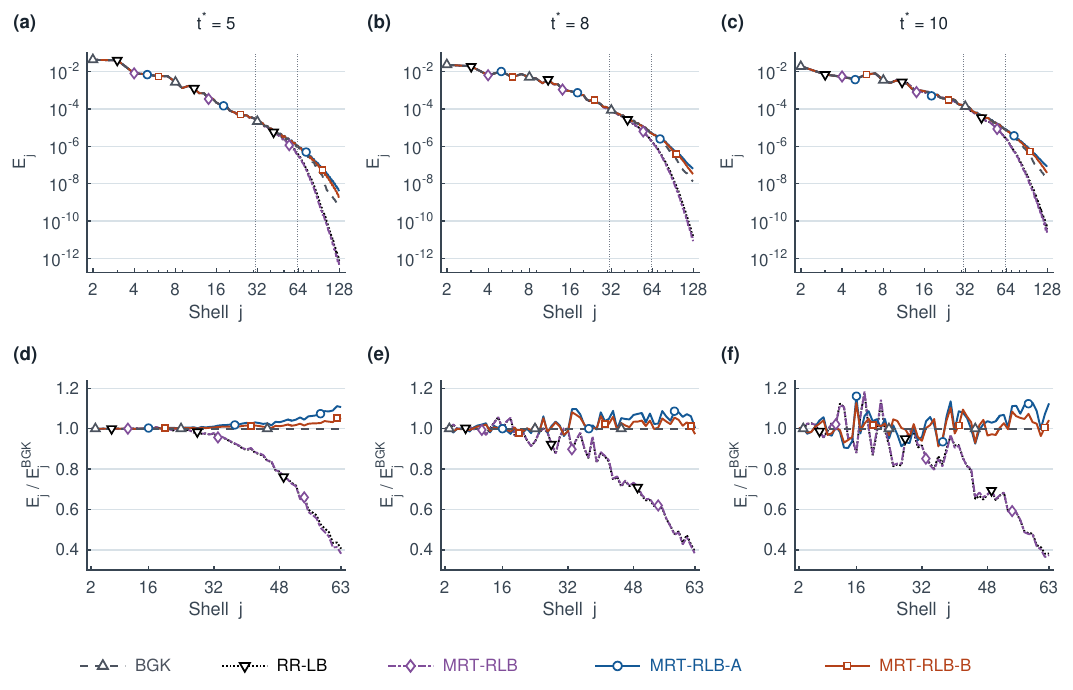}
	\caption{Taylor--Green vortex at $\mathrm{Re}=1600$ and $\mathrm{Ma}=0.05$ on the $256^3$ grid, with columns corresponding to the steps nearest to $t^*=5$, $8$, and $10$. (a)--(c) Shell energy $E_j$ from Eq.~\eqref{eq:tgvshell} for $2\le j\le 127$; dotted guides mark the last complete shells on the $64^3$ and $128^3$ grids. (d)--(f) Ratios to BGK at the same time and resolution through $j=63$, the last complete shell on the $128^3$ grid.}
	\label{fig:tgvshell}
\end{figure}

\subsubsection{Shell spectra}

To locate the scales responsible for differences between grids, we computed the shell energy
\begin{equation}
E_j=\frac{1}{2U_0^2}\!
\sum_{j-1/2\le|\bm\ell|<j+1/2}|\widehat{\bu}_{\bm\ell}|^2 ,
\label{eq:tgvshell}
\end{equation}
where $\bm\ell/L$ is the physical wave vector. The sum over all shells, including truncated ones, agreed with $K^*$ to within $9\times10^{-16}$. Because the workshop time series contains no shell spectra, we compared each coarser grid with the $256^3$ result of the same model using only complete shells ($1\le j<N/2$).

At high wavenumbers on the finest grid, RR-LB and the reference MRT-RLB retained less energy than either parameterized model (Fig.~\ref{fig:tgvshell}). At the final sample, the energy summed over $32\le j\le 63$ was $79.6\%$ of the BGK value for RR-LB and $79.3\%$ for the reference MRT-RLB, compared with $102.4\%$ for \Amodel{} and $100.5\%$ for \Bmodel{}. The ratios in the lower panels measure these differences among the lattice solutions.

To quantify grid-to-grid differences, we normalized the sum of absolute shell differences by the finer-grid energy over the same shells. At $t^*=9.999986$, where the $128^3$ and $256^3$ samples coincide in time, the differences were $4.54\%$ for \Bmodel{}, $7.42\%$ for BGK, $10.70\%$ for RR-LB, and $10.90\%$ for the reference MRT-RLB. For \Amodel{}, the last available comparison at nominal $t^*=8$ yielded a difference of $1.63\%$ with a time offset of $7.09\times10^{-4}$; this level of spectral agreement gave no indication of the subsequent loss of stability on the $128^3$ grid.

\subsubsection{Fourth-order rates and kinetic activity}
\label{sec:tgcontrols}

We repeated the two coarser-grid runs using the same preparation protocol, $s_{22}=1$, and the cubic correction. The control $\mathrm{A}_{=}$ modifies \Amodel{} only by setting $s_{4b}=s_{4a}$, whereas the controls $\mathrm{B}_1$, $\mathrm{B}_2$, and $\mathrm{B}_3$ set $r/\sig=2$, $4$, and $6$, respectively, with $s_{4b}=1.1$. Consequently, $s_{4a}=1/(1/2+r)$ simultaneously alters both the damping and the coefficient $s_{4a}g$ of the lifted stress. Among these six settings, only $\mathrm{A}_{=}$ and the original \Bmodel{} satisfy both inequalities in Eq.~\eqref{eq:admissible} at these viscosities.

\paragraph{Finite wavelengths.}
We first evaluated $|-\log\mu/(\nu k^2)-1|$ from the shear eigenvalues of the full discrete update at rest. The four branches in Table~\ref{tab:directions} sample $[100]$, both polarizations of $[110]$, and $[111]$; adding the in-plane and normal polarizations of $[210]$ alters the comparison. Across the four symmetry branches at $k=\pi/4$, $\mathrm{B}_1$ has a smaller maximum error than \Amodel{}, but the in-plane $[210]$ wave reverses this ranking (Table~\ref{tab:tgcontrols}). Moreover, the absolute difference between the signed errors for the normal $[110]$ and axial waves rises from $0.00119$ for \Bmodel{} to $0.00302$ for $\mathrm{B}_1$, showing that a smaller asymptotic contrast need not persist at this wavelength.

\begin{table}[tbp]
    \caption{Fourth-order controls at $\mathrm{Re}=1600$. The first two numerical columns give $10^3$ times the largest absolute relative viscosity error at rest at $k=\pi/4$ for the $64^3$ viscosity. The last two columns list the first failed lattice step in the nonlinear Taylor--Green calculation, with a dash indicating that the run reached $t^*\simeq 10$ without triggering the stopping criterion.}
    \label{tab:tgcontrols}
    \centering\small
    \begin{tabular}{lrrrr}
        \toprule
        Collision & Four branches & Six branches & $64^3$ & $128^3$\\
        \midrule
        \Amodel{}          &10.239&10.239&1664&6186\\
        $\mathrm{A}_{=}$   &10.239&10.239&1669&6145\\
        \Bmodel{}          &31.610&31.610&---&---\\
        $\mathrm{B}_1$     & 8.175&16.983&1668&4620\\
        $\mathrm{B}_2$     &10.122&17.010&1702&---\\
        $\mathrm{B}_3$     &11.764&17.035&1742&---\\
        \bottomrule
    \end{tabular}
\end{table}

\paragraph{Before loss of stability.}
For the incoming central nonequilibrium coefficients, we measured
\[
\mathcal E_n=\left\langle\sum_{|\alpha|=n}
\frac{|b_\alpha|^2}{\alpha!\,\cs^{2n}}\right\rangle_V,
\qquad n=2,3,4 ,
\]
where only retained indices enter the sum. The fourth-order sum sector contributes $\mathcal E_{4b}=3\langle\bar b_4^2\rangle_V/(4\cs^8)$, leaving the deviatoric part $\mathcal E_{4a}=\mathcal E_4-\mathcal E_{4b}$. These quantities were recorded at the same steps as $K^*$ for all six controls.

\begin{figure}[tbp]
	\centering
	\includegraphics[width=.99\textwidth]{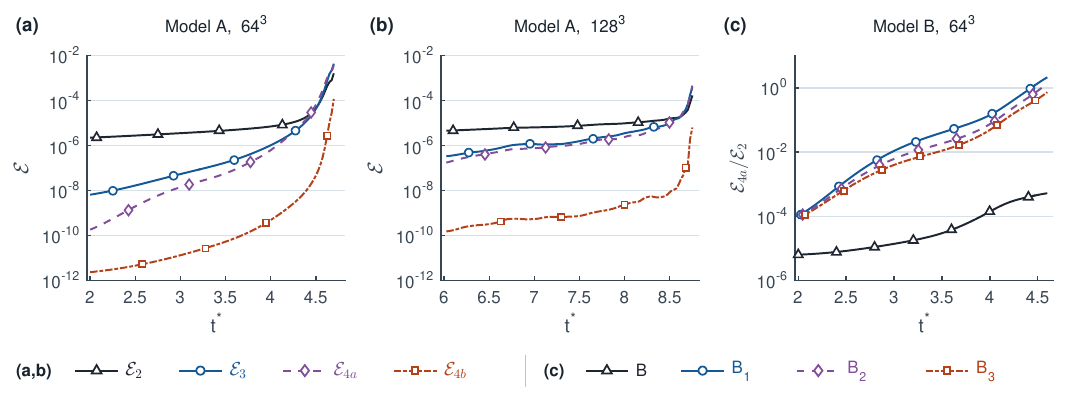}
	\caption{Taylor--Green vortex at $\mathrm{Re}=1600$ and $\mathrm{Ma}=0.05$ after fixed-velocity preparation. Incoming central-moment energies for \Amodel{} on (a) $64^3$ and (b) $128^3$ up to the last valid sample. (c) Ratio of fourth-order deviatoric to second-order energy on $64^3$ for the four choices of $s_{4a}$ in \Bmodel{}, shown over the common interval preceding the first failure.}
	\label{fig:kinetic}
\end{figure}

Figure~\ref{fig:kinetic} compares the resulting kinetic histories. At $t^*=4.251$ on the $64^3$ grid, \Amodel{} and \Bmodel{} had nearly identical $K^*$ ($0.120535$ and $0.120542$), yet their ratios $\mathcal E_{4a}/\mathcal E_2$ already differed by three orders of magnitude ($0.366$ versus $0.000309$). For \Amodel{}, $\mathcal E_3/\mathcal E_2$ and $\mathcal E_{4b}/\mathcal E_2$ were $0.360$ and $2.45\times10^{-4}$, respectively. On the $128^3$ grid at $t^*=8.499$, the corresponding third-order, fourth-order deviatoric, and sum ratios for \Amodel{} reached $0.650$, $0.674$, and $5.30\times10^{-4}$. In both cases, the third-order and fourth-order deviatoric contributions grew while the kinetic energy was still decreasing, whereas the sum contribution remained small.

For $\mathrm{A}_{=}$, the sum ratios at the same two times rose to $4.34\times10^{-4}$ and $1.17\times10^{-3}$, yet remained small relative to the deviatoric ratios ($0.352$ and $0.762$); restoring a positive continuous antecedent thus left both coarse-grid failures in place. For $\mathrm{B}_1$ through $\mathrm{B}_3$, $\mathcal E_{4a}/\mathcal E_2$ at $t^*=4.251$ on the $64^3$ grid decreased from $0.425$ to $0.250$ and $0.162$ as damping increased, although all three runs still stopped early on this grid.

On $128^3$, the nonexpansion-boundary choice $\mathrm{B}_1$ failed at step $4620$, whereas the other two proportional shifts reached $t^*\simeq 10$. For $\mathrm{B}_2$, however, $K^*$ rose from $0.07452$ to $0.07839$ between the last two samples; this sharp upturn distorted the one-sided derivative and raised $100R_0$ to $144.1$. For $\mathrm{B}_3$, we obtained $100R_0=2.42$ and $100R_5=2.40$, compared with $1.50$ and $1.46$ for the fixed-rate \Bmodel{}. Hence none of the proportional shifts improved both coarse-grid robustness and decay-rate accuracy. While the growth in Fig.~\ref{fig:kinetic} is consistent with weak kinetic damping, squared amplitudes alone cannot establish sign alternation or identify a causal instability mechanism.

\paragraph{Uniform translation.}
We also searched for growing eigenmodes of the linearized update about a uniform velocity $\bm U$ with the centered cubic source. For each of the six collision models and two viscosities, we tested $|\bm U|/\cs=0.05$, $0.10$, and $0.30$ along $[100]$, $[110]$, $[111]$, and $[123]$. We sampled the periodic wave-vector cube on a $32^3$ grid and refined locally around six separated high values of the spectral radius by halving the spacing ten times. Across all $144$ searches, the largest spectral radius remained within $5\times10^{-15}$ of unity, although this finite search cannot exclude a narrow unstable band or transient amplification.

In a separate test at $|\bm U|/\cs=0.50$ along $[100]$ with the $64^3$ viscosity, the wave vector $\bm k=\pi(14,15,0)/16$ yielded spectral radii of $0.997098$ for \Amodel{} and $1.002319$ for $\mathrm{A}_{=}$, with the latter eigenpair exhibiting a residual below $3\times10^{-15}$ in the full population matrix. Positive continuous relaxation times therefore do not guarantee linear stability under translation, although this counterexample occurs at ten times the Mach number of the vortex tests.

\section{Conclusions}

Taken together, the continuous-to-discrete construction, the sharp bounds on attainable shear error, and the flow benchmarks provide a complete answer to the question posed at the outset---while exposing the fundamental trade-offs governing rotational isotropy, advective dispersion, and underresolved stability on the D3Q27 lattice.

\emph{Construction.}
In continuous velocity space, a rotationally invariant, rank-preserving collision operator admitting mass and momentum conservation possesses seven independent relaxation rates through rank four. Projecting this structure onto D3Q27 via trapezoidal quadrature, zero extension, and moment extraction yields six effective discrete rates, while the outgoing recurrence systematically restores fixed-frame coefficients through rank six. Equation~\eqref{eq:admissible} demarcates the exact image of positive continuous relaxation times, yet the discrete collision operator remains well defined beyond this boundary---decoupling algebraic admissibility on the lattice from continuous positivity.

\emph{Optimization and structural bounds.}
For zero higher-order targets, third-order relaxation governs the quartic shear error at fixed viscosity, whereas fourth-order rates enter only at sixth degree. Introducing a nonzero equivariant lift fundamentally alters this hierarchy: it modifies the quartic coefficient even though its own relaxation rate cancels at that order.

Within this framework, \Amodel{} and \Bmodel{} represent two distinct optima. For \Amodel{}, the axial and face-diagonal branches establish an attainable minimax bound; eliminating the sum contribution and minimizing a spherical norm of the sixth-degree error then uniquely determines three rates while leaving $s_{4b}$ free. For \Bmodel{}, enforcing quartic isotropy uniquely selects both the nonzero equivariant lift and the third-order rates within Eq.~\eqref{eq:lift}, reducing the worst-case quartic error below the zero-target bound by $(1-72\sig^2)/45$ across the common low-viscosity regime. Crucially, however, this gain encounters a structural obstruction at the next order: under unit relaxation at ranks five and six, no pair of fourth-order rates renders all branches isotropic at sixth degree. Although scaling $r$ with viscosity suppresses one directional contrast as $\sig\to0^+$, the underlying obstruction persists.

\emph{Flow consequences and accuracy--stability trade-offs.}
Linear and nonlinear tests confirm these theoretical predictions while revealing that asymptotic isotropy, finite-wavelength accuracy, and nonlinear robustness do not coincide. At $\sig=0.05$, the measured polarization-splitting orders for the $(4,3,0)$ wave match theory precisely---$4.00$ for \Amodel{} and $6.00$ for \Bmodel{}---with both schemes retaining second-order viscosity errors, and an independent Fourier analysis recovers the \Amodel{} optimum to within a relative discrepancy of $7.2\times10^{-6}$ on the finer quadrature. Under uniform advection, correcting the diagonal cubic flux eliminates the $3\mathrm{Ma}^2/4$ in-plane damping deficit for a $[110]$ wave translated along $x$, and setting $y=1/12$ in \Amodel{} further cancels the leading phase error of the normal polarization. Nevertheless, the transverse phase matrix demonstrates that such cancellation is inherently direction-dependent, and Eq.~\eqref{eq:bodyphase} rules out universal phase-error cancellation through higher-order rates alone for this source.

In three-dimensional nonlinear flows, these distinctions manifest as clear operational trade-offs. The rotated ABC flow separates rotational invariance from overall modal fidelity: at $N=64$, \Bmodel{} achieves the weakest orientation dependence of kinetic energy and the smallest three-mode rotation error after one decay time, whereas at $N=128$, \Amodel{} yields the smallest final rotated velocity error against the exact solution, reflecting superior control of combined amplitude and pattern errors across all modes. A similar tension emerges in the Taylor--Green vortex at $\mathrm{Re}=1600$ and $\mathrm{Ma}=0.05$ under a common initialization protocol across all five models. On the resolved $N=256$ grid, \Amodel{} and \Bmodel{} deliver the lowest full-interval decay-rate errors ($0.627\%$ and $0.751\%$, respectively) and preserve this ranking over the second half of the evolution, albeit with larger late-time enstrophy errors ($2.36\%$ and $3.48\%$). On underresolved $64^3$ and $128^3$ grids, however, \Bmodel{} remains stable throughout whereas \Amodel{} blows up. Notably, equating the fourth-order rates of \Amodel{} restores a positive continuous antecedent yet fails to stabilize either grid, demonstrating that continuous positivity is not sufficient for underresolved discrete stability. Conversely, applying proportional shifts to \Bmodel{} improves selected finite-wavelength errors at the expense of robustness: all three shifted variants fail on $64^3$, and the two that complete $128^3$ incur larger decay-rate errors.

Finally, the onset of instability exposes a practical diagnostic principle. Prior to blowup, the third- and fourth-order deviatoric kinetic energies amplify rapidly even while the total hydrodynamic kinetic energy continues to decay. Consequently, long-wave dispersion analysis alone provides an incomplete assessment of collision closures for underresolved flows; tracking the growth of higher-order deviatoric moments offers an essential complementary criterion for balancing asymptotic accuracy against nonlinear stability.

\section{acknowledgments}
	This work was supported by the National Natural Science Foundation of China No.12472288; National Natural Science Fund Joint Fund for Regional Innovation and Development No.U25A20376; Foreign Expert Project of the Ministry of Human Resources and Social Security (MOHRSS) No. 017630130553424.  

\appendix
\makeatletter
\let\BodySectionNumber\@seccntformat
\def\@seccntformat#1{\ifcsname appendixformat@#1\endcsname
    \csname appendixformat@#1\endcsname
    \else\BodySectionNumber{#1}\fi}
\def\appendixformat@section{Appendix~\thesection.\enspace}
\makeatother
\numberwithin{equation}{section}
\counterwithin{table}{section}
\counterwithin{figure}{section}
\renewcommand{\theHequation}{app.\Alph{section}.\arabic{equation}}
\renewcommand{\theHtable}{app.\Alph{section}.\arabic{table}}
\renewcommand{\theHfigure}{app.\Alph{section}.\arabic{figure}}

\section{Trace decomposition of symmetric tensors}\label{app:symmetric}

This appendix collects the continuous tensor identities required to construct the discrete relaxation rules. Throughout, Cartesian indices run over three dimensions, repeated indices are summed, and $X$ denotes a fully symmetric tensor. The inner product is defined by full Cartesian contraction, so an independent component with coordinate multiplicities $(p,q,r)$ carries the weight $n!/(p!q!r!)$, where $n=p+q+r$. The complete space of symmetric rank-$n$ tensors has dimension $\binom{n+2}{2}$, while its traceless subspace has dimension $2n+1$.

For rank two, extracting the trace yields the isotropic part,
\begin{subequations}\label{eq:A-rank2}
	\begin{align}
	(\mathcal P_{22}X)_{ij}&=\tfrac13X_{pp}\delta_{ij},\\
	\mathcal P_{21}X&=X-\mathcal P_{22}X.
	\end{align}
\end{subequations}
Here $\mathcal P_{21}X$ is traceless, and the subspace dimensions decompose as $6=5+1$.

For rank three, let $r_i=X_{ppi}$ and define
\begin{equation}
\mathcal E(r)_{ijk}=r_i\delta_{jk}+r_j\delta_{ik}+r_k\delta_{ij}.
\end{equation}
Contraction gives $\mathcal E(r)_{ppi}=(1+1+3)r_i=5r_i$, and consequently
\begin{subequations}\label{eq:A-rank3}
	\begin{align}
	\mathcal P_{32}X&=\mathcal E(r)/5,\\
	\mathcal P_{31}X&=X-\mathcal E(r)/5.
	\end{align}
\end{subequations}
The component $\mathcal P_{32}X$ carries the entire trace vector while $\mathcal P_{31}X$ is traceless. The subspace dimensions decompose as $10=7+3$, corresponding to the labels $31$ and $32$, respectively.

For rank four, set
\begin{equation}
T_{ij}=X_{ppij},\qquad Q=T_{pp},\qquad R_{ij}=T_{ij}-Q\delta_{ij}/3,
\end{equation}
so that $R_{pp}=0$, and introduce the unnormalized symmetric embeddings
\begin{align}
\mathcal T(R)_{ijkl}={}&R_{ij}\delta_{kl}+R_{ik}\delta_{jl}+R_{il}\delta_{jk}
\nonumber\\
&+R_{jk}\delta_{il}+R_{jl}\delta_{ik}+R_{kl}\delta_{ij},\\
\mathcal U_{ijkl}={}&\delta_{ij}\delta_{kl}+\delta_{ik}\delta_{jl}+\delta_{il}\delta_{jk}.
\end{align}
The contractions $\mathcal T(R)_{ppij}=7R_{ij}$, $\mathcal U_{ppij}=5\delta_{ij}$, and $\mathcal U_{ppqq}=15$ fix all normalization coefficients,
\begin{subequations}\label{eq:A-rank4}
	\begin{align}
	\mathcal P_{42}X&=\mathcal T(R)/7,\\
	\mathcal P_{43}X&=Q\mathcal U/15,\\
	\mathcal P_{41}X&=X-\mathcal P_{42}X-\mathcal P_{43}X.
	\end{align}
\end{subequations}
Taking the single trace of $\mathcal P_{41}X$ yields $T-R-Q\bm I/3=0$, confirming that it is traceless. The dimensions of the subspaces labeled $41$, $42$, and $43$ are $9$, $5$, and $1$, respectively, giving $15=9+5+1$.

At rank four, the double trace uniquely fixes the scalar part, the traceless single trace fixes the embedded rank-two part, and subtraction determines the remainder; the same argument establishes uniqueness at lower ranks. Furthermore, the inner product of a traceless tensor with any Kronecker-delta embedding reduces to a trace and therefore vanishes. This establishes mutual orthogonality and, together with uniqueness, yields the projector identities
\begin{equation}
\mathcal P_{nk}\mathcal P_{nl}=\delta_{kl}\mathcal P_{nk},
\qquad \sum_k\mathcal P_{nk}=\mathcal I_n.
\end{equation}
Because the Kronecker delta is isotropic, these projectors commute with rotations acting on the complete tensor space~\cite{Li2021,Shan2021}. After time discretization, the complete-space loss operators of Eq.~\eqref{eq:omegac} take the form
\begin{align}
\mathcal L_2&=\omega_{21}\mathcal P_{21}+\omega_{22}\mathcal P_{22},\nonumber\\
\mathcal L_3&=\omega_{31}\mathcal P_{31}+\omega_{32}\mathcal P_{32},\nonumber\\
\mathcal L_4&=\omega_{41}\mathcal P_{41}+\omega_{42}\mathcal P_{42}
+\omega_{43}\mathcal P_{43}.
\label{eq:A-loss}
\end{align}
Replacing each $\omega_{nk}$ by $1/\tau^c_{nk}$ recovers the continuous generator in Eq.~\eqref{eq:contcoll}, and the restriction in Appendix~\ref{app:lattice} acts directly on Eq.~\eqref{eq:A-loss}.

\section{Relaxation structure retained on D3Q27}\label{app:lattice}

\subsection{Restriction and auxiliary zero extension}
Let $J_n$ embed the supported components in $\mathcal E_n$ into a complete symmetric tensor by setting all unsupported components to zero, and let $E_n$ extract the supported components, so that $E_nJ_n=\mathcal I$ on the supported subspace. The restricted loss operator used here is
\begin{equation}
\Sop_n=E_n\mathcal L_nJ_n,\qquad n=2,3,4.
\label{eq:B-compression}
\end{equation}
Prior to adding the cubic correction and the fourth-order target, the retained post-collision vector is $(\mathcal I-\Sop_n)b^{(n)}$. Although the complete-space operators $\mathcal P_{nk}$ are projectors, their restrictions $E_n\mathcal P_{nk}J_n$ need not remain projectors, so their combined spectrum must be evaluated directly on the lattice. Below we derive this spectrum without introducing unavailable degrees of freedom.

\subsection{Third-order pairs and the mixed component}
Set $a=X_{xyy}$, $b=X_{xzz}$, and $X_{xxx}=0$. The corresponding trace component is $r_x=a+b$, so Eq.~\eqref{eq:A-rank3} gives
\begin{equation}
(\mathcal P_{32}X)_{xyy}=(\mathcal P_{32}X)_{xzz}=(a+b)/5.
\end{equation}
Subtracting this from the original components yields the $31$ parts, and applying the respective loss rates gives
\begin{align}
L_a&=\omega_{31}a+\tfrac15(\omega_{32}-\omega_{31})(a+b),\\
L_b&=\omega_{31}b+\tfrac15(\omega_{32}-\omega_{31})(a+b).
\label{eq:B-pair-loss}
\end{align}
Therefore,
\begin{align}
L_a-L_b&=\omega_{31}(a-b),\\
L_a+L_b&=\tfrac15(3\omega_{31}+2\omega_{32})(a+b).
\end{align}
The remaining two pairs, $(xxy,yzz)$ and $(xxz,yyz)$, behave identically. For the mixed component $xyz$, all Kronecker-delta terms vanish, so its loss is simply $\omega_{31}X_{xyz}$. The seven supported components thus have eigenvalues
\begin{align}
s_{3a}&=\omega_{31}\quad(4\text{ modes}),\\
s_{3b}&=\frac{3\omega_{31}+2\omega_{32}}5\quad(3\text{ modes}).
\end{align}
Subtracting these losses from the incoming values yields Eq.~\eqref{eq:third}.

\subsection{Fourth-order deviations and scalar sum}
Write $a_1=X_{xxyy}$, $a_2=X_{xxzz}$, and $a_3=X_{yyzz}$, and define $s=a_1+a_2+a_3$ and $d_j=a_j-s/3$. Under zero extension,
\begin{align}
T_{xx}&=a_1+a_2,& T_{yy}&=a_1+a_3,\\
T_{zz}&=a_2+a_3,& Q&=2s.
\end{align}
In particular,
\begin{align}
R_{xx}+R_{yy}
&=2a_1+a_2+a_3-\tfrac43s\nonumber\\
&=a_1-\tfrac13s=d_1.
\end{align}
For the $xxyy$ component, only $R_{xx}+R_{yy}$ contributes to $\mathcal T(R)$ and only $\delta_{xx}\delta_{yy}$ contributes to $\mathcal U$. Hence,
\begin{align}
(\mathcal P_{42}X)_{xxyy}&=d_1/7,\\
(\mathcal P_{43}X)_{xxyy}&=2s/15,\\
(\mathcal P_{41}X)_{xxyy}
&=a_1-d_1/7-2s/15\nonumber\\
&=6d_1/7+s/5.
\end{align}
Applying the respective loss rates yields, for $j=1,2,3$,
\begin{equation}
L_j=\frac{6\omega_{41}+\omega_{42}}7d_j
+\frac{3\omega_{41}+2\omega_{43}}{15}s.
\label{eq:B-fourth-diag}
\end{equation}
For the mixed component $b=X_{xyzz}$, zero extension gives $R_{xy}=T_{xy}=b$; only $R_{xy}\delta_{zz}$ contributes to $\mathcal T(R)$, while the scalar embedding $\mathcal U$ vanishes. Its $41$, $42$, and $43$ projections are therefore $6b/7$, $b/7$, and $0$, and the same result holds for $xyyz$ and $xxyz$. The supported spectrum is thus
\begin{align}
s_{4a}&=(6\omega_{41}+\omega_{42})/7\quad(5\text{ modes}),\\
s_{4b}&=(3\omega_{41}+2\omega_{43})/5\quad(1\text{ mode}).
\end{align}
Here the five modes of $s_{4a}$ comprise the two independent deviations $d_j$ and the three mixed components, whereas the single mode of $s_{4b}$ corresponds to the sum $s$. Consequently, only two linear combinations of the three complete-space fourth-order rates survive this restriction; alternative choices of extension can alter the spectrum.

\subsection{Why the unavailable central components are not retained}
The auxiliary zero extension must be distinguished from exact identities satisfied by the shifted Hermite polynomials. Consider an unforced state in lattice units ($c_s^2=1/3$). Projecting $\bar f_i-f_i^{\rm eq}$ onto the unsupported polynomial $H_{xxx}=0$ yields zero, whereas evaluating the corresponding shifted polynomial on the lattice gives
\begin{equation}
b_{xxx}^{\rm alias}=-3u_x\aone{xx}.
\end{equation}
If this aliased value $c=b_{xxx}^{\rm alias}$ is included in the trace of the preceding third-order example, so that $r_x=a+b+c$, the loss of each supported pair component acquires an extra term
\begin{equation}
\Delta L_{xyy}=\frac{\omega_{32}-\omega_{31}}5c
=-\frac35(\omega_{32}-\omega_{31})u_x\aone{xx}.
\end{equation}
The corresponding retained coefficient shifts by $-\Delta L_{xyy}$, introducing an extraneous coupling between second-order moments and velocity into the third-order relaxation.

At fourth order, the discrete identities $H_{xxxx}=-H_{xx}$ and $H_{xxxy}=0$ hold on the fixed lattice, yet their shifted counterparts can again produce nonzero central coefficients. For the fully repeated component, we obtain
\begin{equation}
\eta_x=b_{xxxx}^{\rm alias}=(-1+6u_x^2)\aone{xx},
\end{equation}
with $\eta_y$ and $\eta_z$ given by cyclic permutation. Let $H=\eta_x+\eta_y+\eta_z$. Including these values modifies $Q$ by $H$ and $R_{xx}+R_{yy}$ by $\eta_x+\eta_y-2H/3$, yielding the additional loss
\begin{align}
\Delta L_{xxyy}={}&\frac{\omega_{42}-\omega_{41}}7
(\eta_x+\eta_y-2H/3)\nonumber\\
&+\frac{\omega_{43}-\omega_{41}}{15}H.
\end{align}
Note that $\Delta L_{xxyy}$ can remain nonzero even at $\bu=0$. Including the remaining aliased fourth-order components likewise modifies the off-diagonal trace couplings. The zero extension suppresses these extraneous couplings while preserving the exact binomial transformation for all supported coefficients.

Both the zero extension and extraction operators commute with signed coordinate permutations, as do the continuous projectors; consequently, Eq.~\eqref{eq:B-compression} respects cubic lattice symmetry. By contrast, a general rotation mixes supported and unavailable components and need not commute with this restriction.

\subsection{Existence of positive continuous times}
\label{app:positive}

For $\dt>0$, each $\omega_{nk}\in(0,2)$ corresponds to a positive continuous relaxation time $\tau^c_{nk}=\dt(\omega_{nk}^{-1}-1/2)$. At rank three, the inverse relation is unique:
\begin{equation}
\omega_{31}=s_{3a},\qquad
\omega_{32}=(5s_{3b}-3s_{3a})/2.
\label{eq:inverse3}
\end{equation}
At rank four, setting $\omega_{41}=v$ gives
\begin{equation}
\omega_{42}=7s_{4a}-6v,\qquad
\omega_{43}=(5s_{4b}-3v)/2 .
\end{equation}
A set of positive relaxation times exists if and only if the interval $(v_-,v_+)$ is nonempty, where
\begin{align}
v_-&=\max\left(0,\frac{7s_{4a}-2}6,\frac{5s_{4b}-4}3\right),\nonumber\\
v_+&=\min\left(2,\frac{7s_{4a}}6,\frac{5s_{4b}}3\right).
\label{eq:inverse4}
\end{align}
For $0<s_j<2$, comparing the lower and upper endpoints reduces $v_-<v_+$ to the two cross inequalities $-8<7s_{4a}-10s_{4b}<2$. Together with Eq.~\eqref{eq:inverse3}, this establishes Eq.~\eqref{eq:admissible}.

In \Amodel{}, $y<x$ implies $\omega_{32}>0$; moreover,
\begin{equation}
4-5s_{3b}+3s_{3a}
=\frac{4xy+\sig(5y-3x)}{(\sig/2+x)(\sig/2+y)}>0
\end{equation}
since $3x\le5y$ in Eq.~\eqref{eq:thirdA}. The third-order rates are therefore realizable throughout the stated interval. With $s_{4b}=1$, the fourth-order admissibility condition reduces to $2/7<s_{4a}<12/7$, which fails for sufficiently small $\sig$ because Eq.~\eqref{eq:modelA} gives $s_{4a}\to2$ as $\sig\to0^+$.

For \Bmodel{}, Eq.~\eqref{eq:modelB} gives
\begin{equation}
\omega_{32}=\frac{72\sig(1+3\sig)}{(1+6\sig)(1+18\sig)} ,
\end{equation}
which lies in $(0,2)$ if and only if $0<\sig<1/12$. Independently, the fourth-order pair must satisfy $v_-<v_+$ in Eq.~\eqref{eq:inverse4}. Note that these realizability tests apply only to the rank-preserving part of the collision and thus address a different question from the contraction test in Eq.~\eqref{eq:contract}, which governs the full coupled lattice operator.

\section{Complete Cartesian collision components}
\label{app:components}

The formulas below list all $3+6+7+6+3+1=26$ independent fixed-frame post-collision coefficients of positive degree required in Eq.~\eqref{eq:recons}, with the equilibrium distribution carrying the entire density. Each index string specifies the multi-index and rank (e.g., $xyy$ denotes $120$). Lattice units are used throughout this appendix.

\subsection{Central relaxation}

First compute $c_\alpha$ up to rank four from Eq.~\eqref{eq:incoming27}, and then obtain $b_\alpha$ from Eq.~\eqref{eq:translate} with $c^{(1)}=-\bfF/2$. Define the averages
\begin{align}
t_2&=(\bone{xx}+\bone{yy}+\bone{zz})/3,\nonumber\\
t_4&=(\bone{xxyy}+\bone{xxzz}+\bone{yyzz})/3 .
\end{align}
Set $D_{ij}=b_{ij}-t_2\delta_{ij}$ and take $\Delta$ from Eq.~\eqref{eq:source}. The second-order central outputs are
\begin{align}
\bo{xx}&=(1-s_{21})\bone{xx}+(s_{21}-s_{22})t_2+\Delta_{xx},\nonumber\\
\bo{yy}&=(1-s_{21})\bone{yy}+(s_{21}-s_{22})t_2+\Delta_{yy},\nonumber\\
\bo{zz}&=(1-s_{21})\bone{zz}+(s_{21}-s_{22})t_2+\Delta_{zz},\nonumber\\
\bo{xy}&=(1-s_{21})\bone{xy},\nonumber\\
\bo{xz}&=(1-s_{21})\bone{xz},\nonumber\\
\bo{yz}&=(1-s_{21})\bone{yz}.
\label{eq:C-b2}
\end{align}
At rank three, let $\kappa=(s_{3a}-s_{3b})/2$ and define
\begin{align}
p_x&=\kappa(\bone{xyy}+\bone{xzz}),\nonumber\\
p_y&=\kappa(\bone{xxy}+\bone{yzz}),\nonumber\\
p_z&=\kappa(\bone{xxz}+\bone{yyz}).
\end{align}
The corresponding pair and mixed outputs are
\begin{align}
\bo{xyy}&=(1-s_{3a})\bone{xyy}+p_x,\nonumber\\
\bo{xzz}&=(1-s_{3a})\bone{xzz}+p_x,\nonumber\\
\bo{xxy}&=(1-s_{3a})\bone{xxy}+p_y,\nonumber\\
\bo{yzz}&=(1-s_{3a})\bone{yzz}+p_y,\nonumber\\
\bo{xxz}&=(1-s_{3a})\bone{xxz}+p_z,\nonumber\\
\bo{yyz}&=(1-s_{3a})\bone{yyz}+p_z,\nonumber\\
\bo{xyz}&=(1-s_{3a})\bone{xyz}.
\label{eq:C-b3}
\end{align}
At rank four, set $g=0$ for \Amodel{} and take $g$ from Eq.~\eqref{eq:modelB} for \Bmodel{}. Writing $q_4=(s_{4a}-s_{4b})t_4$, we obtain
\begin{align}
\bo{xxyy}&=(1-s_{4a})\bone{xxyy}+q_4-s_{4a}gD_{zz},\nonumber\\
\bo{xxzz}&=(1-s_{4a})\bone{xxzz}+q_4-s_{4a}gD_{yy},\nonumber\\
\bo{yyzz}&=(1-s_{4a})\bone{yyzz}+q_4-s_{4a}gD_{xx},\nonumber\\
\bo{xyzz}&=(1-s_{4a})\bone{xyzz}+s_{4a}gD_{xy},\nonumber\\
\bo{xyyz}&=(1-s_{4a})\bone{xyyz}+s_{4a}gD_{xz},\nonumber\\
\bo{xxyz}&=(1-s_{4a})\bone{xxyz}+s_{4a}gD_{yz}.
\label{eq:C-b4}
\end{align}
The outgoing fifth- and sixth-order central modes $B_{xxyyz}$, $B_{xxyzz}$, $B_{xyyzz}$, and $B_{xxyyzz}$ all vanish; their fixed-frame counterparts follow from the same recurrence as the lower orders.

\subsection{First-order fixed-frame coefficients}
\begin{align}
\aO{x}&=\tfrac12 F_x.
\label{eq:C-raw-x}\\
\aO{y}&=\tfrac12 F_y.
\label{eq:C-raw-y}\\
\aO{z}&=\tfrac12 F_z.
\label{eq:C-raw-z}
\end{align}

\subsection{Second-order fixed-frame coefficients}
\begin{align}
\aO{xx}&=\bo{xx}+2u_x\aO{x}.
\label{eq:C-raw-xx}\\
\aO{yy}&=\bo{yy}+2u_y\aO{y}.
\label{eq:C-raw-yy}\\
\aO{zz}&=\bo{zz}+2u_z\aO{z}.
\label{eq:C-raw-zz}\\
\aO{xy}&=\bo{xy}+u_y\aO{x}+u_x\aO{y}.
\label{eq:C-raw-xy}\\
\aO{xz}&=\bo{xz}+u_z\aO{x}+u_x\aO{z}.
\label{eq:C-raw-xz}\\
\aO{yz}&=\bo{yz}+u_z\aO{y}+u_y\aO{z}.
\label{eq:C-raw-yz}
\end{align}

\subsection{Third-order fixed-frame coefficients}
\begin{align}
\aO{xyy}&=\bo{xyy}+u_x\aO{yy}+2u_y\aO{xy}-u_y^{2}\aO{x}-2u_xu_y\aO{y}.
\label{eq:C-raw-xyy}\\
\aO{xzz}&=\bo{xzz}+u_x\aO{zz}+2u_z\aO{xz}-u_z^{2}\aO{x}-2u_xu_z\aO{z}.
\label{eq:C-raw-xzz}\\
\aO{xxy}&=\bo{xxy}+u_y\aO{xx}+2u_x\aO{xy}-2u_xu_y\aO{x}-u_x^{2}\aO{y}.
\label{eq:C-raw-xxy}\\
\aO{yzz}&=\bo{yzz}+u_y\aO{zz}+2u_z\aO{yz}-u_z^{2}\aO{y}-2u_yu_z\aO{z}.
\label{eq:C-raw-yzz}\\
\aO{xxz}&=\bo{xxz}+u_z\aO{xx}+2u_x\aO{xz}-2u_xu_z\aO{x}-u_x^{2}\aO{z}.
\label{eq:C-raw-xxz}\\
\aO{yyz}&=\bo{yyz}+u_z\aO{yy}+2u_y\aO{yz}-2u_yu_z\aO{y}-u_y^{2}\aO{z}.
\label{eq:C-raw-yyz}\\
\aO{xyz}&=\bo{xyz}+u_z\aO{xy}+u_y\aO{xz}+u_x\aO{yz}-u_yu_z\aO{x}-u_xu_z\aO{y}-u_xu_y\aO{z}.
\label{eq:C-raw-xyz}
\end{align}

\subsection{Fourth-order fixed-frame coefficients}
\begin{align}
\aO{xxyy}&=\bo{xxyy}+2u_x\aO{xyy}+2u_y\aO{xxy}-u_y^{2}\aO{xx}-u_x^{2}\aO{yy}\nonumber\\*
&\quad-4u_xu_y\aO{xy}+2u_xu_y^{2}\aO{x}+2u_x^{2}u_y\aO{y}.
\label{eq:C-raw-xxyy}\\[4pt]
\aO{xxzz}&=\bo{xxzz}+2u_x\aO{xzz}+2u_z\aO{xxz}-u_z^{2}\aO{xx}-u_x^{2}\aO{zz}\nonumber\\*
&\quad-4u_xu_z\aO{xz}+2u_xu_z^{2}\aO{x}+2u_x^{2}u_z\aO{z}.
\label{eq:C-raw-xxzz}\\[4pt]
\aO{yyzz}&=\bo{yyzz}+2u_y\aO{yzz}+2u_z\aO{yyz}-u_z^{2}\aO{yy}-u_y^{2}\aO{zz}\nonumber\\*
&\quad-4u_yu_z\aO{yz}+2u_yu_z^{2}\aO{y}+2u_y^{2}u_z\aO{z}.
\label{eq:C-raw-yyzz}\\[4pt]
\aO{xyzz}&=\bo{xyzz}+u_y\aO{xzz}+u_x\aO{yzz}+2u_z\aO{xyz}-u_xu_y\aO{zz}\nonumber\\*
&\quad-u_z^{2}\aO{xy}-2u_yu_z\aO{xz}-2u_xu_z\aO{yz}+u_yu_z^{2}\aO{x}+u_xu_z^{2}\aO{y}+2u_xu_yu_z\aO{z}.
\label{eq:C-raw-xyzz}\\[4pt]
\aO{xyyz}&=\bo{xyyz}+u_z\aO{xyy}+u_x\aO{yyz}+2u_y\aO{xyz}-u_xu_z\aO{yy}\nonumber\\*
&\quad-2u_yu_z\aO{xy}-u_y^{2}\aO{xz}-2u_xu_y\aO{yz}+u_y^{2}u_z\aO{x}+2u_xu_yu_z\aO{y}+u_xu_y^{2}\aO{z}.
\label{eq:C-raw-xyyz}\\[4pt]
\aO{xxyz}&=\bo{xxyz}+u_z\aO{xxy}+u_y\aO{xxz}+2u_x\aO{xyz}-u_yu_z\aO{xx}\nonumber\\*
&\quad-2u_xu_z\aO{xy}-2u_xu_y\aO{xz}-u_x^{2}\aO{yz}+2u_xu_yu_z\aO{x}+u_x^{2}u_z\aO{y}+u_x^{2}u_y\aO{z}.
\label{eq:C-raw-xxyz}
\end{align}

\subsection{Fifth-order fixed-frame coefficients}
\begin{align}
\aO{xxyyz}&=u_z\aO{xxyy}+2u_x\aO{xyyz}+2u_y\aO{xxyz}\nonumber\\*
&\quad-2u_xu_z\aO{xyy}-2u_yu_z\aO{xxy}-u_y^{2}\aO{xxz}-u_x^{2}\aO{yyz}\nonumber\\*
&\quad-4u_xu_y\aO{xyz}+u_y^{2}u_z\aO{xx}+u_x^{2}u_z\aO{yy}+4u_xu_yu_z\aO{xy}\nonumber\\*
&\quad+2u_xu_y^{2}\aO{xz}+2u_x^{2}u_y\aO{yz}-2u_xu_y^{2}u_z\aO{x}-2u_x^{2}u_yu_z\aO{y}\nonumber\\*
&\quad-u_x^{2}u_y^{2}\aO{z}.
\label{eq:C-raw-xxyyz}\\[4pt]
\aO{xxyzz}&=u_y\aO{xxzz}+2u_x\aO{xyzz}+2u_z\aO{xxyz}\nonumber\\*
&\quad-2u_xu_y\aO{xzz}-u_z^{2}\aO{xxy}-u_x^{2}\aO{yzz}-2u_yu_z\aO{xxz}\nonumber\\*
&\quad-4u_xu_z\aO{xyz}+u_yu_z^{2}\aO{xx}+u_x^{2}u_y\aO{zz}+2u_xu_z^{2}\aO{xy}\nonumber\\*
&\quad+4u_xu_yu_z\aO{xz}+2u_x^{2}u_z\aO{yz}-2u_xu_yu_z^{2}\aO{x}-u_x^{2}u_z^{2}\aO{y}\nonumber\\*
&\quad-2u_x^{2}u_yu_z\aO{z}.
\label{eq:C-raw-xxyzz}\\[4pt]
\aO{xyyzz}&=u_x\aO{yyzz}+2u_y\aO{xyzz}+2u_z\aO{xyyz}\nonumber\\*
&\quad-u_z^{2}\aO{xyy}-u_y^{2}\aO{xzz}-2u_xu_y\aO{yzz}-2u_xu_z\aO{yyz}\nonumber\\*
&\quad-4u_yu_z\aO{xyz}+u_xu_z^{2}\aO{yy}+u_xu_y^{2}\aO{zz}+2u_yu_z^{2}\aO{xy}\nonumber\\*
&\quad+2u_y^{2}u_z\aO{xz}+4u_xu_yu_z\aO{yz}-u_y^{2}u_z^{2}\aO{x}-2u_xu_yu_z^{2}\aO{y}\nonumber\\*
&\quad-2u_xu_y^{2}u_z\aO{z}.
\label{eq:C-raw-xyyzz}
\end{align}

\subsection{Sixth-order fixed-frame coefficients}
\begin{align}
\aO{xxyyzz}&=2u_z\aO{xxyyz}+2u_y\aO{xxyzz}+2u_x\aO{xyyzz}\nonumber\\*
&\quad-u_z^{2}\aO{xxyy}-u_y^{2}\aO{xxzz}-u_x^{2}\aO{yyzz}-4u_xu_y\aO{xyzz}\nonumber\\*
&\quad-4u_xu_z\aO{xyyz}-4u_yu_z\aO{xxyz}+2u_xu_z^{2}\aO{xyy}+2u_xu_y^{2}\aO{xzz}\nonumber\\*
&\quad+2u_yu_z^{2}\aO{xxy}+2u_x^{2}u_y\aO{yzz}+2u_y^{2}u_z\aO{xxz}+2u_x^{2}u_z\aO{yyz}\nonumber\\*
&\quad+8u_xu_yu_z\aO{xyz}-u_y^{2}u_z^{2}\aO{xx}-u_x^{2}u_z^{2}\aO{yy}-u_x^{2}u_y^{2}\aO{zz}\nonumber\\*
&\quad-4u_xu_yu_z^{2}\aO{xy}-4u_xu_y^{2}u_z\aO{xz}-4u_x^{2}u_yu_z\aO{yz}+2u_xu_y^{2}u_z^{2}\aO{x}\nonumber\\*
&\quad+2u_x^{2}u_yu_z^{2}\aO{y}+2u_x^{2}u_y^{2}u_z\aO{z}.
\label{eq:C-raw-xxyyzz}
\end{align}

\subsection{Evaluation and conservation checks}

The formulas above are evaluated sequentially in order of increasing degree: every term on the right-hand side involves either a previously computed outgoing fixed-frame coefficient $A$ of strictly lower degree or a central output $B$ of the same degree. The three first-order coefficients propagate the force consistently through all higher ranks, and the factorial weights in Eq.~\eqref{eq:recons} already account for all index multiplicities.

By orthogonality, projecting $\bar f_i^*-f_i^{\rm eq}$ recovers each listed $A_\alpha$. Its central transform vanishes for $xxyyz$, $xxyzz$, $xyyzz$, and $xxyyzz$, and the resulting mass and momentum automatically satisfy Eq.~\eqref{eq:collisionchecks27}.

\section{Elimination of kinetic and acoustic modes}
\label{app:six}

\subsection{Transverse restriction}

Let $H$ denote the four-dimensional Schur complement of Eq.~\eqref{eq:mid} obtained after eliminating the kinetic modes, and partition its coordinates into density $\rho$, longitudinal momentum $L$, and transverse momentum $T$. For $z=O(\delta^2)$, inversion symmetry dictates that the density--momentum entries are odd in $\delta$, whereas the momentum block is even. Because $\mx$ maps density solely to momentum, the density--kinetic block of $\mathsf D$ starts at order $\delta^3$. The only possible direct cubic density--transverse coupling is proportional to
\begin{equation}
\sum_i w_i(\nn\cdot\bxi_i)^3(\ee\cdot\bxi_i)=0,
\end{equation}
where the equality follows from fourth-order quadrature isotropy and $\nn\cdot\ee=0$; hence $H_{\rho T},H_{T\rho}=O(\delta^5)$. Because the leading viscous tensor is isotropic, $H_{LT},H_{TL}=O(\delta^4)$. The acoustic block $H_{aa}$ with $a=(\rho,L)$ has diagonal entries of order $\delta^2$ and off-diagonal entries $\cs\delta+O(\delta^3)$, so its inverse $H_{aa}^{-1}$ has bounded diagonal entries and $O(\delta^{-1})$ off-diagonal entries. It follows that
\begin{equation}
H_{Ta} H_{aa}^{-1} H_{aT}=O(\delta^8).
\end{equation}
Consequently, eliminating the acoustic variables does not affect either coefficient retained in Eq.~\eqref{eq:disp}.

\subsection{Sixth-degree form for a zero target}

Set $g_4=\sig\cs^4 F_{\rm eff}$, so that
$z=\nu\delta^2+g_4\delta^4+G\delta^6+\cdots$.
Expanding $\mathsf D$ in powers of $\delta$ yields
\begin{align}
\mathsf D_1&=\mx,\quad
\mathsf D_2=\nu\id,\quad
\mathsf D_3=-\mx^3/12,\nonumber\\
\mathsf D_4&=g_4\id-\nu\mx^2/4,\nonumber\\
\mathsf D_5&=\mx^5/120-\nu^2\mx/4,\nonumber\\
\mathsf D_6&=(G-\nu^3/12)\id-g_4\mx^2/4+\nu\mx^4/24 .
\label{eq:Dseries}
\end{align}
For a zero target, the first three kinetic amplitudes in Eq.~\eqref{eq:kin} are $-\sig\cs V$, $\cs^2B$, and $-\cs^3\kt Y$, and the midpoint operator is symmetric under transposition. In the $\delta^6$ coefficient of $\phi\T(\mathsf D+\Lambda)\phi$, all terms involving $\phi_4$ and $\phi_5$ vanish by the first two kinetic equations. Setting $\phi_0=u$ yields
\begin{align}
0={}&u\T\mathsf D_6u+2u\T\mathsf D_5\phi_1
+2u\T\mathsf D_4\phi_2+\phi_1\T\mathsf D_4\phi_1\nonumber\\
&+2\phi_1\T\mathsf D_3\phi_2+\nu\|\phi_2\|^2
-\phi_3\T\Lambda\phi_3.
\label{eq:stationary}
\end{align}
The final term contains the squared projections of $Y$ onto ranks two and four. With $M_4=V\T L$ and $M_6=L\T L$, Eq.~\eqref{eq:stationary} gives the rate-independent part of Eq.~\eqref{eq:G} at fixed shear and third-order rates,
\begin{align}
R_0={}&F(\tfrac14-m)-\tfrac5{12}m
+(\tfrac m4-\tfrac1{24})M_4+\tfrac1{60}M_6\nonumber\\
&+\tfrac12 B\T W-\tfrac16 L\T\mz B
-\|B\|^2+\|\oP_{21}Y\|^2 .
\label{eq:R0}
\end{align}
Here $F$ denotes the symmetric matrix defined by polarizing the transverse quadratic form; along a nondegenerate quartic eigenvector, it reduces to the corresponding eigenvalue of $F$.

For the remaining projections, decompose $\oP_4=\oP_{4a}+\oP_{4b}$. Since $\oP_4\mz u=0$, we have
\begin{equation}
\oP_4Y=\oP_4\mz(\alpha\oP_{3a}+\beta\oP_{3b})W .
\end{equation}
The sum of the $220$, $202$, and $022$ components is $-6\beta\sum_i n_i^3e_i$, while the sum of the three diagonal second-order components is $-3\sqrt{2}\beta\sum_i n_i^3e_i$. Squaring these sums, dividing by three, and multiplying by $\cs^6$ yields $K_b$ and $K_b/2$, respectively, with the latter giving the bulk contribution in Eq.~\eqref{eq:G}.

\subsection{Evaluation of the spherical averages}
\label{app:average}

For any symmetric transverse form, we extend its quadratic expression to a $3\times3$ matrix by replacing constant terms with multiples of $\ee\T\ee$. For two such extensions $U$ and $V$, the transverse trace satisfies
\begin{align}
\tr(\mathsf P_T U\mathsf P_T V)
={}&\tr(UV)-2(U\nn)\cdot(V\nn)\nonumber\\
&+(\nn\T U\nn)(\nn\T V\nn).
\end{align}
This identity removes the need to select a direction-dependent polarization basis inside the integral. After projection, the resulting polynomial products involving $K_0$ and $R_0$ have degree at most $16$ in $\nn$. Because odd powers of any coordinate integrate to zero, the normalized spherical averages are evaluated via
\begin{align}
\mathbb E[n_x^{2a}n_y^{2b}n_z^{2c}]
&=\frac{(2a-1)!!(2b-1)!!(2c-1)!!}
{(2a+2b+2c+1)!!}.
\end{align}
Using $(-1)!!=1$ together with Eqs.~\eqref{eq:R} and \eqref{eq:R0}, termwise integration yields
\begin{align}
\spher{K_0}{K_0}&=\frac{21911}{6891885000},\\
\spher{R_0}{K_0}&=-\frac{99469008m^2+21231000m+334241}
{27567540000}.
\end{align}
Because the first integral is strictly positive, the objective function is a strictly convex quadratic in $\chi$.

\subsection{Extracting the transverse growth matrix}
\label{app:extraction}

In Eq.~\eqref{eq:testampmat}, let $V$ be a matrix with two orthonormal columns spanning the invariant subspace of the shear branches, which satisfy $\log\mu=-\nu k^2+O(k^4)$ and are dominated by transverse momentum. For small nonzero $k$, these two branches can be isolated jointly via an ordered complex Schur decomposition, even when their eigenvalues coincide. Set $H=V^\dagger\mathsf A V$, so that $\mathsf A V=VH$. Given orthonormal transverse basis vectors $\ee_1$ and $\ee_2$, define
\begin{align}
P_{ai}&=\ee_a\cdot\bxi_i,\qquad W=PV,\nonumber\\
L_T(k,\nn)&=W(\log H)W^{-1},
\label{eq:extract}
\end{align}
where the matrix logarithm is continued from the identity and $W$ is nonsingular for sufficiently small $k$. Replacing $V$ by $VU$ for any unitary $U$ leaves $L_T$ invariant. Because the collision conserves momentum, $P$ also extracts the momentum of the midpoint state. Note that the same physical basis $\{\ee_1,\ee_2\}$ must be used for both $k$ and $k/2$ in Eq.~\eqref{eq:testr}.

For the zero-target collision, the expansion in this basis reads
\begin{equation}
L_T=-\nu k^2\id+\sig\cs^4 Fk^4-\sig\cs^6 Rk^6+O(k^8).
\label{eq:extractseries}
\end{equation}
To see why the off-diagonal entries share the same normalization as in Eq.~\eqref{eq:R0}, let $H_T(z,k)$ denote the transverse Schur complement of the midpoint equation. At $z_0=-\nu k^2$, its derivative through degree two is a scalar multiple of the identity on the transverse plane,
\begin{align}
\partial_z H_T(z_0,k)
&=\big[1+\cs^2(1/4-m)k^2\big]\id+O(k^4).
\label{eq:extractderiv}
\end{align}
Here the term $1/4$ arises from differentiating the cubic term in $2\tanh[(z+\ii k\mx)/2]$, while the kinetic inverse contributes $-m$ because $\mx u$ is a pure shear stress of squared norm $\cs^2$ satisfying $\kt\mx u=\sig\mx u$. Since $L_T-z_0\id=O(k^4)$, retaining the first derivative suffices through degree six; consequently, this normalization acts on the entire quartic matrix and reproduces the $(1/4-m)F$ contribution in Eq.~\eqref{eq:R0}.

For the numerical calculations, we fixed the normalization of the invariant subspace directly. Specifically, we transformed $\mathsf A-\id$ into Hermite coordinates, scaled each rank-$j$ moment by $\ii^j$ to render the operator real, and ordered the two transverse momentum components first. In the resulting block partition,
\begin{equation}
\begin{pmatrix}D&E\\ U&Q\end{pmatrix}
\begin{pmatrix}\id\\ X\end{pmatrix}
=\begin{pmatrix}\id\\ X\end{pmatrix}B,\qquad B=D+EX .
\label{eq:testgraph}
\end{equation}
Because the upper block of the basis is the identity, $L_T=\log(\id+B)$ directly in these coordinates. Starting from $X=0$, we iterated $QX_{\rm new}=XB-U$ using a pivoted factorization of the $25\times25$ block $Q$; this formulation retains both shear modes even at degeneracy. Evaluating $\cos t-1$ as $-2\sin^2(t/2)$ in the streaming shift further avoids catastrophic cancellation.

Across all $115\,320$ growth matrices, the largest absolute residual entry in Eq.~\eqref{eq:testgraph} was $4.63\times10^{-17}$. We further verified $108$ matrices at $65$-digit precision, covering an oblique quadrature direction, the $[210]$ cases, and all four branches of Table~\ref{tab:directions}. The maximum entrywise discrepancy in $L_T$ was $4.84\times10^{-18}$, whereas in $\widehat R$ it reached $2.33\times10^{-7}$ for the pair $k=0.04, 0.02$, illustrating the roundoff amplification inherent in Eq.~\eqref{eq:testr}.

\section{Directional coefficients for the coupled collision}
\label{app:obstruction}

A nonzero lift breaks the transpose symmetry used in Eq.~\eqref{eq:stationary}, whereas a direct recursion bypasses this assumption. For each propagation direction in Table~\ref{tab:directions}, a reflection symmetry fixes the wave vector and isolates an odd polarization: reflection in $y$ for $[100]$, the interchange $x\leftrightarrow y$ or reflection in $z$ for $[110]$, and the interchange $x\leftrightarrow y$ for $[111]$. Each odd subspace contains a single conserved vector $u$, and neither scalar trace mode appears. Moreover, by the threefold rotation about $[111]$ combined with a reflection across a plane containing that axis, the two body-diagonal polarizations are equivalent.

Using $g_4=-\sig(1/36+m)/9$ and the operators in Eq.~\eqref{eq:Dseries}, we initialize $\phi_0=u$ and set
\begin{equation}
\phi_j=-\kt\sum_{l=1}^j\mathsf D_l\phi_{j-l},
\qquad 1\le j\le 5 .
\label{eq:recursion}
\end{equation}
The conservation equation at degree six then determines $G$ via
\begin{equation}
G=-u\T\left[
(\mathsf D_6-G\id)u+\sum_{l=1}^5\mathsf D_l\phi_{6-l}
\right].
\label{eq:direction6}
\end{equation}
The product basis renders this calculation finite. Equivalently, one may work in unnormalized moment coordinates, in which multiplication by a single velocity component acts on the corresponding moment column through
\begin{equation}
M=\begin{pmatrix}
0&1&0\\
1/3&0&1\\
0&2/3&0
\end{pmatrix}.
\end{equation}
This matrix is a diagonal similarity transformation of $\cs Z_1$. Because all conserved momentum coordinates scale by the same factor, both the input and output may be normalized to unit momentum in this representation.

For propagation along a coordinate axis, the transverse subspace closes on the ordered set $(010,110,210,\allowbreak 012,112,212)$. In these coordinates, $\mx=\diag(M,M)$ and
\begin{align}
\kt&=\diag(0,\sig,H,r,1/2)-\tfrac43\sig E_{52},\nonumber\\
H&=\frac1{36\sig}\begin{pmatrix}2&-1\\-1&2\end{pmatrix},
\end{align}
where $E_{52}$ has a single unit entry in row five and column two, mapping the incoming $110$ coefficient into the $112$ target. For arbitrary directions, one uses $\mx=\sum_i n_i M_i$, where $M_i$ acts on factor $i$, together with the corresponding operator $\kt$ from Eqs.~\eqref{eq:K} and \eqref{eq:lift-discrete}. Here the two third-order shifts are $1/(12\sig)$ and $1/(36\sig)$, while the fifth- and sixth-order shifts are both $1/2$.

The two face-diagonal cases can likewise be reduced to six coordinates. Let $pqr^\pm$ denote the sum or difference of the coordinate columns associated with $pqr$ and $qpr$. For the in-plane mode, choose
\begin{equation}
(100^-,200^-,210^-,102^-,202^-,212^-) .
\end{equation}
Then $\mx=\diag(M',M')/\sqrt{2}$, where $M'$ is obtained from $M$ by interchanging the entries $1/3$ and $2/3$, and the two off-diagonal entries of $H$ in $\kt$ change sign. For the out-of-plane mode, use
\begin{equation}
(001,101^+,201^+,111,211^+,221).
\end{equation}
In this case, the block $H$ becomes $\diag(1,3)/(36\sig)$, while
\begin{equation}
\sqrt{2}\mx=
\begin{pmatrix}
0&2&0&0&0&0\\
1/3&0&1&1&0&0\\
0&2/3&0&0&1&0\\
0&2/3&0&0&2&0\\
0&0&1/3&2/3&0&1\\
0&0&0&0&4/3&0
\end{pmatrix}.
\end{equation}
The lift entry in $\kt$ remains unchanged in both cases. For $[111]$, the odd basis consists of the nine columns $(10r',20r',21r')$, antisymmetrized in the first two indices for $r'=0,1,2$. In all of these reduced coordinate systems, the conserved projection is given by the first coordinate.

Substituting these representations into Eqs.~\eqref{eq:recursion} and \eqref{eq:direction6} yields
\begin{align}
87480 G_0={}&6480\sig^5+540\sig^3-94\sig\nonumber\\
&+(25+360\sig-360\sig^2)r,\\
77760(G_{\ppar}-G_0)={}&(480\sig^2-360\sig-30)r\nonumber\\
&+\sig(91-360\sig^2),\\
19440(G_{\pper}-G_0)={}&10r+\sig(19+360\sig-720\sig^2),\\
87480G_t={}&\sig(6480\sig^4-360\sig^2+49).
\end{align}
Forming the indicated linear combinations reproduces Eqs.~\eqref{eq:contrast1} and \eqref{eq:contrast2}. In particular, the body-diagonal coefficient $G_t$ is independent of both fourth-order rates.

\section{Time-centered momentum flux and viscous stress}
\label{app:flux}

\subsection{Collision increment and time centering}

Throughout this appendix, we work in lattice units. Let $\mathcal J_i=\bar f_i^*-\bar f_i$ include both the forcing term and the increment in Eq.~\eqref{eq:source}. Writing $\bm G_F=\bu\bfF\T+\bfF\bu\T$, the vanishing nonequilibrium mass together with Eq.~\eqref{eq:impulse} yields
\begin{align}
\bm{\Pi}^{\rm neq}&=\sum_i(\bar f_i-f_i^{\rm eq})\bxi_i\bxi_i\T=\bm{c}^{(2)},\nonumber\\
\widehat{\bm{\Pi}}&=\bm{\Pi}^{\rm neq}+\tfrac12\bm G_F=\bm{b}^{(2)}.
\label{eq:storedstress}
\end{align}
Translating the second-order collision~\eqref{eq:second} to the fixed frame gives the exact identity
\begin{align}
\sum_i\mathcal J_i\bxi_i\bxi_i\T
&=-\Sop_2\widehat{\bm{\Pi}}+\bm G_F+\bm{\Delta}\nonumber\\
&=-\Sop_2\bm{\Pi}^{\rm neq}+(\id-\Sop_2/2)\bm G_F+\bm{\Delta},
\label{eq:secondchange}
\end{align}
where the force and velocity are evaluated at the same time level. In dimensional units, the impulse terms carry a factor of $\dt$, appearing as $\dt\,\bm G_F$.

Set $\partial_t=\epsilon\partial_{t_1}+\epsilon^2\partial_{t_2}$, $\nabla=\epsilon\nabla_1$, and $\bfF=\epsilon\bfF_1$; the increment~\eqref{eq:source} is likewise first order in $\epsilon$. With $D_{1i}=\partial_{t_1}+\bxi_i\cdot\nabla_1$, the first two orders of the Taylor expansion read
\begin{align}
D_{1i}f_i^{\rm eq}&=\mathcal J_i^{(1)},\\
\partial_{t_2} f_i^{\rm eq}+D_{1i}\bar f_i^{(1)}
+\tfrac12 D_{1i}\mathcal J_i^{(1)}&=\mathcal J_i^{(2)} ,
\end{align}
where superscripts denote gradient order. Equations~\eqref{eq:macro} and \eqref{eq:collisionchecks27} give
\begin{align}
\sum_i\bxi_i\bar f_i^{(1)}=-\bfF_1/2,\qquad
\sum_i\bxi_i\mathcal J_i^{(1)}=\bfF_1 ,
\end{align}
whose time derivatives cancel at second order. The first-order mass and momentum equations are
\begin{align}
\partial_{t_1}\rho+\nabla_1\cdot(\rho\bu)&=0,\\
\partial_{t_1}(\rho\bu)+
\nabla_1\cdot(\rho\bu\bu\T+\rho\cs^2\id)&=\bfF_1.
\end{align}
Let $\bm b_1$ and $\bm c_1$ denote the first-gradient parts of $\widehat{\bm{\Pi}}$ and $\bm{\Pi}^{\rm neq}$, respectively. For brevity, we suppress the order subscript on gradients, forces, and the correction, and define
\begin{align*}
\bm N&=\rho\cs^2[\nabla\bu+(\nabla\bu)\T],\\
\bm E&=\diag(d_x,d_y,d_z),
\end{align*}
with $d_\gamma$ given by Eq.~\eqref{eq:cubicgrad}. Using the Euler equations above, the time derivative of the equilibrium second moment plus the divergence of the third moment reduces to $\bm N+\bm G_F-\bm E$. Equating this result to the first line of Eq.~\eqref{eq:secondchange} yields
\begin{equation}
\bm b_1=-\Sop_2^{-1}\bm N+\Sop_2^{-1}(\bm E+\bm{\Delta}).
\label{eq:b1}
\end{equation}
The second-order momentum equation reads $\partial_{t_2}(\rho\bu)+\nabla_1\cdot\bm{\Pi}_1=0$, where the flux incorporates half of the collision increment. Substituting $\bm c_1=\bm b_1-\bm G_F/2$ gives
\begin{align}
\bm{\Pi}_1&=\bm c_1+\tfrac12\sum_i\mathcal J_i^{(1)}\bxi_i\bxi_i\T\nonumber\\
&=-(\Sop_2^{-1}-\id/2)\bm N\nonumber\\
&\quad+(\Sop_2^{-1}-\id/2)\bm E+\Sop_2^{-1}\bm{\Delta}.
\label{eq:flux}
\end{align}
The two defect terms cancel when $\bm{\Delta}=-(\id-\Sop_2/2)\bm E$. Decomposing $\bm E$ into its deviatoric part and $\bar d\,\id$ recovers Eq.~\eqref{eq:source} with $\dt=1$, in which the half-step factor is already absorbed.

\subsection{Kinetic stress and the hydrodynamic limit}
\label{sec:stress}

The corrected flux produces the viscous stress
\begin{align}
-\bm{\Pi}_1={}&\rho\nu\left[\nabla\bu+(\nabla\bu)\T
-\tfrac23(\nabla\cdot\bu)\id\right]\nonumber\\
&+\rho\zeta(\nabla\cdot\bu)\id,
\end{align}
with the viscosities defined in Eq.~\eqref{eq:nu}; neither depends on any third- or fourth-order rate. Equation~\eqref{eq:b1} accordingly simplifies to $\bm b_1=-\Sop_2^{-1}\bm N+\bm E/2$. Writing $G_{ij}=\partial_j u_i$, $\bm S=(\bm G+\bm G\T)/2$, and $\bm S^d=\bm S-\id\,\tr(\bm S)/3$, the stored populations satisfy
\begin{align}
\dev(\widehat{\bm{\Pi}}-\bm{E}/2)
&=-\frac{2\rho\cs^2}{s_{21}}\bm{S}^d+O(\epsilon^2),\nonumber\\
-\left(1-\tfrac{s_{21}}2\right)\dev(\widehat{\bm{\Pi}}-\bm{E}/2)
&=2\rho\nu \bm{S}^d+O(\epsilon^2).
\label{eq:stress}
\end{align}
The subtraction of $\bm E/2$ applies solely to the stress diagnostic; the fourth-order target in \Bmodel{} retains the unmodified deviator $\bm D=\dev\widehat{\bm{\Pi}}$ from Eq.~\eqref{eq:storedstress}.

For a smoothly varying effective viscosity $\nu_{\rm eff}=\nu+\nu_{\rm add}>0$, setting $s_{21}=(1/2+\nu_{\rm eff}/\cs^2)^{-1}$ locally replaces $\nu$ with $\nu_{\rm eff}$ in Eq.~\eqref{eq:stress} while leaving $s_{22}$ independent. In the low-Mach-number limit $\rho\to\rho_0$, the leading-order equations reduce to
\begin{align}
\nabla\cdot\bu&=0,\nonumber\\
\partial_t\bu+(\bu\cdot\nabla)\bu
&=-\frac{\nabla p^*}{\rho_0}
+\nabla\cdot(2\nu_{\rm eff} \bm{S}^d)+\frac{\bfF}{\rho_0},
\label{eq:hydro}
\end{align}
where $p^*$ absorbs the isotropic stress. Both the dispersion analysis and the simulations use $\nu_{\rm add}=0$.

\subsection{An invariant local shear viscosity}

A scalar function of rotational invariants can modify the shear viscosity without altering the tensor decomposition. As an illustration, the squared-gradient closure of Nicoud and Ducros~\cite{Nicoud1999} uses the tensors $\bm G$ and $\bm S$ defined above together with
\begin{align}
\bm W&=\dev\sym(\bm G^2),\qquad (\bm G^2)_{ij}=G_{ik}G_{kj},\nonumber\\
\nu_{\rm add}
&=(C_w\ell)^2\frac{(\bm W:\bm W)^{3/2}}
{(\bm S:\bm S)^{5/2}+(\bm W:\bm W)^{5/4}} ,
\label{eq:invariant}
\end{align}
where $C_w$ is dimensionless and $\ell$ is a prescribed length scale, such as $(\Delta x\Delta y\Delta z)^{1/3}$ on a Cartesian cell; $\nu_{\rm add}$ is set to zero if both invariants vanish. Under a constant rotation $R$, each tensor $X\in\{\bm G,\bm S,\bm W\}$ transforms as $R X R\T$, leaving their contractions invariant. Because the rotation-dependent part of $\bm G^2$ requires the full velocity gradient, it cannot be obtained from the symmetric stress in Eq.~\eqref{eq:stress} alone. This scalar augmentation acts exclusively on the shear viscosity; any accompanying adjustment of higher-order rates via a parameterization constitutes a separate modeling choice.

\section{Phase error of the advected normal mode}
\label{app:phase}

For the $[110]$ wave of Sec.~\ref{sec:testtranslation}, reflection in $z$ isolates a nine-dimensional odd subspace spanned by Hermite indices $(a,b,1)$ with $0\le a,b\le2$, in which only $001$ is conserved. Because the perturbations of $\rho$ and $j_x$ vanish in this subspace, Eq.~\eqref{eq:dd} evaluates to zero, rendering the linear normal-mode dispersion independent of the cubic correction.

We work in unnormalized Hermite coordinates translated by the constant velocity $U\bm e_x$, writing $c=\cs^2=1/3$ and $\zeta=-\ii\kappa$. After factoring out $e^{\zeta U}$, multiplication by the streaming velocity is represented by
\begin{align}
K&=M_U\otimes\id+\id\otimes M_0,\nonumber\\
M_U&=\begin{pmatrix}
0&1&0\\
c&0&1\\
-U^3&2c-3U^2&-3U
\end{pmatrix},
\label{eq:advK}
\end{align}
where $M_0=M_U|_{U=0}$. The last row follows from translating the three supported Hermite orders along the $x$-axis and subtracting $U\id$; in particular, the $-U^3$ entry reflects the lattice identity $\xi_x^3=\xi_x$.

Let $C$ denote the collision Jacobian in these coordinates, $e$ the unit vector of $001$, and $\lambda=\mu e^{-\zeta U}$. Writing $v=\sum_{j\ge0}v_j\zeta^j$ with $v_0=e$ and $e\T v_j=0$ for $j>0$, together with $\lambda=1+\sum_{j\ge1}\lambda_j\zeta^j$, the expansion of $e^{\zeta K}Cv=\lambda v$ yields
\begin{align}
b_j&=\sum_{l=1}^j\frac{K^l}{l!}Cv_{j-l},\qquad
\lambda_j=e\T b_j,\nonumber\\
(\id-C)v_j&=b_j-\sum_{l=1}^j\lambda_l v_{j-l},
\label{eq:phaseiteration}
\end{align}
where the final equation is solved on the kinetic subspace. Set $t_2=1/s_{21}$ and $t_b=1/s_{3b}$. The $101$ and $011$ stresses relax at rate $s_{21}$, whereas the sum $201+021$ relaxes at rate $s_{3b}$. The entries required through cubic order are
\begin{align}
(v_1)_{101}=(v_1)_{011}&=ct_2,\nonumber\\
(v_1)_{201}+(v_1)_{021}&=-t_bU^3,\nonumber\\
(v_2)_{101}+(v_2)_{011}&=-t_2(t_b-1/2)U^3 .
\end{align}
Introducing $y=(t_2-1/2)(t_b-1/2)$ in the conserved row gives
\begin{equation}
\log\mu=U\zeta+2\nu\zeta^2+
(1/12-y)U^3\zeta^3+O(\zeta^4).
\end{equation}
Since $\omega=-\mathrm{Im}\log\mu$ and even powers of $\zeta$ are real, this immediately yields Eq.~\eqref{eq:normalphase}.

For \Amodel{}, the cubic coefficient vanishes. Extending Eq.~\eqref{eq:phaseiteration} by two additional orders with the rates in Eq.~\eqref{eq:modelA} gives
\begin{align}
\epsilon_{\omega,\perp}&=-\frac{\mathrm{Ma}}{1080}\,\mathcal Q\,\kappa^4+O(\kappa^6),\nonumber\\
\mathcal Q&=1-60m-(432m+45)U^4\nonumber\\
&\quad+\big[2(1+12m)(1+48m)\chi+48m-14\big]U^2 .
\label{eq:phaseA}
\end{align}
At $\sig=0.05$ and $\mathrm{Ma}=0.30$, the predicted coefficient of $\kappa^4$ is $-1.76768\times10^{-4}$, in close agreement with the time-domain measurement of $-1.76746\times10^{-4}$ at $N=512$.

\section{Phase matrix for arbitrary translation}
\label{app:phasegeneral}

\subsection{Expansion of the shear subspace}

Let $\bm k=k\nn$, $q=-\ii k$, $P=\id-\nn\nn\T$, and $\rho=1$, and translate the Hermite coordinates by $\bm U$. With $M_{U_i}$ from Eq.~\eqref{eq:advK} acting on axis $i$, define $K=\sum_i n_i M_{U_i}^{[i]}$. The comoving update takes the form $e^{qK}(C+qS+O(q^3))$, where $C$ is the collision Jacobian and the centered source $S$ is odd in $q$ with vanishing conserved rows.

Let $V$ lift the transverse velocity into the two-dimensional
invariant subspace, normalized by $P(V\vel)^{(1)}=\vel$
for $\vel\perp\nn$, where superscripts denote Hermite rank.
Expanding $V=V_0+qV_1+q^2V_2+\cdots$, with $V_0\vel$
containing only the momentum $\vel$, and writing the comoving
logarithm as $L=q^2L_2+q^3L_3+\cdots$, invariance requires
\begin{equation}
(C+qS+O(q^3))V=e^{-qK}Ve^L .
\label{eq:movsubspace}
\end{equation}
Set $w_j=V_j\vel$, and for $c=\cs^2$ define
\begin{align}
A&=c(\nn\vel\T+\vel\nn\T),\qquad
D=\diag(3n_i U_i^2v_i),\nonumber\\
H_{iij}&=-n_i U_i^3 v_j\quad(i\ne j),
\end{align}
where the tensor $H$ is symmetric and all remaining independent
components vanish. Equation~\eqref{eq:advK} yields
$(Kw_0)^{(2)}=A-D$ and $(Kw_0)^{(3)}=H$, while
the only nonzero block of $Sw_0$ is $(\id-\Sop_2/2)D$.
Writing $T_r=\Sop_r^{-1}$, the linear term of
Eq.~\eqref{eq:movsubspace} gives
\begin{equation}
w_1^{(2)}=T_2 A-D/2,\qquad w_1^{(3)}=T_3 H .
\end{equation}
At quadratic order, the mass equation implies
$\nn\T w_1^{(1)}=0$, while the momentum equation gives
$L_2\vel=c\nn w_1^{(0)}+\sig A\nn$, whence
$w_1^{(0)}=0$ and $L_2=\nu\id$ on the transverse
plane. Consequently, $w_1$ has no conserved components and $Sw_1=0$.

For a symmetric matrix $B$, define
$F(B)=\diag(-3n_i U_i B_{ii})$.
On the third-order block, $T_3$ acts on the retained pairs and the mixed component. Writing $\widehat T_r=T_r-\id/2$, we set
\begin{align}
R&=(Kw_1-K^2w_0/2)^{(2)}\nonumber\\
&=(\widehat T_3 H)\cdot\nn+\sig F(A),\qquad
w_2^{(2)}=T_2 R,\\
(K^2w_0)^{(2)}&=H\cdot\nn+F(A-D).
\end{align}
The projected momentum at cubic order is therefore
\begin{align}
L_3\vel
&=P\left[\sig R-\tfrac1{12}(K^2w_0)^{(2)}\right]\nn .
\label{eq:phasecontract}
\end{align}
Because the trace of the stress contributes only to the longitudinal
momentum, neither the fourth-order target nor its rates
enter this contraction.

Set $X=x-1/12$, $Y=y-1/12$, $a_i=n_i U_i^3$,
$a=\sum_i a_i$, and $b=\sum_i n_i^2a_i$. The $iij$
component of $(\sig\widehat T_3-\id/12)H$ equals
$-[X a_i+(Y-X)(a-a_j)/2]v_j$ for $i\ne j$.
Contracting twice with $\nn$, invoking $\nn\T\vel=0$, and
dropping terms parallel to $\nn$ yields
$-L_3=\mathsf E=P\diag(E_i)P$, with
\begin{align}
E_i={}&X(b-3n_i^2a_i)
+\tfrac{Y-X}{2}(1-3n_i^2)(a-a_i)\nonumber\\
&+2(\sig^2-\tfrac1{12})n_i^3U_i
+\tfrac34 n_i^3 U_i^3 .
\label{eq:generalphase}
\end{align}
Thus, $\mathsf E$ is symmetric even when the full collision operator is
nonsymmetric, and its eigenvectors in the transverse plane
select the leading phase branches.

On a fixed interval of $\nu k^2t$ bounded away from zero, factoring out the common translation and damping leaves $\id_T-\ii k^3t\,\mathsf E+O(k^2)$. For equilibrium initial data, the $O(k)$ mismatch with the shear subspace is purely kinetic, so its influence on the conserved variables is $O(k^2)$. The phase along $\vel$ is therefore $-k^3t\,\vel\T\mathsf E\vel+O(k^2)$, while $B/A=-\ii k^3t\,\bm f\T\mathsf E\vel+O(k^2)$. Fitting these slopes recovers Eq.~\eqref{eq:phasemeasure} even at zero advection frequency.

\subsection{Angular dependence and cancellation}

For \Amodel{} with $\bm U=U\ee_x$, let $d=n_y^2+n_z^2>0$ and $n_x U\ne0$. In the basis of Eq.~\eqref{eq:obliquebasis}, set $J_{ij}=\cs P_{ij}/(X n_x U^3)$. Equation~\eqref{eq:generalphase} then yields
\begin{align}
J_{22}&=n_x^2-\tfrac12+3n_y^2n_z^2/d,\nonumber\\
J_{12}&=\tfrac32 n_x n_y n_z(n_y^2-n_z^2)/d .
\label{eq:axialphase}
\end{align}
If $n_y^2=n_z^2$, then $J_{22}=(1+n_x^2)/4>0$; otherwise, $J_{12}=0$ requires $n_y n_z=0$. Consequently, $\ee_2$ has zero leading eigenphase error precisely on the face diagonals containing $x$, where $n_x^2=1/2$ and $n_y n_z=0$.

Equation~\eqref{eq:planarphase} recovers Eq.~\eqref{eq:normalphase} at $\theta=\pi/4$, with $k=\sqrt2\kappa$. Achieving cancellation at every planar angle for an axial translation would require $X=Y=0$, yet even this choice cannot guarantee fourth-order phase accuracy for arbitrary translations. For $\bm U=U\nn$ along $[111]$, each diagonal entry of Eq.~\eqref{eq:generalphase} reduces to
\begin{equation}
\frac{E_i}{U}=\frac{2}{9}(\sig^2-1/12)+\frac{U^2}{36}.
\label{eq:bodyphase}
\end{equation}
This coefficient is independent of both the third- and fourth-order rates and therefore cannot vanish at all speeds.

\begin{table}[tbp]
    \caption{Measured transverse phase matrix for \Amodel{} with the source enabled, $\sig=0.05$, and $\mathrm{Ma}=0.30$. Each entry is extrapolated in $k^2$ from the three finest grids. Here $\bm\ell$ is the wave index, $\bm r=\bm d/|\bm d|$, and $h=\sqrt[3]{2}$. We use Eq.~\eqref{eq:obliquebasis} with $\alpha=0$. Displayed zeros reflect rounding.}
    \label{tab:phasegrid}
    \centering\small
    \renewcommand{\arraystretch}{0.96}
    \begin{tabular}{rllrrr}
        \toprule
        Pair & $\bm\ell$ & $\bm d$ & $10^3 P_{11}$ & $10^3 P_{12}$ & $10^3 P_{22}$\\
        \midrule
        1 & $(1,1,0)$ & $(1,0,0)$ & $-7.4101$ & $0.0000$ & $0.0000$\\
        2 & $(2,1,0)$ & $(1,0,0)$ & $-5.9267$ & $0.0000$ & $0.0902$\\
        3 & $(2,1,0)$ & $(1,2,0)$ & $-5.7868$ & $0.0000$ & $-0.0242$\\
        4 & $(1,1,0)$ & $(1,0,1)$ & $-1.8837$ & $2.6640$ & $-3.7674$\\
        5 & $(1,1,1)$ & $(1,0,0)$ & $-5.4212$ & $0.0000$ & $0.0647$\\
        6 & $(1,1,1)$ & $(1,2,3)$ & $-4.6494$ & $1.2819$ & $-4.7337$\\
        7 & $(1,2,3)$ & $(1,0,0)$ & $-0.7496$ & $-0.0059$ & $0.0148$\\
        8 & $(1,2,3)$ & $(2,-1,3)$ & $-1.3756$ & $-2.5802$ & $-4.1568$\\
        9 & $(1,2,3)$ & $(2,3,-1)$ & $-0.0918$ & $1.4160$ & $-1.8719$\\
        10 & $(1,2,3)$ & $(-2,1,-3)$ & $1.3756$ & $2.5802$ & $4.1568$\\
        11 & $(1,2,3)$ & $(1,2,3)$ & $-1.1906$ & $1.8094$ & $-8.2516$\\
        12 & $(1,2,3)$ & $(1,1,-1)$ & $3.0696$ & $0.0000$ & $-1.5570$\\
        13 & $(1,2,2)$ & $(1,1,0)$ & $-1.5559$ & $1.5757$ & $-4.7469$\\
        14 & $(-3,1,2)$ & $(-3,2,-1)$ & $-1.3756$ & $2.5802$ & $-4.1568$\\
        15 & $(2,1,0)$ & $(1,h,0)$ & $-6.5675$ & $0.0000$ & $0.0000$\\
        16 & $(1,1,0)$ & $(2,1,0)$ & $-10.5662$ & $0.0000$ & $0.0000$\\
        17 & $(1,2,0)$ & $(1,0,0)$ & $-3.0084$ & $0.0000$ & $-0.0451$\\
        18 & $(1,1,1)$ & $(1,1,1)$ & $-5.1389$ & $0.0000$ & $-5.1389$\\
        19 & $(2,0,0)$ & $(1,0,0)$ & $0.1680$ & $0.0000$ & $0.1680$\\
        20 & $(3,1,0)$ & $(1,0,0)$ & $-3.4643$ & $0.0000$ & $0.1275$\\
        21 & $(1,3,0)$ & $(1,0,0)$ & $-1.1973$ & $0.0000$ & $-0.0425$\\
        \bottomrule
    \end{tabular}
\end{table}

\subsection{Directions and numerical checks}

With the source disabled, let $Q=(\ee_1,\ee_2)$ and $\eta=\nu k^2 t$. Equation~\eqref{eq:obliquedamping} gives the dimensionless damping matrix and projected amplitude
\begin{align}
\mathsf D&=\id_2-9Q\T\diag(n_i^2 U_i^2)Q,\nonumber\\
|A_j(t)/A_j(0)|&\longrightarrow
[\exp(-\eta\mathsf D)]_{jj}
\label{eq:projecteddamping}
\end{align}
for input $\ee_j$ at fixed $\eta$. We fit the logarithm of this expression over $0.2\le\eta\le1$; a nondiagonal $\mathsf D$ generally produces a sum of two exponentials, whereas with the source enabled, $\mathsf D=\id_2$.

Table~\ref{tab:phasegrid} lists the complete set of direction pairs. Each time series comprises the initial condition and 480 rounded sampling intervals, reduced to one sample per step whenever fewer than 480 steps fit within one decay time; the largest measured phase increment remained below $1.187$ rad. Reversing the translation direction (pairs 8 and 10) reverses the sign of the phase matrix. Under the signed permutation $(x,y,z)\mapsto(-z,x,y)$, pair 8 maps to pair 14: the diagonal entries agree, whereas the off-diagonal entry changes sign because the normal in Eq.~\eqref{eq:obliquebasis} transforms as an axial vector. Across all five models, grids, polarizations, and source settings, the damping ratios in these symmetry checks agreed to within $9.2\times10^{-15}$, and the signed phase shifts $(\omega_e-\omega_0)/(k\cs)$ agreed to within $3.0\times10^{-16}$ after accounting for reversal.

For the polarization sweep, we used pairs 4 and 8 together with the additional pair $\bm\ell=(-2,1,3)$, $\bm d=(0.37,-0.81,1.27)$. The angles (in degrees) were $0,15,23,35.26438968,55,75,90$, with the fourth angle set to $\arctan(1/\sqrt2)$. In the small-amplitude limit, the vector response to a rotated input should equal the corresponding linear combination of the two unrotated responses. Including the longitudinal component, the maximum discrepancy normalized by $a$ across all 1296 rotated traces was $5.78\times10^{-13}$.

As an independent check of the phase reduction, we performed full $32^3$-grid simulations for $\bm\ell=(1,2,-3)$ and $(-2,4,2)$ with $\bm d=(2,-1,3)$ and $(3,2,1)$, respectively, corresponding to waves with 32 and 16 distinct phases. At $\alpha=23^\circ$, $a/\cs=0.02$, and $\mathrm{Ma}=0.30$, all three complex velocity projections agreed with the reduced update to within $9.18\times10^{-17}$ in lattice units over the first five steps, including the initial condition.

\let\OriginalBibSection\bibsection
\renewcommand{\bibsection}{\OriginalBibSection\pdfbookmark[1]{References}{references}}
\bibliographystyle{elsarticle-num}
\bibliography{references}

@article{Shan1998,
  author = {Shan, Xiaowen and He, Xiaoyi},
  title = {Discretization of the velocity space in the solution of the {Boltzmann} equation},
  journal = {Phys. Rev. Lett.},
  volume = {80},
  pages = {65--68},
  year = {1998},
  doi = {10.1103/PhysRevLett.80.65}
}

@article{Shan2006b,
  author = {Shan, Xiaowen and Yuan, Xue-Feng and Chen, Hudong},
  title = {Kinetic theory representation of hydrodynamics: A way beyond the {Navier--Stokes} equation},
  journal = {J. Fluid Mech.},
  volume = {550},
  pages = {413--441},
  year = {2006},
  doi = {10.1017/S0022112005008153}
}

@article{Nie2008Galilean,
  author = {Nie, X. B. and Shan, Xiaowen and Chen, Hudong},
  title = {{Galilean} invariance of lattice {Boltzmann} models},
  journal = {EPL},
  volume = {81},
  number = {3},
  pages = {34005},
  year = {2008},
  doi = {10.1209/0295-5075/81/34005}
}

@article{Shan2016Lattices,
  author = {Shan, Xiaowen},
  title = {The mathematical structure of the lattices of the lattice {Boltzmann} method},
  journal = {J. Comput. Sci.},
  volume = {17},
  pages = {475--481},
  year = {2016},
  doi = {10.1016/j.jocs.2016.03.002}
}

@article{Shan2019,
  author = {Shan, Xiaowen},
  title = {Central-moment-based {Galilean}-invariant multiple-relaxation-time collision model},
  journal = {Phys. Rev. E},
  volume = {100},
  pages = {043308},
  year = {2019},
  doi = {10.1103/PhysRevE.100.043308}
}

@article{Li2021,
  author = {Li, Xuhui and Shan, Xiaowen},
  title = {Rotational symmetry of the multiple-relaxation-time collision model},
  journal = {Phys. Rev. E},
  volume = {103},
  pages = {043309},
  year = {2021},
  doi = {10.1103/PhysRevE.103.043309}
}

@article{Shan2021,
  author = {Shan, Xiaowen and Li, Xuhui and Shi, Yangyang},
  title = {A multiple-relaxation-time collision model by {Hermite} expansion},
  journal = {Philos. Trans. R. Soc. A},
  volume = {379},
  pages = {20200406},
  year = {2021},
  doi = {10.1098/rsta.2020.0406}
}

@article{Latt2006a,
  author = {Latt, Jonas and Chopard, Bastien},
  title = {Lattice {Boltzmann} method with regularized pre-collision distribution functions},
  journal = {Math. Comput. Simul.},
  volume = {72},
  pages = {165--168},
  year = {2006},
  doi = {10.1016/j.matcom.2006.05.017}
}

@article{Mattila2017,
  author = {Mattila, Keijo K. and Philippi, Paulo C. and Hegele, Luiz A.},
  title = {High-order regularization in lattice-{Boltzmann} equations},
  journal = {Phys. Fluids},
  volume = {29},
  pages = {046103},
  year = {2017},
  doi = {10.1063/1.4981227}
}

@article{Coreixas2017,
  author = {Coreixas, Christophe and Wissocq, Gauthier and Puigt, Guillaume and Boussuge, Jean-Fran{\c{c}}ois and Sagaut, Pierre},
  title = {Recursive regularization step for high-order lattice {Boltzmann} methods},
  journal = {Phys. Rev. E},
  volume = {96},
  pages = {033306},
  year = {2017},
  doi = {10.1103/PhysRevE.96.033306}
}

@article{Shi2026Overset,
  author = {Shi, Haodong and Li, Xuhui and Shan, Xiaowen},
  title = {The overset-grid implementation in the multiple-relaxation-time regularized lattice {Boltzmann} model},
  journal = {Phys. Fluids},
  volume = {38},
  pages = {107423},
  year = {2026},
  doi = {10.1063/5.0355841}
}

@article{Dubois2009,
  author = {Dubois, Fran{\c{c}}ois and Lallemand, Pierre},
  title = {Towards higher order lattice {Boltzmann} schemes},
  journal = {J. Stat. Mech.: Theory Exp.},
  volume = {2009},
  number = {06},
  pages = {P06006},
  year = {2009},
  doi = {10.1088/1742-5468/2009/06/P06006}
}

@article{Dubois2011,
  author = {Dubois, Fran{\c{c}}ois and Lallemand, Pierre},
  title = {Quartic parameters for acoustic applications of lattice {Boltzmann} scheme},
  journal = {Comput. Math. Appl.},
  volume = {61},
  pages = {3404--3416},
  year = {2011},
  doi = {10.1016/j.camwa.2011.01.011}
}

@article{Augier2014,
  author = {Augier, Adeline and Dubois, Fran{\c{c}}ois and Graille, Benjamin and Lallemand, Pierre},
  title = {On rotational invariance of lattice {Boltzmann} schemes},
  journal = {Comput. Math. Appl.},
  volume = {67},
  pages = {239--255},
  year = {2014},
  doi = {10.1016/j.camwa.2013.06.009}
}

@article{Wissocq2020,
  author = {Wissocq, Gauthier and Coreixas, Christophe and Boussuge, Jean-Fran{\c{c}}ois},
  title = {Linear stability and isotropy properties of athermal regularized lattice {Boltzmann} methods},
  journal = {Phys. Rev. E},
  volume = {102},
  pages = {053305},
  year = {2020},
  doi = {10.1103/PhysRevE.102.053305}
}

@article{Geier2015,
  author = {Geier, Martin and Sch{\"o}nherr, Martin and Pasquali, Andrea and Krafczyk, Manfred},
  title = {The cumulant lattice {Boltzmann} equation in three dimensions: Theory and validation},
  journal = {Comput. Math. Appl.},
  volume = {70},
  pages = {507--547},
  year = {2015},
  doi = {10.1016/j.camwa.2015.05.001}
}

@article{Geier2017,
  author = {Geier, Martin and Pasquali, Andrea and Sch{\"o}nherr, Martin},
  title = {Parametrization of the cumulant lattice {Boltzmann} method for fourth order accurate diffusion part {I}: Derivation and validation},
  journal = {J. Comput. Phys.},
  volume = {348},
  pages = {862--888},
  year = {2017},
  doi = {10.1016/j.jcp.2017.05.040}
}

@article{Guo2002,
  author = {Guo, Zhaoli and Zheng, Chuguang and Shi, Baochang},
  title = {Discrete lattice effects on the forcing term in the lattice {Boltzmann} method},
  journal = {Phys. Rev. E},
  volume = {65},
  pages = {046308},
  year = {2002},
  doi = {10.1103/PhysRevE.65.046308}
}

@article{LiShan2023Force,
  author = {Li, Zuoxu and Shan, Xiaowen},
  title = {Body-force modelling in thermal compressible flows with the lattice {Boltzmann} method},
  journal = {J. Fluid Mech.},
  volume = {964},
  pages = {A14},
  year = {2023},
  doi = {10.1017/jfm.2023.328}
}

@article{Li2024,
  author = {Li, Xuhui and Li, Zuoxu and Duan, Wenyang and Shan, Xiaowen},
  title = {Self-consistent force scheme in the spectral multiple-relaxation-time lattice {Boltzmann} model},
  journal = {Phys. Rev. E},
  volume = {109},
  pages = {015301},
  year = {2024},
  doi = {10.1103/PhysRevE.109.015301}
}

@article{Dellar2014,
  author = {Dellar, Paul J.},
  title = {Lattice {Boltzmann} algorithms without cubic defects in {Galilean} invariance on standard lattices},
  journal = {J. Comput. Phys.},
  volume = {259},
  pages = {270--283},
  year = {2014},
  doi = {10.1016/j.jcp.2013.11.021}
}

@article{Saadat2021,
  author = {Saadat, Mohammad Hossein and Dorschner, Benedikt and Karlin, Ilya},
  title = {Extended lattice {Boltzmann} model},
  journal = {Entropy},
  volume = {23},
  pages = {475},
  year = {2021},
  doi = {10.3390/e23040475}
}

@article{Yahia2021,
  author = {Yahia, Eman and Schupbach, William and Premnath, Kannan N.},
  title = {Three-dimensional central moment lattice {Boltzmann} method on a cuboid lattice for anisotropic and inhomogeneous flows},
  journal = {Fluids},
  volume = {6},
  pages = {326},
  year = {2021},
  doi = {10.3390/fluids6090326}
}

@misc{Li2026RLB_REVIEW,
 author = {Li, Xuhui and Shan, Xiaowen and Duan, Wenyang},
 title = {Theoretical progress on regularized lattice {Boltzmann} collision models on weakly incompressible and compressible thermal flows},
 year = {2026},
 eprint = {2610.35134},
 archivePrefix = {arXiv},
 primaryClass = {physics.comp-ph}
}

@article{DeRosisLuo2019,
  author = {{De Rosis}, Alessandro and Luo, Kai H.},
  title = {Role of higher-order {Hermite} polynomials in the central-moments-based lattice {Boltzmann} framework},
  journal = {Phys. Rev. E},
  volume = {99},
  pages = {013301},
  year = {2019},
  doi = {10.1103/PhysRevE.99.013301}
}

@misc{Malaspinas2015,
 author = {Malaspinas, Orestis},
 title = {Increasing stability and accuracy of the lattice {Boltzmann} scheme: recursivity and regularization},
 year = {2015},
 eprint = {1505.06900},
 archivePrefix = {arXiv},
 primaryClass = {physics.flu-dyn}
}

@article{Nicoud1999,
 author = {Nicoud, Franck and Ducros, Fr{\'e}d{\'e}ric},
 title = {Subgrid-scale stress modelling based on the square of the velocity gradient tensor},
 journal = {Flow Turbul. Combust.},
 volume = {62},
 pages = {183--200},
 year = {1999},
 doi = {10.1023/A:1009995426001}
}

@article{BGK1954,
  author = {Bhatnagar, P. L. and Gross, E. P. and Krook, M.},
  title = {A model for collision processes in gases. {I}. Small amplitude processes in charged and neutral one-component systems},
  journal = {Phys. Rev.},
  volume = {94},
  pages = {511--525},
  year = {1954},
  doi = {10.1103/PhysRev.94.511}
}

@article{Coreixas2019,
  author = {Coreixas, Christophe and Chopard, Bastien and Latt, Jonas},
  title = {Comprehensive comparison of collision models in the lattice {Boltzmann} framework: Theoretical investigations},
  journal = {Phys. Rev. E},
  volume = {100},
  pages = {033305},
  year = {2019},
  doi = {10.1103/PhysRevE.100.033305}
}

@article{Moffatt2021,
  author = {Moffatt, H. K.},
  title = {Some topological aspects of fluid dynamics},
  journal = {J. Fluid Mech.},
  volume = {914},
  pages = {P1},
  year = {2021},
  doi = {10.1017/jfm.2020.230}
}

@misc{Hillewaert2016,
  author = {Hillewaert, Koen and {Carton de Wiart}, Corentin},
  title = {{DNS} of the {Taylor--Green} vortex at {Re=1600}},
  howpublished = {4th International Workshop on High-Order CFD Methods, Case BS1},
  year = {2016},
  url = {https://how4.cenaero.be/node/24}
}

@article{Carton2014,
  author = {{Carton de Wiart}, C. and Hillewaert, K. and Duponcheel, M. and Winckelmans, G.},
  title = {Assessment of a discontinuous {Galerkin} method for the simulation of vortical flows at high {Reynolds} number},
  journal = {Int. J. Numer. Methods Fluids},
  volume = {74},
  pages = {469--493},
  year = {2014},
  doi = {10.1002/fld.3859}
}

@misc{HiOCFD3TGV,
  author = {{Third International Workshop on High-Order CFD Methods}},
  title = {Direct numerical simulation of the {Taylor--Green} vortex},
  howpublished = {Case C3.3, $512^3$ spectral reference data, NASA Glenn Research Center},
  year = {2015},
  url = {https://www1.grc.nasa.gov/wp-content/uploads/C3.3_datafiles.zip}
}

@article{Spencer1970,
  author = {Spencer, A. J. M.},
  title = {A note on the decomposition of tensors into traceless symmetric tensors},
  journal = {Int. J. Eng. Sci.},
  volume = {8},
  pages = {475--481},
  year = {1970},
  doi = {10.1016/0020-7225(70)90024-8}
}

@article{Jerphagnon1978,
  author = {Jerphagnon, J. and Chemla, D. and Bonneville, R.},
  title = {The description of the physical properties of condensed matter using irreducible tensors},
  journal = {Adv. Phys.},
  volume = {27},
  pages = {609--650},
  year = {1978},
  doi = {10.1080/00018737800101454}
}

@article{Yan2024SMRT,
  author = {Yan, Su and Shan, Xiaowen},
  title = {Lattice {Boltzmann} simulation of nonequilibrium flows using spectral multiple-relaxation-time collision model},
  journal = {AIAA J.},
  volume = {62},
  pages = {4518--4532},
  year = {2024},
  doi = {10.2514/1.J063970}
}

@article{Chen2008Isotropy,
  author = {Chen, Hudong and Goldhirsch, Isaac and Orszag, Steven A.},
  title = {Discrete rotational symmetry, moment isotropy, and higher order lattice {Boltzmann} models},
  journal = {J. Sci. Comput.},
  volume = {34},
  pages = {87--112},
  year = {2008},
  doi = {10.1007/s10915-007-9159-3}
}

@article{ChenOrszag2011,
  author = {Chen, Hudong and Orszag, Steven},
  title = {Moment isotropy and discrete rotational symmetry of two-dimensional lattice vectors},
  journal = {Philos. Trans. R. Soc. A},
  volume = {369},
  pages = {2176--2183},
  year = {2011},
  doi = {10.1098/rsta.2010.0376}
}

@article{Chen2006Rotation,
  author = {Chen, H. and Zhang, R. and Staroselsky, I. and Jhon, M.},
  title = {Recovery of full rotational invariance in lattice {Boltzmann} formulations for high {Knudsen} number flows},
  journal = {Physica A},
  volume = {362},
  pages = {125--131},
  year = {2006},
  doi = {10.1016/j.physa.2005.09.008}
}

@article{Zhang2007Rotation,
  author = {Zhang, Raoyang and Staroselsky, Ilya and Chen, Hudong},
  title = {Realization of isotropy of the lattice {Boltzmann} method via rotation of lattice velocity bases},
  journal = {J. Comput. Phys.},
  volume = {225},
  pages = {1262--1270},
  year = {2007},
  doi = {10.1016/j.jcp.2007.01.032}
}

@article{White2011,
  author = {White, Alexander Thomas and Chong, Chuh Khiun},
  title = {Rotational invariance in the three-dimensional lattice {Boltzmann} method is dependent on the choice of lattice},
  journal = {J. Comput. Phys.},
  volume = {230},
  pages = {6367--6378},
  year = {2011},
  doi = {10.1016/j.jcp.2011.04.031}
}

@article{Silva2014,
  author = {Silva, Goncalo and Semiao, Viriato},
  title = {Truncation errors and the rotational invariance of three-dimensional lattice models in the lattice {Boltzmann} method},
  journal = {J. Comput. Phys.},
  volume = {269},
  pages = {259--279},
  year = {2014},
  doi = {10.1016/j.jcp.2014.03.027}
}

@article{Kuwata2015,
  author = {Kuwata, Y. and Suga, K.},
  title = {Anomaly of the lattice {Boltzmann} methods in three-dimensional cylindrical flows},
  journal = {J. Comput. Phys.},
  volume = {280},
  pages = {563--569},
  year = {2015},
  doi = {10.1016/j.jcp.2014.10.002}
}

@article{Bauer2020,
  author = {Bauer, Martin and Silva, Goncalo and R{\"u}de, Ulrich},
  title = {Truncation errors of the {D3Q19} lattice model for the lattice {Boltzmann} method},
  journal = {J. Comput. Phys.},
  volume = {405},
  pages = {109111},
  year = {2020},
  doi = {10.1016/j.jcp.2019.109111}
}

@article{Augier2012,
  author = {Augier, Adeline and Dubois, Fran{\c{c}}ois and Graille, Benjamin},
  title = {Isotropy conditions for lattice {Boltzmann} schemes. Application to {D2Q9}},
  journal = {ESAIM Proc.},
  volume = {35},
  pages = {191--196},
  year = {2012},
  doi = {10.1051/proc/201235013}
}

@article{Prasianakis2009,
  author = {Prasianakis, N. I. and Karlin, I. V. and Mantzaras, J. and Boulouchos, K. B.},
  title = {Lattice {Boltzmann} method with restored {Galilean} invariance},
  journal = {Phys. Rev. E},
  volume = {79},
  pages = {066702},
  year = {2009},
  doi = {10.1103/PhysRevE.79.066702}
}

@article{Geier2018Phase,
  author = {Geier, Martin and Pasquali, Andrea},
  title = {Fourth order {Galilean} invariance for the lattice {Boltzmann} method},
  journal = {Comput. Fluids},
  volume = {166},
  pages = {139--151},
  year = {2018},
  doi = {10.1016/j.compfluid.2018.01.015}
}

@misc{Dubois2026Dipole,
  author = {Dubois, Fran{\c{c}}ois and {Kadri Harouna}, Souleymane and Lallemand, Pierre and Tekitek, Mohamed Mahdi},
  title = {Isotropy and {Galilean} invariance of lattice {Boltzmann} method: Theoretical and numerical analysis using oblique dipole benchmark},
  year = {2026},
  eprint = {2607.03222},
  archivePrefix = {arXiv},
  primaryClass = {math.AP}
}

@misc{DosSantos2026,
  author = {{dos Santos}, Lu{\'i}s Orlando Emerich and Siebert, Diogo Nardelli},
  title = {Extended-regularized lattice {Boltzmann} method},
  year = {2026},
  eprint = {2610.31072},
  archivePrefix = {arXiv},
  primaryClass = {physics.comp-ph}
}

@article{Mei2006Init,
  author = {Mei, Renwei and Luo, Li-Shi and Lallemand, Pierre and d'Humi{\`e}res, Dominique},
  title = {Consistent initial conditions for lattice {Boltzmann} simulations},
  journal = {Comput. Fluids},
  volume = {35},
  number = {8--9},
  pages = {855--862},
  year = {2006},
  doi = {10.1016/j.compfluid.2005.08.008}
}
\end{document}